\documentclass[11pt]{article}
\usepackage{macros}
\newcommand{\constOU}{C_{\mathsf{OU}}}

\title{\LARGE Memory-Sample Tradeoffs in High-Dimensional Statistics
\blfootnote{Authors listed in random order}
}
\author{
Ankit Pensia\\
Carnegie Mellon University\\
{\tt ankitp@cmu.edu}\\
\and
Devansh Gupta\\
University of Southern California\\
{\tt guptadev@usc.edu}\\
\and 
Kabir Aladin Verchand\\
University of Southern California\\
{\tt verchand@usc.edu}\\
\and
Vatsal Sharan\\
University of Southern California\\
{\tt vsharan@usc.edu}\\
\and 
Atreya Vedantam\\
Indian Institute of Technology Madras\\
{\tt ee22b004@smail.iitm.ac.in}\\
}
\date{}

\begin{document}
\pagenumbering{roman}
\maketitle
\thispagestyle{empty}
\begin{abstract}
We study the space complexity of single-pass streaming algorithms in a variety of high-dimensional statistical problems.  In particular, we consider a restricted family of non-Gaussian Component Analysis (NGCA) instances which match $2m-1$ moments with the standard $d$-dimensional Gaussian distribution {and satisfies a smoothing condition}.  For this testing problem, we show that any single-pass streaming algorithm using $N$ samples must use $\Omega(d^{2}/N^{2/m})$ bits of memory.  We instantiate this generic result to obtain super-linear memory lower bounds in a number of modern problems including: learning Gaussian mixture models, robust mean estimation, mean estimation from missing not at random data, and estimation of Wasserstein distances in the spiked transport model. For sparse NGCA with a $k$-sparse hidden direction, we show an analogous $\Omega(dk/N^{2/m})$ lower bound.
Our proof relies on a continuous variant of the truncated branching program method developed by~\cite{Raz17}; crucially, we extend the $L^2$ extractor-based approach of~\cite{GRT18}, showing that our NGCA instances admit higher moment control, which in turn allows us to derive commensurately stronger memory-sample tradeoffs.
\end{abstract}

\newpage
\thispagestyle{empty}
{\small
\tableofcontents
}%
\clearpage
\pagenumbering{arabic}

\setcounter{page}{1}
\section{Introduction}\label{sec:introduction}

As datasets increase in size and complexity, it is important to understand not only whether there exist methods that can extract signal from noisy observations, but also whether these methods succeed when subject to real-world resource constraints.  For instance, one such constraint is that the algorithms run in polynomial time.  Indeed, several prototypical problems in high-dimensional statistics appear to exhibit a statistical-computational gap in which the number of samples required to extract signal from noise using polynomial time algorithms is drastically larger than the information-theoretically optimal sample size. There has been a vast body of recent literature which provides evidence for this hardness, including from lower bounds against various restricted families of algorithms such as low-degree polynomials~\cite{wein2025computational,diakonikolas2025ptf}, sum of squares algorithms ~\cite{HopKPRSS17} and statistical query (SQ) algorithms~\cite{Kearns98,FelGRVX17,DiaKS17},  average-case reductions from conjecturally hard problems~\cite{BreBre20}, and predictions based on statistical physics \cite{GamMZ22-survey,Mon24-survey}. 

In this work, we study certain high-dimensional statistics tasks and examine whether they exhibit statistical-computational tradeoffs in a streaming model of computation, where the algorithm gets one pass over an input drawn
from some data-generating distribution. Here the main metric for computational cost is the  memory usage of the algorithm. 
The streaming model has been the subject of a long line of work \cite{ALON1999137,BARYOSSEF2004702,Mcgregor14-survey,BravGMNW16,raz2018fast,sharan2019memory,braverman2020coin,braverman2024new}, and is increasingly relevant in practical learning settings since  memory usage can be a major computational bottleneck. At the same time, investigating the memory required to solve prototypical statistical tasks can enrich our understanding of the underlying computational difficulty of these tasks. Many problems (or their noisy versions) which are hard with running time as the metric of efficiency also appear to be hard with memory as the metric \cite{raz2018fast,GRT18,DH24,garg2026unified}. Therefore examining the role of memory could help understand the algorithmic landscape for these tasks and illuminate  challenges involved in designing algorithms for them \cite{SteVW16,DH24}.

{As a concrete high-dimensional task, consider the prototypical high-dimensional problem of learning Gaussian mixture models (GMM),
which has a long history in statistics, machine learning, and theoretical computer science.
A $k$-GMM over $\mathbf{R}^d$ is defined by $\sum_{i=1}^k w_i\cdot \cN(\mu_i,\Sigma_i)$, with larger $k$ allowing richer modeling power. Consider the task of estimating the means $\{\mu_i\}_{i=1}^k$ {and observe that storing these means requires only $\widetilde{O}(dk)$ memory, which is nearly-linear in $d$ for constant $k$}.
Under appropriate conditions on the Gaussian mixture such as the covariances being bounded, the problem is information-theoretically solvable with $\Theta(d)$ samples (for constant $k$). However, storing $\Theta(d)$ samples requires $\tilde{\Theta}(d^2)$ memory. Do there exist low-memory algorithms which achieve a similar sample complexity? Let us consider the easier detection problem where the goal is to distinguish the mixture from the $d$-dimensional standard Gaussian, assuming that the TV distance of the GMM from the standard Gaussian is a constant. Even for this detection problem, there appear to be tradeoffs between the memory usage and the associated sample complexity, and low-memory algorithms appear to need substantially more samples than the $O(d)$ samples required by the $\tilde{\Omega}(d^2)$ memory algorithm. For instance, we can use the fact that moments of the GMM are sufficiently separated from the moments of a standard Gaussian \cite[Theorem 4]{moitra2010settling}, and estimate the first $O(k)$ moments of the projection of the data along a (pseudo)random direction using $O(\log d)$ memory, but this requires $d^{\Theta(k)}$ samples to succeed since the gap between the moments is only $d^{-\Theta(k)}$. 

Note that for the {special} case of $k=1$ ({a single Gaussian}) we can estimate the mean with $\Theta(d)$ samples and $\tilde{\Theta}(d)$ memory, which is optimal both in terms of its sample complexity and memory usage. However, a tradeoff between the memory usage and sample complexity seems to arise even at the simple case of $k=2$: 

\begin{quote}
\begin{center}
\emph{Do there exist streaming algorithms for $k$-GMMs that use sub-quadratic memory $f(k)\cdot d^{2 - \Omega(1)}$ and few samples $n= f(k)\cdot d^{O(1)}$?
Even for $k=2$, does there exist a $\widetilde{O}(d)$-sample and $\widetilde{O}(d)$-memory algorithm?}
\end{center}
\end{quote}
}

GMMs are not the only problems which appear to exhibit such memory-sample tradeoffs. Since computational-statistical gaps are conjectured for many other canonical statistical estimation tasks, it is a natural question to ask if these tradeoffs also hold in the streaming model. Previous work already points to a relationship between memory lower bounds and SQ hardness \cite{GRT18}, and SQ hardness itself has been a popular tool to understand computational-statistical tradeoffs {(in runtime)}. Many tasks in robust statistics for instance have known lower bounds in the SQ model, such as  Gaussian robust mean estimation \cite{DiaKS17} and  mean estimation from data which is missing not at random \cite{VPHK26,DKP26}.  SQ hardness has also been established for estimating certain variants of Wasserstein
distance \cite{NilesweedRigollet22}.
{All of these hard instances are members } a broad class of tasks known as Non-Gaussian Component Analysis (NGCA) where the goal is to distinguish between a $d$-dimensional Gaussian distribution and a distribution which is non-Gaussian in one (unknown) direction and Gaussian in all other directions~\cite{DiaKS17}. {Returning to our running example of GMMs, SQ lower bounds for NGCA also yield SQ lower bounds for learning GMMs \cite{DiaKS17,diakonikolas2023sq}}.
This raises a natural, more general question:

\begin{quote}
\begin{center}
\emph{Do statistical tasks which have lower bounds in the SQ model such as various tasks in learning GMMs, robust statistics,  and {more broadly} Non-Gaussian Component Analysis also exhibit memory-sample tradeoffs?}
\end{center}
\end{quote}

An inspiration for this question and a natural starting place to understand it is the work of \cite{GRT18}, which shows that learning problems over finite fields with large SQ dimension exhibit memory-sample tradeoffs. \cite{GRT18} prove memory lower bounds for learning problems which have a certain $L^2$ extractor property, and show that SQ dimension lower bounds imply the extractor property. This establishes tight memory lower bounds for learning parities and a large class of other discrete learning problems. However, the framework of \cite{GRT18} does not suffice to show strong memory lower bounds for the continuous statistical estimation tasks which are the focus of this paper. For instance, for the $k$-GMM problem the $L^2$ extractor property can only show that the problem requires $\Omega(dk)$ memory or  $2^{\Omega(k)}$ samples, and hence is insufficient to prove superlinear (in dimension) memory lower bounds. At a high level, the reason for this limitation is that $k$-sparse parities and $k$-GMMs both have $d^{\Theta(k)}$ bounds on the complexity of SQ algorithms \cite{DiaKS17}.  The $L^2$ extractor framework yields similar bounds of $\Omega(dk)$ memory or  $2^{\Omega(k)}$ samples for both these problems. While this bound is nearly tight for sparse parities \cite{kol2017time}, it does not match known algorithms for $k$-GMMs. Therefore, understanding memory-sample tradeoffs for statistical tasks of interest to us requires going beyond the framework of \cite{GRT18} {and SQ dimension}. 

\subsection{Main result}

In this paper, we generalize the work of \cite{GRT18} (which in turn generalizes \cite{Raz17}) to develop a framework to show memory-sample tradeoffs for testing tasks over a continuous space. A central problem of study in our paper is the NGCA problem, which we will use to show all our memory lower bounds. The NGCA problem involves a $d$-dimensional distribution which is standard Gaussian along all except one planted direction, along which the distribution has density $A$, for some chosen distribution $A$.

\begin{definition}[High-Dimensional Hidden Direction Distribution] \label{def:high-dim-distribution}
For a unit vector $\theta \in \mathbf{S}^{d-1}$ and a distribution $A$ on the real line with probability density function $A(x)$, define $P_{A,\theta}$ to be a distribution over $\mathbf{R}^d$, where $P_{A,\theta}$ is the product distribution whose orthogonal projection onto the direction of $\theta$ is $A$, 
and onto the subspace perpendicular to $\theta$ is the standard $(d{-1})$-dimensional normal distribution. 
That is, $P_{A,\theta}(x) := A(\theta^\top x) \phi_{\bot \theta}(x)$, where $\phi_{\bot \theta}(x) := \exp\left(-\|x - (\theta^\top x)\theta\|_2^2/2\right)/(2\pi)^{(d-1)/2}$.
\end{definition}

Using this planted distribution, we define the Non-Gaussian Component Analysis (NGCA) testing problem: 
\begin{problem}[Non-Gaussian Component Analysis]\label{prob:NGCA}
Let $A$ be a distribution over $\mathbf{R}$. 
Let $X_1,\dots,X_N$ be sampled i.i.d. from a distribution $D$.
We define the NGCA testing problem as the hypothesis testing problem of distinguishing between the following distributions.

\begin{itemize}
\item $H_0$: $D =\cN(0,\bI_d)$.
\item $H_1$: $D \in \{P_{A,\theta}: \theta \in \mathbf{S}^{d-1}\}$.
\end{itemize}
\end{problem}
The NGCA problem was introduced in \cite{blanchard2006search}, and has seen a large body of work on both algorithms \cite{goyal2019non,tan2018polynomial,DiaKan22-LLL} and has been of particular interest from the perspective of
lower bounds since the seminal work of \cite{DiaKS17} on its SQ hardness.
Since then, NGCA (and its variants) have been crucial for showing computational hardness for a variety of tasks including mixture models~\cite{DiaKS17}, robust moment estimation~\cite{DiaKS17,DiaKPPS21}, list-decodable learning~\cite{DiaKS18-list,DiaKPPS21}, learning simple function classes and neural networks~\cite{pmlr-v134-diakonikolas21c,pmlr-v119-goel20a,tiegel2024improved}, sparse estimation~\cite{DiaKKPP22-colt}, learning under distribution shift~\cite{DBLP:conf/colt/KlivansSV24a},  and generative models~\cite{NEURIPS2022_e463a2a3}.
{At a high level, \cite{DiaKS17} showed that if $A$ resembles $\cN(0,1)$ in terms of moments, then NGCA is computationally hard for SQ algorithms. 
Beyond SQ hardness, NGCA has been shown to be computationally hard (in runtime) for other families of algorithms such as low-degree polynomial tests~\cite{BreBHLS21,DiakonikolasHPT25a}, polynomial threshold tests~\cite{diakonikolas2025ptf}, sum of square algorithms~\cite{DiaKPP24-sos}.

In our work, we show memory-sample tradeoffs for certain NGCA problems. This yields memory-sample tradeoffs for a large number of other detection tasks in high-dimensional statistics. In particular, we get the following result for testing GMMs.

\begin{theorem}[Informal version of Theorem \ref{thm:gmm-testing-main}]\label{thm:gmm_informal}
Consider the problem of distinguishing the GMM $\sum_{i=1}^k w_i\cdot \cN(\mu_i,\Sigma_i)$ from the standard Gaussian $N(0,I)$, given that the TV distance between the GMM and the standard Gaussian is a fixed constant $\epsilon>0$. Then any single-pass streaming algorithm which uses  $N$ samples must use $B=\Omega(d^2N^{-2/k})$ bits of memory. For the special case of $k=2$, any single-pass streaming algorithm which uses  $N$ samples must use $B = \Omega\left({d^{5/2}}{N^{-5/4}}\right)$ memory.
\end{theorem}

For the case when $k=2$, this shows that to solve the testing problem with $O(d)$ samples requires $\Omega(d^{1.25})$ memory. Since the problem of learning the means is harder than the testing problem, this also implies that learning the means with $O(d)$ samples requires $\Omega(d^{1.25})$ memory, though storing the two means only needs $\tilde{O}(d)$ memory. Theorem \ref{thm:gmm_informal} shows significantly stronger memory lower bounds for GMMs compared to prior work for one pass streaming algorithms. The result of \cite{garg2026unified} implies a memory-sample tradeoff for detecting a mixture of 2 Gaussians, but they only establish a linear memory lower bound. The work of \cite{DH24} considers the learning rather than the testing problem. Their result yields superlinear memory lower bounds for learning a mixture of 2 Gaussians, however for this the lower bound construction involves a mixture of 2-Gaussians which is $1/\text{poly}(d)$ close to the standard Gaussian. By contrast, Theorem \ref{thm:gmm_informal} yields superlinear memory lower bounds even when the Gaussian mixture has constant TV distance from the standard Gaussian. We note however that the results in \cite{DH24} and \cite{garg2026unified} also hold for algorithms which make multiple passes over the data (with the bound worsening depending on the number of passes).

We discuss the remaining applications of our NGCA results in Section \ref{sec:applications}. Here, we state the formal result for NGCA. Our NGCA result requires two assumptions on the NGCA instances. The first is {a rather mild assumption} that the likelihood ratio between the hidden direction distribution and the standard Gaussian distribution is bounded.  

\begin{assumptionA}\label{assump:bounded-likelihood}
Fix $M \geq 1$.
With $\gamma = \mathcal{N}(0,1)$, the likelihood ratio $\frac{\mathrm{d}A}{\mathrm{d}\gamma}$ satisfies $\frac{\mathrm{d}A}{\mathrm{d}\gamma}\in [0,M]$.
\end{assumptionA}
The second assumption is a quantitative upper bound on a smoothing of the likelihood ratio $\mathrm{d}A/\mathrm{d}\gamma$ by the Ornstein--Uhlenbeck (OU) operator $U_{\rho}: L^1(\gamma) \rightarrow L^1(\gamma)$, which for $-1 \le \rho \le 1$ is defined by
\begin{align*}
    (U_\rho f)(z) := \mathbb{E}_{G \sim \gamma}\bigr[f\bigr(\rho z + \sqrt{1-\rho^2} G\bigl)\bigl].
\end{align*}

\begin{assumptionA}\label{assump:gaussian-smoothing}
Let $g_A = \mathrm{d}A/\mathrm{d}\gamma$.  We say that $A$ satisfies the Gaussian smoothing assumption with parameters $\constOU >0$, $m \in \mathbf{N}$ if for  {all}
$\rho \in [0, 1/\sqrt{2}]$, it holds that
\begin{align*}
\|U_\rho g_A\|_{L^\infty(\gamma)}\le1+\constOU^m\rho^{2m}.
\end{align*}
\end{assumptionA}
Our regime of interest is when $A$ is $\Omega(1)$ far from $\cN(0,1)$ in the TV distance, while satisfying these assumptions.  Equipped with these assumptions, we next state our main result.
\begin{theorem}
\label{thm:ngca-polynomial-samples-main}
Let $\Theta=\mathbf S^{d-1}$, and suppose that $A$ satisfies Assumptions~\ref{assump:bounded-likelihood} with parameters $M$ and \ref{assump:gaussian-smoothing} with 
$m \in \mathbf{N}$ such that $m \ge 2$ and $\constOU\ge2$. There exists a universal constant $c > 0$ such that if \sloppy\mbox{$d\ge \constOU \cdot N^{1/m}\log(MN)/c$}
, then every single-pass streaming algorithm that solves \Cref{prob:NGCA} with $N$ samples uses at least 
\begin{align*}
    B \geq c \cdot \frac{d^2}{\constOU^2N^{2/m}} \quad \text{bits of memory.}
\end{align*}
\end{theorem}

A few remarks are in order. For simplicity, take $m$, {$M$}, and $\constOU$ to be constant. First, note that the information-theoretic sample complexity is $N = \widetilde{\Theta}(d)$ under mild regularity on $A$.
For this number of samples, the naive algorithm stores all $d$ samples in memory, using $\widetilde{\Theta}(d^2)$ bits of memory.  This is significantly larger than the $\widetilde{\Theta}(d)$ bits of memory which are needed to store the special direction $\theta$. Is it possible to solve the problem with the optimal sample complexity of $N=\widetilde{\Theta}(d)$ but using $\widetilde{\Theta}(d)$ memory? Theorem~\ref{thm:ngca-polynomial-samples-main} shows that the answer is no; it implies that $B = \Omega\bigl(d^{2(1 - 1/m)}\bigr)$ bits of memory are necessary for any single-pass streaming algorithm using $N=O(d)$ samples.  

In the sub-quadratic memory regime, there is a simple tester that works with $d^{O(m')}$ samples as long as $A$'s $m' > 2m$-th moment differs from that of $\cN(0,1)$. The test simply takes a random direction and computes the $m'$-th moment and compares with $\cN(0,1)$.
Since the
$m'$-th moment of the distribution along a random direction exhibits a gap of $d^{-\Omega(m')}$ between the NGCA instance and the null hypothesis, it allows us to solve the problem with $N=d^{O(m')}$ samples and  $O(m'\log d)$ memory, we refer the reader to \Cref{app:upperbounds_ngca} for more details.   Theorem~\ref{thm:ngca-polynomial-samples-main} shows that this sample complexity is tight up to constants in the exponent if $m' = O(m)$ for any polylogarithmic memory algorithm.  

Prior work of \cite{DH24} establishes memory-sample tradeoffs for the estimation version of NGCA, where the goal is to estimate the special direction $\theta$. However, similar to their result for the GMM problem the lower bound requires the planted distribution $A$ be  $1/\text{poly}(d)$ close in total variation distance to the standard Gaussian, whereas our lower bound instance allows the total variation distance to be $\Omega(1)$.  It is also instructive to compare the bound to existing SQ lower bounds from \cite{DiaKS17}. For this, it is useful to note that Assumption~\ref{assump:gaussian-smoothing} implies that $A$ matches many moments with the standard Gaussian distribution.  In particular, we have the following lemma. 

\begin{lemma}
\label{lem:moment-matching}
If the distribution $A$ satisfies 
Assumption~\ref{assump:gaussian-smoothing} with constants $\constOU > 0$ and $m \in \mathbf{N}$, then $A$ matches the first $2m-1$ moments of $\mathcal{N}(0,1)$.
\end{lemma}
The moment matching structure in the preceding lemma allows us to invoke, e.g.,~\cite[Proposition 3.3]{DiaKS17} which provides evidence of hardness through statistical query lower bounds.  In particular, the interpretation of that result is that any statistical query algorithm must take either $d^{\Omega(m)}$ many samples or incur a run-time exponential in $d$.  
Our result complements this (runtime) hardness result by providing information-theoretic obstructions based on space constraints.
As discussed earlier, SQ lower bounds can yield memory--sample lower bounds through the extractor framework of \cite{GRT18} but they are not sufficient to produce strong memory--sample lower bounds as can be seen by comparing sparse parities and GMMs.

{Finally, we also consider the more general \emph{batched} setting, where the algorithm observes $b > 1$ samples between each updates.
Observe that if $b$ can be as large as the information-theoretic sample complexity (roughly $d$), then there can be no memory-sample tradeoff.
In \Cref{app:batched-streaming}, we
show that memory-sample tradeoff appear as long as $b= \widetilde{o}(d)$ and roughly the same conclusion as \Cref{thm:ngca-polynomial-samples-main} holds.
}

\subsection{Other related work}\label{sec:related-work}

There has been a large body of work on understanding the role of memory in learning problems. There are at least two broad classes of techniques which have been successfully leveraged to show memory bounds for learning problems. The first is to use tools from communication complexity and show information-theoretic inequalities which imply memory lower bounds \cite{shamir2014fundamental,steinhardt2015minimax,DaganShamir18,BravGMNW16,SteVW16,dagan2019space,brown2022strong,marsden2022efficient,DH24,braverman2024new,li2025multi,garg2026unified}. The idea here is to reduce the memory bounded setting to a communication problem between some number of parties, and to show a lower bound on the amount of information the parties need to exchange to solve the problem.  These bounds can typically handle a constant number of passes over the data. 

Another class of techniques, developed in the breakthrough work of \cite{Raz17,raz2018fast} is to directly account for the structure of bounded memory algorithms by showing lower bounds for branching programs.  This machinery has yielded tight lower bounds for various learning problems over finite fields \cite{kol2017time,moshkovitz2017mixing,moshkovitz2017mixings,beame2018time,GRT18,garg2021memory}, including certain extensions for continuous regression problems \cite{sharan2019memory}. As we discussed in Section \ref{sec:introduction}, the framework by itself does not yield strong lower bounds for our problems. Our main technical contribution is to generalize the framework through higher-order moment bounds on a likelihood ratio quantity. We also note that these techniques have been mostly applied in the context of single pass algorithms, though there are extensions to certain multi-pass settings \cite{garg2019time,lyu2023tight}.  

There has also been work on developing streaming algorithms for various statistical estimation tasks, including robust statistics \cite{DiaKPP22-streaming}  and estimating the means for  mixtures of Gaussians \cite{raghunathan2017learning}.

\subsection{Preliminaries}

Throughout the paper, we consider variants of the following hypothesis testing problem:
\begin{problem}[Generic Hypothesis Testing with Samples]\label{prob:generic-testing-samples}
Let $X_1,\dots,X_N \in \mathcal{X}$ be sampled i.i.d. from a distribution $D$.
Given a distribution ${P_0}$ (the null) and a set of distributions ${\{P_\theta: \theta \in \Theta\}}$ (the alternate), 
we define the following hypothesis testing problem:
\begin{align*}
    H_0: D = {P_0} \qquad \text{versus} \qquad H_1: D \in {\{P_\theta: \theta \in \Theta\}}.
\end{align*}
\end{problem}
For a test $\widehat{T}: \mathcal{X}^N \rightarrow \{0,1\}$, we will consider it to solve the testing problem~\ref{prob:generic-testing-samples} if
\begin{align*}
\P_{X_{1:N} \sim P_0^{\otimes N}}(\widehat{T}= 1) + \sup_{\theta \in \Theta}\P_{X_{1:N} \sim P_\theta^{\otimes N}}(\widehat{T}= 0) \leq 0.1\,.
\end{align*}
Our paper considers {single-pass streaming algorithms}, which we define below for completeness.
\begin{definition}[Single-pass streaming model]
\label{def:single-pass-streaming-main}
A single-pass streaming algorithm with $B$ bits of memory is described by an update map $\mathrm{Upd}:\{0,1\}^B\times\cX\times\mathbf{N}\times\cR\to\{0,1\}^B$ and an output map $\mathrm{Out}:\{0,1\}^B\times\cR\to\{0,1\}$. Here $\cR$ is the measurable space in which the algorithm's private random draws take values, and $Q$ is their common probability distribution on $\cR$. It works as follows:
\begin{enumerate}
    \item The algorithm starts in a fixed state $V_0\in\{0,1\}^B$.
    \item For $i\in[N]$, it reads $X_i$ and fresh randomness $R_i\sim Q$, and updates the vertex state to $V_i:=\mathrm{Upd}(V_{i-1},X_i,i,R_i)$.
    \item It reads fresh randomness $R_{\mathrm{out}}\sim Q$ and outputs $\widehat T=\mathrm{Out}(V_N,R_{\mathrm{out}})\in\{0,1\}$.
\end{enumerate}
\end{definition}
We note that this model is equivalent to the (randomized) branching program framework considered by, e.g.,~\cite{Raz17,GRT18}. Our lower bounds also hold when every update and the output can access an independent public seed at no memory cost; see \Cref{app:public-randomness}.
{In \Cref{app:batched-streaming},
we also consider the more general problem where the vertex states are updated after observing $b > 1$ samples at a time. }

\section{An overview of our techniques} \label{sec:proof-sketch}
Our results comprise two main techniques.  First, we extend the results of~\cite{GRT18} to exploit structure inherent in our NGCA instances. Then, we utilize it for our testing problem through the framework proposed in \cite{SteVW16, AchCLST22-interactive} adapted to a style of analysis proposed by \cite{GRT18}.  Second, we provide a generic method to construct hard NGCA instances which conform to our assumptions.

\subsection{Continuous branching programs and higher moment control.}

Our proof builds on key aspects of {(}a continuous extension of{)} the branching program framework developed in~\cite{Raz17}. In particular, suppose that a single-pass streaming algorithm uses $B$ bits of memory and $N$ samples. The dynamics of the algorithm can be represented by paths on a graph with $N$ rows and $2^{B}$ vertices per row. After processing each observation, the algorithm determines the transition probability from a state $v \in \{0, 1\}^B$ to a state $v' \in \{0,1\}^{B}$. Our goal is to show that very little information is gained after processing $N$ observations unless $B$ is sufficiently large. 
To this end, we {consider the Bayesian setup, where the alternate $\theta$ is chosen uniformly at random from the parameter set $\Theta \subseteq \mathbf{S}^{d-1}$}; we denote the uniform measure by  $\pi$.
For the learning problem, \cite{Raz17} proposed a clean framework for tracking information about the hidden parameter through the states of a branching program, reducing the analysis to certain structural properties of the learning matrix in the discrete setting. \cite{GRT18} further generalized this technique to a large class of learning problems. We adopt their style of analysis to study the corresponding properties and track likelihood information about $\Theta$ in continuous problems.

To connect our analysis with~\cite{GRT18}, we examine their $L^2$ extractor property and derive its continuous counterpart. Consider densities $f$ on the parameter set $\Theta$ with respect to the uniform measure $\pi$, and use them to define the mixture distribution  $P_f \in \cP_\cX$ as
\begin{align}
\label{def:mixture-notation-main}
 P_f := \int_{\Theta} P_{\theta} f(\theta) \pi(\mathrm{d}\theta)   \,.
\end{align}
{
These mixture distributions are natural objects that appear during the course of the algorithm.
Conditioned on a state, if the conditional density of $\theta$  (with respect to $\pi$) is given by $f$, then the conditional distribution of the next sample will be given by $P_f$.
As the algorithm observes more and more samples, the conditional density $f$ of $\theta$ will naturally go from being uniform $1$ (``diffused'') to a ``peaky'' density.
A natural assumption is that if $f$ is sufficiently diffused, then the next sample does not provide meaningful information in the sense that the likelihood is close to $1$ with high probability.
One way to encode this is through the $L_2$ extractor property of \cite{GRT18}:
}
A family of distributions $\left\{P_\theta\right\}_{\theta \in \Theta}$ satisfies the $(k,\ell,r)$-$L_2$ extractor property if every $f$ in the class
\[
    \mathcal{F}^{{(2)}}_{\ell} := \left\{f: \Theta \to \R_{\geq 0} : \int f(\theta) \pi(\mathrm{d}\theta) = 1,\   \lVert{f}\rVert_{L^2(\pi)} \leq 2^{\ell}\right\}
\]
satisfies
\begin{align}
    \label{eq:good-event-L2}
P_0\biggl( \Bigl \lvert  {\frac{\mathrm{d}P_{f}}{\mathrm{d}P_0}(X)}  - 1 \Bigr \rvert \geq 2^{-r} \biggr) \leq 2^{-k},
\end{align}
for some $k$, $\ell$, and $r$ (cf.~\cite[Definition 2.1]{GRT18}) and $P_f$ defined as in \Cref{def:mixture-notation-main}. A simple calculation of the likelihood ratio of $P_\theta$ to $P_0$ in the discrete learning setting of~\cite{GRT18} shows that the above formulation is equivalent to their $L^2$ extractor property. Henceforth, we use our version of the extractor property when comparing with~\cite{GRT18}. Broadly, they show that a learning problem satisfying the $L^2$ extractor property requires either $\Omega(k\ell)$ bits of memory or $N = \Omega\left(2^{\min\{k, \ell, r\}}\right)$ samples. For NGCA under $m$ matching moments, SQ techniques~\cite{DiaKS17} can be used to establish the {$(k,\ell,r)$} extractor property 
for any $\ell = O(d)$ with $k = r = {\Theta}(m \log(d/\ell))$.
Thus, optimizing over the choice of $\ell$ for the memory constraint, this roughly implies a requirement of either $\Omega(md)$ bits of memory or $2^{\Omega(m)}$ samples. These properties therefore do not suffice to prove the superlinear {(in dimension)} lower bounds in Theorem~\ref{thm:ngca-polynomial-samples-main}.

We observed that a key quantity throughout the analysis was the higher moments of the random variable
\begin{align}
 U_f :=  \frac{\mathrm{d} P_{f}}{\mathrm{d}P_0}(X),   
\end{align}
 where $f \in \mathcal{F}^{(2)}_{\ell}$ {and $X \sim P_0$}.
{Glossing over the details for now,
\cite{GRT18} uses a potential-based argument that depends on the $q$-th moment of $U_f$; the larger the $q$ can be taken while controlling the moment $\E[U_f^q]$, the stronger is the lower bound. 
Using the tail condition in \Cref{eq:good-event-L2} to bound the $q$-th moment restricts the choice of $q$ to be $O(k)$ and thus only $\Omega(k\ell)$ memory lower bound.\footnote{When the bad event happens, we can use that $U_f\leq M$ almost surely.}
It is rather easy to see that this step can be highly lossy for many random variables.}
To ensure that the extractor property applied whenever these moments were computed, \cite{GRT18} ``labeled'' each vertex $v$ by the posterior of $\Theta$ conditioned on the branching program reaching $v$, denoted by $f_v$, and computed $U_{f_v}$ only after the vertex had undergone four stages of truncation. After these truncations, \cite{GRT18} retained only vertices $v$ for which $f_v$ satisfied $\lVert {f_v}\rVert_{L^2(\pi)} \leq 2^{\ell}$ and $\lVert {f_v}\rVert_{L^\infty(\pi)} \leq 2^{2\ell + 2r}$.
Thus, at each vertex of the branching program, higher moments of $U_{f_v}$ were computed using an $f_v$ with a bounded $L^\infty$ norm.\footnote{
{The main technical work in \cite{GRT18} was to show that truncation does not materially change the algorithm's output.}}

Motivated by these two observations, we develop a higher-moment condition for $\{P_\theta\}_{\theta\in\Theta}$ that is stronger than the $L^2$ extractor property and yields improved memory--sample lower bounds within this framework. Let $h \geq 0$ be a truncation threshold, and define the set of admissible densities with respect to $\pi$ as
\begin{align} \label{def:diffuse-densities-main}
    \mathcal{F}_h := \left\{f: \Theta \to \R_{\geq 0} : \int_{\Theta}  f(\theta)\, \pi(\mathrm{d} \theta) = 1,\ f \le e^h\right\}.
\end{align}
The admissible densities in $\mathcal{F}_h$ should be viewed as diffuse with respect to the uniform measure $\pi$. Indeed, when $h = 0$, each possible $\theta$ is equally likely. 
Our proposed higher-moment property bounds the following pair of quantities uniformly over densities $f \in \mathcal{F}_h$:
\begin{subequations}
\begin{align}
    T_{\mathrm{KL}}(h) &:= \sup_{f \in \cF_h} \mathrm{KL}(P_f, P_0), = {\sup_{f \in \mathcal{F}_h} \E[U_f \log(U_f)]} \quad \text{ and }\label{klbound-main}\\
    T_q(h) &:= \sup_{f \in \mathcal{F}_h} \mathbb{E}_{X \sim P_0}\biggl[\biggl\{\int_{\Theta} \frac{\mathrm{d} P_{\theta}}{\mathrm{d}P_0}(X) f(\theta) \pi(\mathrm{d}\theta)\biggl\}^{q}\biggr] = {\sup_{f \in \mathcal{F}_h} \E[U_f^q]}.\label{momentbound-main}
\end{align}
\end{subequations}
Any family $\{P_\theta\}_{\theta \in \Theta}$ satisfying the higher-moment property also satisfies the extractor property. 
{Between the two expressions, $T_q$ is the more important condition: indeed, in a certain sense, $T_{\mathrm{KL}}$ is even weaker than SQ, which corresponds to the chi-square divergence.} \footnote{Furthermore, since $x \log x$ is nearly linear in $x$, the $(k,\ell,r)$-extractor property gives a sufficiently tight bound on  $T_{\mathrm{KL}}(\ell)$ of the order $O_M(2^{-\min(k,r)})$; for the NGCA problem with matching $m$ moments, this is already polynomially small $O((\ell/d))^{\Theta(m)}$.
}
The following theorem gives a general memory--sample tradeoff controlled by the quantities in~\Cref{klbound-main} and~\Cref{momentbound-main}.

\begin{theorem}[Informal]
    \label{thm:testingmain-temp-main}
    {Consider \Cref{prob:generic-testing-samples}.}
    Let $q \geq 2$, $h \geq 1$, and suppose that  {$\frac{\mathrm{d}P_{\theta}}{\mathrm{d}P_0}(X) \leq M$} holds almost surely. For any single-pass streaming algorithm using $B$ bits of memory and $N$ samples as in Definition~\ref{def:single-pass-streaming-main}, let $\mu_N$ and $\nu_N$ denote the distributions of the states under the mixture and the null, respectively. {If $\max(M,N) \leq e^{h/4}$}, then
    \[
    \mathrm{KL}(\mu_N, \nu_N) \leq
    { N\cdot T_{\mathrm{KL}}(2h) +
    \poly(N, M) \cdot  2^{B + 2N \log T_q(h) -qh/2} + o_N(1)}\,.
    \]
\end{theorem}
{At a high level, the algorithm gives a lower bound of $\Omega(qh)$ memory, provided that (i) $N \log T_q(h) \ll qh$ and (ii) $T_{\mathrm{KL}(h)} =O(1/N)$.\footnote{As alluded to above, the desired bound on $T_{\mathrm{KL}(h)}$ already follows from SQ dimension hardness and $(k,\ell,r)$-extractor property.}
}

With Theorem~\ref{thm:testingmain-temp-main} in hand, our main result follows by appropriately bounding $T_{\mathrm{KL}}$ and $T_q$. Since $T_{\mathrm{KL}}(h) \leq \log T_2(h)$, it suffices to control $T_q(h)$. To this end, we show that NGCA instances satisfying Assumptions~\ref{assump:bounded-likelihood} and~\ref{assump:gaussian-smoothing} obey (for $q \geq 2$ and $\frac{8q}{d} \leq \delta \leq  1/2$)
\begin{align*}
     \log T_q(h)\le q\cdot \left\{(\constOU \delta)^m
       +2M\exp\left(h-\frac{\delta d}{16}\right)\right\}.
\end{align*}
Substituting this bound into Theorem~\ref{thm:testingmain-temp-main} with $q = h = \Theta\left(d/N^{1/m}\right)$ yields the desired tradeoff for NGCA: a tester using at most $N$ samples requires $\Omega(qh) = {\Omega(\frac{d^2}{N^{2/m}})}$ memory.

{We now provide the proof outline, deferring the details to~\Cref{sec:general-testing-framework}.
As mentioned earlier,
we track the posterior of $\theta$ conditioned on the algorithm's state at the $i$-th iteration $V_i$.
Let $\mu_i$ and $\nu_i$ denote
the distributions of the state $V_i$ after $i$ samples under the mixture and the null,
respectively. 
Given a state $v$ with $\mu_i(v)>0$, the posterior density
of $\theta$ relative to $\pi$ is  
\begin{align}
 \rho_{i,v}(\theta)=\frac{P_\theta(V_i=v)}{\mu_i(v)}   
\end{align}
 by Bayes' rule; here, $P_\theta(V_i = v)$ denotes the probability that the $i^{th}$ vertex is $v$, given that the hidden parameter is $\theta$.
Thus the next sample, conditional on $V_i=v$,  is distributed as 
$P_{\rho_{i,v}}$  (see \Cref{def:mixture-notation-main})
under the mixture and has the distribution $P_0$ under the null. 
Applying the KL chain rule
and data processing to each state update~\cite{SteVW16, AchCLST22-interactive}
gives}
\begin{align}\label{eq:mainobj-main}
    \mathrm{KL}(\mu_N,\nu_N)
    \le N\max_{0\le i<N}\sum_v
    \mu_i(v)\,\mathrm{KL}(P_{\rho_{i,v}},P_0).
\end{align}

The key idea is that, throughout the execution of the program, we can decompose the state likelihood $\rho_{i,v}(\theta) = P_\theta(V_i = v)/\mu_i(v)$ as
\begin{align}
\label{eq:decomposition-main}
    \rho_{i,v} = (1 - \epsilon_{i,v}) \cdot \rho_{i,v}^{\mathrm{Diff}} + \epsilon_{i,v} \cdot \rho_{i,v}^{\mathrm{Bad}},
\end{align}
where the component $\rho^{\mathrm{Diff}} \in \mathcal{F}_{2h}$ is uninformative, while the component $\rho^{\mathrm{Bad}}_{i,v}$ is arbitrary but has its contribution controlled by the small value of $\varepsilon_{i,v}$.

To obtain this decomposition, we adapt the analysis of~\cite{GRT18} by tracing a proxy likelihood $\Lambda_{i,v}$ through the branching program (see Figure~\ref{fig:branching-program}). At each vertex, we discard contributions from $\theta \in \Theta$ whose sub-likelihood exceeds $e^h$ and propagate the surviving part using the same linear update as the full likelihood (see \Cref{eq:truncated-propagation}). This yields the decomposition above: roughly, the diffuse mass contributes to $\rho_{i,v}^{\mathrm{Diff}}$, while the discarded mass is absorbed into $\rho_{i,v}^{\mathrm{Bad}}$. Unlike the procedure in~\cite{GRT18}, we do not discard any vertices; we simply zero out the spikes and continue the computation, so $\rho_{i,v}$ exists at every vertex.

Substituting the decomposition \eqref{eq:decomposition-main} of $\rho_{i,v}$ into~\eqref{eq:mainobj-main} and using linearity of integration and convexity of KL divergence in one argument gives
\[
\mathrm{KL}(\mu_N, \nu_N) \leq N \cdot T_{\mathrm{KL}}(2h) + N \cdot \underbrace{\max_{i \in [N]} \; \sum_{v \in \{0,1\}^{B}} \epsilon_{i,v}' \cdot \mathrm{KL}\left(P_{\rho_{i,v}^{\mathrm{Bad}}}, P_0\right) \cdot \mu_i(v)}_{=: T_1}.
\]
The first term above follows directly from the diffuse part of $\rho_{i,v}$ in \eqref{eq:decomposition-main}. The term $T_1$ corresponds to the bad event in which a vertex gains disproportionate information about certain sets of $\theta$. Controlling this term corresponds to bounding the probability of reaching a vertex with a high $\lVert \cdot \rVert_{L^2(\pi)}$ norm in~\cite{GRT18}. To bound $T_1$, we use the potential argument of~\cite{GRT18}. We treat a vertex $v$ at an arbitrary time $t$ as a significant vertex and control the contribution of that state to $T_1$ using the same form of potential as in~\cite{GRT18}. Our main theorem then follows from an upper bound on $T_1$.
\begin{figure}[thp]
    \centering
    \includegraphics[width=\linewidth]{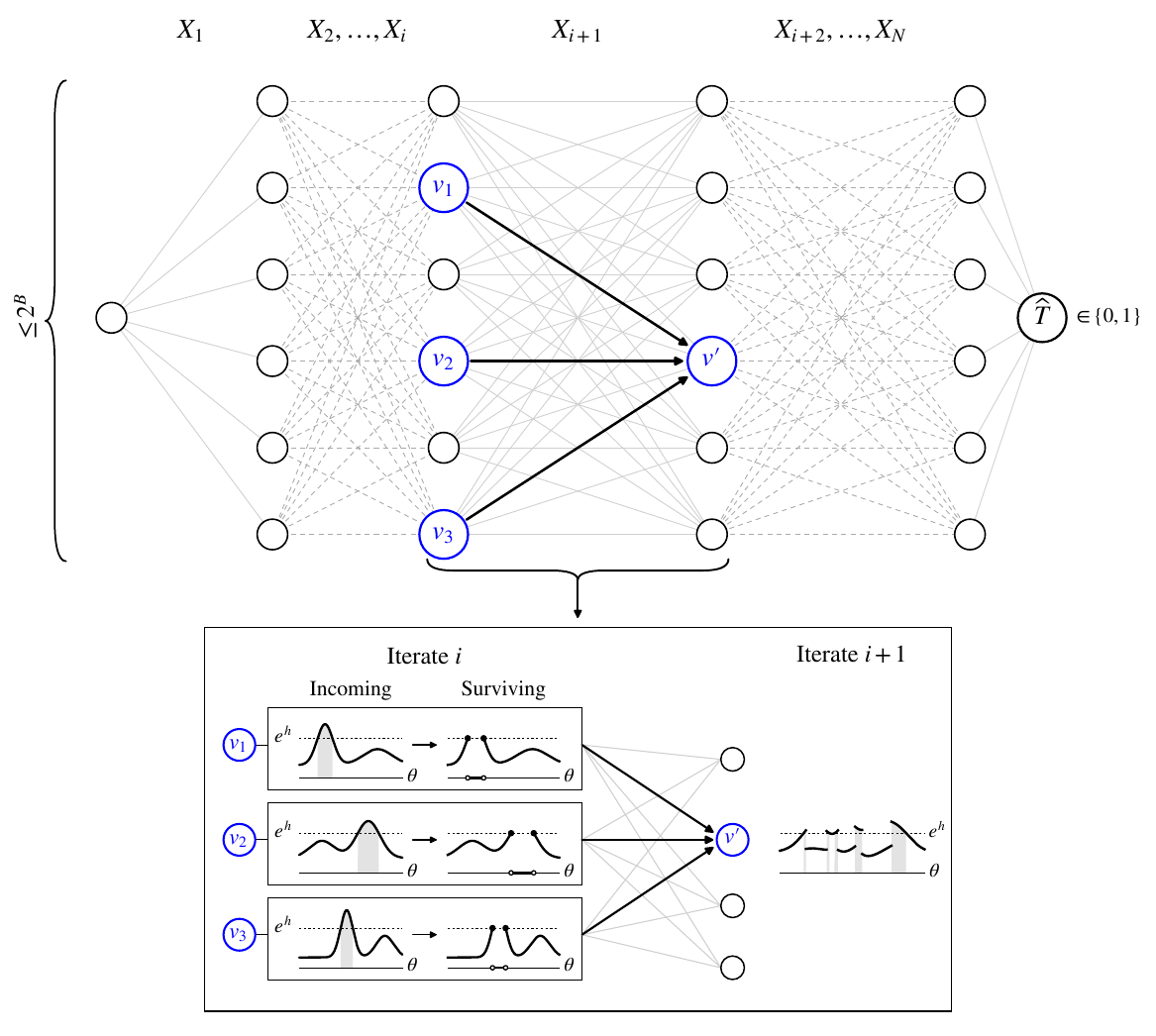}
    \caption{The top half of the figure illustrates the execution of the branching program~\cite{raz2018fast}.  Each layer consists of $2^B$ vertices with each vertex denoting a memory state.  The bottom half of the figure illustrates how likelihoods are truncated and aggregated to track the progress of the algorithm.  In particular, the proof tracks the truncated proxy of likelihood, denoted by $\Lambda_{i,v}$, of each candidate vector $\theta$ for each layer $i$ and memory state $v$.  The proxy likelihoods $\Lambda_{i,v}$ of $\theta$ at each of the highlighted memory states $v \in \{v_1, v_2, v_3\}$ are truncated at the level $e^h$ and then aggregated---using the new sample $X_{i+1}$---to form $\Lambda_{i+1, v'}$ at the memory state $v'$ in the next layer. Once $\Lambda_{i+1, v'}$ is aggregated via~\Cref{eq:truncated-propagation}, it may exceed the level $e^h$ for some values of $\theta$ and is truncated going forward.}
    \label{fig:branching-program}
\end{figure}
}

\subsection{Construction of hard instances} Existing hard NGCA instances are designed for SQ lower bounds, which need $A$ to only match the first $2m-1$ moments of $\gamma_1$ {(and finite $\chi^2(A,\gamma)$)}. Accordingly, \cite{DiaKS17} build their instances by moment matching, for example by smoothing a Gaussian quadrature for mixture models, or by perturbing a shifted Gaussian to correct its low-order moments for robust mean estimation. Our Assumption~\ref{assump:gaussian-smoothing} is considerably stronger since it further requires a \emph{uniform} bound on $U_\rho g_A$, including far in the tails, which moment matching does not guarantee. Certifying this calls for new tools, and in some applications for new constructions.

We develop a general framework for constructing hard NGCA distributions that satisfy Assumptions~\ref{assump:bounded-likelihood} and~\ref{assump:gaussian-smoothing} while accommodating the constraints of each application. 
{Our key observation here is to connect \Cref{assump:gaussian-smoothing} with the convex order over distributions.
Ignoring technical conditions momentarily,
we say two distributions $P$ and $Q$ satisfy $P\preceq_{2m}Q$ if $\mathbb E_P f\le\mathbb E_Q f$ whenever $f^{(2m)}\ge0$; see \Cref{def:appc-order}.
Here, we show that if $A \preceq_{2m} \gamma_1$, then it satisfies Assumption~\ref{assump:gaussian-smoothing} with $\constOU = 40$; see \Cref{prop:assump2sufficient}.}

{We now give a proof sketch of this connection.
Assumption~\ref{assump:gaussian-smoothing}
compares $U_\rho g_A(z) - 1$ uniformly over $z$.
Let us derive a closed expression of $U_\rho g_A(z)$
which is the likelihood ratio of $\rho X + \sqrt{1-\rho^2} G$ with respect to $\gamma_1$ at $z$.
Let $\sigma = \sqrt{1-\rho^2}$ for brevity.
Conditional on $X = x$, the likelihood ratio at $z$ is $k_z(x):=\frac{\phi((z- \rho x)/\sigma)}{\sigma \phi(z)}$, the Mehler kernel, which is a standard object in probability theory.
Taking the expectation over $X\sim A$,
we obtain that
\begin{align*}
    U_\rho g_A(z) -1 = \E_A[k_z] - \E_\gamma[k_z]\,
\end{align*}
and thus the connection with convex order becomes slightly more apparent.
We would be done if $k_z$ satisfied $k_z^{(2m)} \geq 0$ everywhere but that is not true.
Still, $k_z$ can be written as $k_z(x) = \int_\R\frac{1}{(2m-1)!} (x-t)^{2m-1}_+k_z^{(2m)}(t) dt$.
Changing the order of integration, we obtain
that the difference is
\begin{align*}
 - \int \underbrace{\frac{\mathbb{E}_{\gamma_1}(G-t)_+^{2m-1} - \mathbb{E}_{A}(X-t)_+^{2m-1}}{(2m-1)!}}_{R_A(t)} k_z^{(2m)}dt.
\end{align*}
}

{The function $x \mapsto (x-t)_+^{2m-1}$ has a nonnegative $2m$-th derivative (a point mass at $t$), so $A \preceq_{2m} \gamma_1$ guarantees $R_A(t) \ge 0$ for every $t$.
It therefore remains to understand the sign of $k_z^{(2m)}$.
Each derivative of $k_z$, visualized as a Gaussian distribution function, contributes a factor $\rho/\sigma$, which gives
\begin{align*}
  k_z^{(2m)}(t) = \Big(\frac{\rho^2}{1-\rho^2}\Big)^{m}\, \mathrm{He}_{2m}\Big(\frac{\rho t - z}{\sigma}\Big)\, k_z(t),
\end{align*}
where $\mathrm{He}_{2m}$ is the degree-$2m$ (probabilists') Hermite polynomial.
Since $R_A \ge 0$, only the negative part of $\mathrm{He}_{2m}$ can increase $U_\rho g_A(z)$:
\begin{align*}
  U_\rho g_A(z) - 1 \le \Big(\frac{\rho^2}{1-\rho^2}\Big)^{m} \int_\R R_A(t) \big(\mathrm{He}_{2m}\big)_-\Big(\frac{\rho t - z}{\sigma}\Big) k_z(t)\, dt,
\end{align*}
where $f_- := \max\{-f, 0\}$ denotes the negative part. The negative part of $\mathrm{He}_{2m}$ is supported between its extreme zeros, a bounded interval, so the remaining integral can be controlled and yields $U_\rho g_A(z) \le 1 + (40\rho^2)^m$ uniformly in $z$; see \Cref{prop:assump2sufficient}.
Under moment matching alone the same identity holds, but $R_A$ may change sign. The polynomially growing positive part of $\mathrm{He}_{2m}$ is then no longer controlled, which is why the one-sided order is essential. Building on this criterion, we give various classes of constructions that also satisfy Assumption~\ref{assump:bounded-likelihood}.} We detail the different classes of construction  in~\Cref{sec:applicationsbase,sec:high-dim-stats-construction}.

\section{Applications} \label{sec:applications}
In this section, we apply our general lower bound to several problems in high-dimensional statistics.  Throughout, we will provide lower bounds against testing variants of several popular problems.  We emphasize that this selection of applications is meant to be a non-exhaustive, but representative set, and the techniques developed here to be more broadly applicable.

\subsection{Testing Gaussian mixture models}
The question of efficiently learning the components of a Gaussian mixture is a classical problem in statistics, see e.g.,~\cite{day1969estimating,dempster1977maximum} and references therein.  The question of finding efficient algorithms was initiated for clustering by~\cite{Das99} and subsequently carried through for parameter estimation by, e.g.,~\cite{moitra2010settling}.  

In this section, we state formal versions of our results for GMMs stated in Section~\ref{sec:introduction}. We first state the testing variant of the GMM problem. 
\begin{problem}[Gaussian mixture testing]
\label{prob:gmm-testing-main}
Let $\mathcal G_{d,m}$ be the class of mixtures of at most $m$ nondegenerate Gaussians on $\mathbf R^d$, and let $\varepsilon>0$. Given $N$ independent samples from an unknown distribution $P$ on $\mathbf R^d$, distinguish
\begin{align*}
H_0 &: P=\mathcal{N}(0, I_d), \quad \text{ vs. } \\
H_1 &: P\in\mathcal G_{d,m} \text{ and } \operatorname{TV}\bigl(P,\mathcal{N}(0,I_d)\bigr)\ge\varepsilon.
\end{align*}
\end{problem}
Information-theoretically, $N = \Theta(k d)$ many samples suffice to perform this test. We show the following memory-sample tradeoffs for this problem.

\begin{theorem}
\label{thm:gmm-testing-main}
There exist universal constants $c,c',C_0,C_0'>0$ such that the following holds. Let $m\ge2 \in \mathbf{N}$ and $0 < \varepsilon \le 4/5$ be a fixed constant. If $d\ge C_0N^{1/m}\log(2mN)$, then every tester that solves Problem~\ref{prob:gmm-testing-main} with $N$ samples uses $B\ge cd^2N^{-2/m}$ bits of memory. Additionally, for $m=2$, we obtain a tighter result where if $d \leq N \leq C_0'd^2/(\log d)^2$, then every tester using $N$ samples uses $B \geq c'{d^{5/2}}{N^{-5/4}}$ bits of memory.
\end{theorem}

As mentioned in the introduction, even for the $m=2$ component setting, the information-theoretic number of samples $N = \Theta(d)$ requires super-linear memory.  As the number of components increases, the memory complexity remains super-linear and increases to quadratic.  

On the other hand, a natural class of algorithms is the set of iterative methods which keep as states the current estimates of the means, and at each iteration update these estimates.  This generic class takes $B = \Theta(md)$ memory as it simply stores all of the current estimates.  Substituting this into Theorem~\ref{thm:gmm-testing-main} implies large sample complexity bounds.  Indeed, even for $m=2$, this theorem shows that $N = \Omega(d^{6/5})$ many samples are required.  As the number of components increases, the sample complexity increases commensurately, and we require $N = \Omega((d/m)^{\Omega(m/2)})$ many samples.

\subsection{Gaussian robust mean testing}
In this section, we consider the robust Gaussian mean testing problem:
\begin{problem}[Robust Gaussian mean testing]
\label{prob:robust-mean-testing-main}
Fix $0<\varepsilon\le10^{-2}$ and $4\varepsilon\le\Delta\le1$. Given $N$ independent samples from an unknown distribution $P$ on $\mathbf{R}^d$, distinguish
\begin{align*}
H_0 &: P=\mathcal{N}(0, I_d), \quad \text{ vs. }\\
H_1 &: \operatorname{TV}\bigl(P,\mathcal N(\nu,I_d)\bigr)\le\varepsilon \text{ for some } \nu\in\mathbf{R}^d \text{ with } \|\nu\|_2\ge\Delta.
\end{align*}
\end{problem}
When $\Delta = O(\epsilon)$, it is information-theoretically possible to reliably perform this test using $O(d)$ samples.  On the other hand, there is a tradeoff in the SQ model suggesting that computationally efficient algorithms must require $\Delta = \Omega(\epsilon \sqrt{\log(1/\epsilon)})$~\cite{DiaKS17}.  In particular, this lower bound suggests that any computationally efficient algorithm must use $N = \Omega(d^{\Omega(\frac{\epsilon\{\log(1/\epsilon)\}^{1/2}}{\Delta})})$ many samples. 
The following theorem shows that in this regime, there is a memory-sample tradeoff.  

\begin{theorem}\label{thm:robust-mean-testing-main}
There exist universal constants $c,c_0>0, 0<c_1,c_2<1$ such that the following holds.
Let $0<\varepsilon\le c_1$ and suppose $4\varepsilon\le\Delta\le c_2{\varepsilon\sqrt{\log(1/\varepsilon)}}$.
Define $
  m:=\left\lfloor 2
  \frac{c_2\varepsilon\sqrt{\log(1/\varepsilon)}}{\Delta}
  \right\rfloor\ge 2.
$
 If $d\ge c_0 N^{1/m}\log(2N)$,
then every single-pass tester that solves Problem~\ref{prob:robust-mean-testing-main} using $N$ samples requires at least
 $ {B\ge c\,\frac{d^2}{N^{2/m}}}$  bits of memory.
\end{theorem}
It is worthwhile to briefly unpack this lower bound in a few extreme regimes.  First, we consider fixing the sample size $N$ and understand its implication for the space complexity.  Recall that if $\Delta = \Theta(\epsilon)$, then roughly $\Theta(d)$ samples suffice to perform this test.  Taking $N=\Theta(d)$ and $\Delta = \Theta(\epsilon)$ (so that $m \asymp \sqrt{\log(1/\epsilon)}$), the lower bound in Theorem~\ref{thm:robust-mean-testing-main} implies that a space complexity (roughly) on the order of
\[
B \gtrsim \frac{d^2}{N^{2/m}} \gtrsim d^{2 - O(\log(1/\epsilon)^{-1/2})},
\]
which approaches a quadratic lower bound as $\epsilon \downarrow 0$.

Next, we fix the memory $B$ and understand its effect on the sample size $N$.  Again, let us fix $\Delta = \Theta(\epsilon)$ so that information-theoretically, $\Theta(d)$ samples suffice.  Note that any algorithm that stores an estimate of the mean $\nu$ must use $\Omega(d)$ bits of memory.  Setting $B = \Theta(d)$, Theorem~\ref{thm:robust-mean-testing-main} implies that any single-pass streaming algorithm which has memory state linear in the size of the problem must use
\[
N \gtrsim d^{m/2} = d^{\Omega(\{\log(1/\epsilon)\}^{1/2})}
\]
many samples, which is (in general) signficantly larger than linear in dimension.

We note that for $\Delta$ larger than $\epsilon\sqrt{\log(1/\epsilon)}$, there exists a single-pass streaming algorithm which uses $\widetilde{O}(d)$ memory and $\mathrm{poly}(d)$ samples~\cite{DiaKPP22-streaming}.  

\subsection{Mean estimation from missing not at random data}
In this section, we consider estimating the mean from observations with missing not at random (MNAR) data.  In particular, we will consider samples from a restricted variant of the realizable contamination model~\cite{MVBWS26}.  In particular, we will consider samples from a distribution in the class
\[
\mathcal{R}_{\epsilon} := \Bigl\{R: R = (1 - \epsilon) \cdot P + \epsilon \mathsf{MNAR}_P\Bigr\},
\]
Discarding missing observations, we will let $\widetilde{\mathcal{R}}_{\epsilon}$ consist of the conditional distributions on $\mathbf{R}^d$ that can be obtained from the class $\mathcal{R}_{\epsilon}$.  In particular,
\[
\widetilde{\mathcal{R}}_{\epsilon} := \Bigl\{Q: 1 - \epsilon \leq \frac{\mathrm{d}Q}{\mathrm{d}P} \leq \frac{1}{1 - \epsilon} \Bigr\}. 
\]

\begin{problem}[Gaussian mean testing under realizable contamination]
\label{prob:rmc-testing-main}
Given $N$ independent observations from an unknown distribution $\widetilde P$, distinguish
\begin{align*}
H_0 &: \widetilde P\in \widetilde{\mathcal R}_\epsilon\bigl(\mathcal{N}(0, I_d)\bigr), \\
H_1 &: \widetilde P\in\widetilde{\mathcal R}_\epsilon\bigl(\mathcal N(\mu,\Sigma)\bigr) \text{ for some } \mu \text{ with } \|\mu\|_2\ge\Delta \text{ and } \tfrac{15}{16}I_d\preceq\Sigma\preceq I_d.
\end{align*}
\end{problem}
Information-theoretically, there exists an inefficient algorithm which can perform this test using $N = O_{\Delta,\eps}(d)$ samples.  On the other hand,~\cite{VPHK26,DKP26} show a tradeoff in the SQ model that suggests any computationally efficient algorithm requires $N =d^{\widetilde{ \Omega}(\epsilon^2/\Delta^2)}$ many samples. 

\begin{theorem}\label{thm:rmc-streaming-main}
There exist universal constants $c,c_0,c_1>0$ such that the following holds.
Let $0<\varepsilon\le 1/2$ and suppose $
  0<\Delta\le c_1 \varepsilon/2.$
Define $m:=\left\lfloor c_1\varepsilon/\Delta \right\rfloor^2\ge 2$. 
 If $
  d\ge c_0 N^{1/m}\log(2N)$,
then every single-pass tester that solves Problem~\ref{prob:rmc-testing-main} using $N$ observations requires at least
$  {B\ge c\,\frac{d^2}{N^{2/m}}}$  bits of memory.
\end{theorem}
We unpack this theorem in a few instructive settings, taking $\epsilon$ to be a fixed constant to facilitate the exposition, so that 
$m = \Theta\bigl(\epsilon^2/\Delta^2\bigr)$.  First, let us take $N = \Theta(d)$, so that without constraint on memory or computation, it is possible to perform the test.  In this setting, Theorem~\ref{thm:rmc-streaming-main} implies that
\[
B \gtrsim d^{2 - 2/m} = d^{2 - 2\Delta^2/\epsilon^2},
\]
many bits of memory are required to perform the test.  In turn, this implies that as the separation $\Delta \downarrow 0$, the required space is nearly quadratic in the dimension.

Next, fix $B = \widetilde{\Theta}(d)$, so that the algorithm is able to store estimates of the mean $\mu$ under the alternative hypothesis.  In this case, Theorem~\ref{thm:rmc-streaming-main} implies that any single-pass streaming algorithm using $\widetilde{\Theta}(d)$ bits of memory requires 
$N = \Omega\bigl(d^{\Omega(\epsilon^2/\Delta^2)}\bigr)$
many samples, which is substantially larger than the linear in dimension sample complexity required information-theoretically.  We note that this tradeoff is induced by the difficulty of the contamination model: At $\epsilon = 0$, $N = \Theta(d)$ samples suffice with $B = \widetilde{\Theta}(d)$ many bits of memory.

\subsection{Max-sliced Wasserstein distance estimation}
We consider estimation in the max-sliced Wasserstein distance.  To this end, consider $\theta \in \mathbf{S}^{d-1}$.  Then, for any distributions $P$ and $Q$ on $\mathbf{R}^d$, we let $P_{\theta} = \mathsf{Law}_{P}(\theta^{\top} X)$ and $Q_{\theta} = \mathsf{Law}_{Q}(\theta^{\top}X)$ denote their respective distributions along the direction $\theta$. Equipped with these, following~\cite[Definition 2]{goldfeld2024statistical}, we define the max-sliced Wasserstein distance of order $p$ between two distributions $P$ and $Q$ on $\mathbf R^d$ as
\[
\mathrm{maxSW}_p(P, Q) := \max_{\theta \in \mathbf{S}^{d-1}} W_p\bigl(P_{\theta}, Q_{\theta}\bigr).  
\]
In order to understand the hardness of this problem, we will consider $(P,Q)$ to be members of the rank-one spiked transport model~\cite{NilesweedRigollet22}.  In particular, we will say that $P$ satisfies $T_p(K)$ if it satisfies Talagrand's transportation cost inequality with constant $K$.  Let $\mathcal{W}_{p,K}$ denote the set of distributions which satisfy $T_p(K)$ and the spiked transport model with $\mathcal{N}(0, I_d)$,
\[
\mathcal{W}_{p,K} := \Bigl\{P: P \text{ satisfies } T_p(K) \text{ and } \bigl(P, \mathcal{N}(0, I_d)\bigr) \text{ satisfy spiked transport}\Bigr\}.
\]
We then consider the following testing problem. 
\begin{problem}[Max-sliced Wasserstein testing]
\label{prob:wasserstein-testing-main}
Fix the order of the Wasserstein distance $1\le p\le2$, the transportation cost inequality constant $K>0$, and separation $\eta>0$. Given $N$ independent samples $X_i\sim P$ in a single pass, we aim to test between
\[
  \begin{aligned}
    H_0&:\ P=\mathcal{N}(0, I_d), \quad \text{ vs. }\\
    H_1&:\ P \in \mathcal{W}_{p,K}: \mathrm{maxSW}_p\bigl(P,\mathcal{N}(0, I_d)\bigr)\ge\eta, 
  \end{aligned}
\]
\end{problem}
Niles-Weed and Rigollet~\cite{NilesweedRigollet22} show that $N = \widetilde{O}(d)$ samples suffice to perform this test.  On the other hand, the same authors provide evidence towards a statistical-computational tradeoff via an SQ lower bound.  The next result demonstrates a memory-sample tradeoff.

\begin{theorem}\label{thm:wasserstein-memory-main}
  Fix an integer $m\ge2$ and $1\le p\le2$, and set
$K_m:=1+20 m$. For $0<\eta\le c'/\sqrt m$, for some absolute constant $c'$, and any integer $N\ge1$ satisfying $d\ge C_0N^{1/m}\log(2mN)$,
every single-pass tester for~\Cref{prob:wasserstein-testing-main}
with $K=K_m$ requires $
  B=\Omega\!\left(\frac{d^2}{N^{2/m}}\right)$ bits of memory.
\end{theorem}
As in the previous subsections, we unpack this result in a few regimes of interest.  First, note that for fixed separation $\eta$, we can take $m$ at most $O(1/\eta^2)$.  Let us now take $N = \widetilde{\Theta}(d)$ so that the testing problem is feasible information-theoretically.  In this case, Theorem~\ref{thm:wasserstein-memory-main} implies that at least $B = \Omega(d^{2 - 2\eta^2})$ bits of memory are required, so that as the separation $\eta \downarrow 0$, quadratic memory is required.

On the other hand, suppose that $B = \tilde{\Theta}(d)$, so that an algorithm can store the current guess of a spike.  Theorem~\ref{thm:wasserstein-memory-main} implies that any such algorithm must use $N = \Omega(d^{\Omega(1/\eta^2)})$ many samples, which is significantly larger than the information-theoretic sample complexity. 

\subsection{Sparse NGCA testing}
Our final application demonstrates that the main ideas used to obtain the lower bound in Theorem~\ref{thm:ngca-polynomial-samples-main} carry over in a straightforward manner to the sparse setting.  In particular, we consider the following sparse variant of NGCA.
\begin{problem}[Sparse NGCA testing]
\label{prob:sparse-ngca-main}
Let $A$ be a distribution on $\mathbf R$ and let $1\le k\le d$. Given $N$ independent samples from a distribution $D$ on $\mathbf R^d$, distinguish
\begin{align*}
H_0 &: D=\mathcal{N}(0, I_d), \\
H_1 &: D\in\{P_{A,\theta}:\theta\in\mathbf S^{d-1} \text{ and } \|\theta\|_0\le k\}.
\end{align*}
\end{problem}
We note that this sparse variant has been used to prove SQ lower bounds in, e.g., robust sparse mean estimation~\cite{DiaKS17,DiaKKPP22-colt}.  Information-theoretically, $N = \widetilde{\Theta}(k)$ samples suffice to perform this test.
{Suppose we fix the number of samples $N$ to be $\widetilde{\Theta}(k)$.}
{Prior work has shown that roughly $d$ memory is needed even for $k=1$~\cite[see, e.g.,][Theorem 7.2]{garg2026unified}; in fact, their lower bound worsens as $k$ increases.
On the other hand,
appealing to Theorem~\ref{thm:ngca-polynomial-samples-main}, we get  that roughly $k^2$ bits of memory are needed even when the support of $\theta$ (which has size $k$) is known.
Combining these two observations gives a lower bound of roughly $\max(d,k^2)$, and this can not be improved if the support is known.
}
We show in the following theorem that the price to pay for not knowing the support gives a strictly stronger lower bound of roughly $dk$.
\begin{theorem}
\label{thm:sparse-ngca-main}
For an integer $m \geq 2$, let $A$ satisfy Assumption~\ref{assump:bounded-likelihood} and Assumption~\ref{assump:gaussian-smoothing} with parameters $M$ and $\constOU$. There exist universal constants $c,c_0>0$ such that the following holds. If $k\ge c_0 \max\{1, \constOU\}N^{1/m}\log(8MN)$, then every tester that solves Problem~\ref{prob:sparse-ngca-main} with $N$ samples uses
\begin{align*}
B\ge c\,\frac{dk}{\max\{1, \constOU\}^{\,2} \cdot N^{2/m}} \quad \text{ bits of memory.}
\end{align*}
\end{theorem}

We note that as the sparsity increases, our bounds approach near quadratic in dimension memory lower bounds.  This already forms an improvement over results in the literature whose memory lower bounds degrade as the sparsity increases~\cite[see, e.g.,][Theorem 7.2]{garg2026unified}

In order to develop intuition for the scalings, we consider two settings.  First, suppose that $N = \widetilde{\Theta}(k)$ so that the information-theoretic number of required samples are used. In this case, Theorem~\ref{thm:sparse-ngca-main} implies that $B = \Omega(d k^{1 - 2/m})$ bits of memory are required.  As $m$ (which can roughly be interpreted as the number of matched moments) increases, the memory lower bound becomes $\Omega(dk)$.  That is, even though the hidden direction is $k$-sparse, we require a space complexity which depends linearly on the ambient dimension.  

Next, suppose that we set $B = \widetilde{\Theta}(k)$, so that our algorithm only stores candidate directions.  Theorem~\ref{thm:sparse-ngca-main} implies that any such algorithm must use $N = \Omega(\min(d^{m/2}, k^m))$ samples.  Even if we let $B = \widetilde{\Theta}(d)$ so that any possible direction (even non-sparse directions) can be stored, this result implies that $N = \Omega(k^{m/2})$ samples are required.  

\section{Discussion} In this paper, we studied memory-sample tradeoffs in a large variety of high-dimensional statistical problems.  Importantly, we showed that a crucial structure underlying these problems is a family of restricted NGCA instances that control the memory-sample tradeoff.  We demonstrated generic super-linear memory lower bounds for these NGCA instances and used this generic statement to derive consequences for robust mean estimation, mean estimation from missing not at random data, parameter estimation in Gaussian mixture models, and max-sliced Wasserstein distance estimation.  

Several open questions remain.  For instance, our techniques are currently unable to capture all problems which have SQ lower bounds and are shown via NGCA.  In particular, Assumption~\ref{assump:gaussian-smoothing} imposes strong restrictions on the hidden direction distribution $A$, which rule out several interesting settings which involve more heavy-tailed instances.  It would be interesting to understand whether we can derive memory-sample tradeoffs in those problems as well.  A final set of questions concerns matching upper bounds.  While we have qualitatively matching upper bounds at extreme ends, for most tuples $(B, d, N)$, we do not have a family of matching upper and lower bounds.  

\paragraph{AI Disclosure.} AI tools were instrumental in this work.  The authors worked iteratively with ChatGPT 5.4, 5.5, 5.6 and 6 as well as Claude 5.5 to brainstorm and work through results.  The key idea of exploiting higher-moments structure in NGCA instances was provided by ChatGPT 6 over several sessions.  The authors also used AI tools to polish writing. 

\subsection*{Acknowledgments}

VS was supported by NSF Award 2239265 and 2346058, an Amazon Research Award, a Google Research Scholar Award and a Okawa Foundation Award.

\appendix

\newpage
\section{Technical preliminaries}

\subsection{Probability distances}

\begin{definition}[Total variation distance]
Let $P$ and $Q$ be probability measures on a common measurable
space $(\mathcal X,\mathcal F)$. Their total variation distance is
\[
    \operatorname{TV}(P,Q)
    :=\sup_{A\in\mathcal F}|P(A)-Q(A)|
    =\frac12\int_{\mathcal X}|\mathrm dP-\mathrm dQ|,
\]
where $|\mathrm dP-\mathrm dQ|$ denotes the total variation
measure of the signed measure $P-Q$.
\end{definition}

\begin{definition}[Wasserstein Distance]
    \label{def:wasserstien-distance}
    For laws $P,Q$ on $\mathbb R^d$ with finite $p$th moments, let
    \[
      W_p(P,Q):=\inf_{\pi\in\Gamma(P,Q)}
          \left(\int\|x-y\|_2^p\,d\pi(x,y)\right)^{1/p},
    \]
    where $\Gamma(P,Q)$ is their set of couplings. 
\end{definition}

\begin{definition}[Kolmogorov distance]
    \label{def:kolmogorov-distance}
Let $P$ and $Q$ be probability measures on $\mathbb R$, with cumulative
distribution functions $F_P(t)=P((-\infty,t])$ and
$F_Q(t)=Q((-\infty,t])$. Their Kolmogorov distance is
\[
    \mathrm{Kol}(P,Q)
    :=\sup_{t\in\mathbb R}|F_P(t)-F_Q(t)|.
\]
\end{definition}

\begin{fact}[Vallender's formula~{\cite{Vallender1974}}]
    \label{lem:vallender-formula}
Let $P$ and $Q$ be probability measures on $\mathbb R$ with finite
first moments, and let $F_P$ and $F_Q$ denote their cumulative
distribution functions. Then
\[
    W_1(P,Q)
    =\int_{\mathbb R}|F_P(t)-F_Q(t)|\,\mathrm{d}t.
\]
\end{fact}

\subsection{Hermite polynomials}

\begin{definition}[Normalized Hermite polynomials]
Let $\gamma$ denote the standard Gaussian measure on $\mathbb R$.
For each integer $j\ge0$, the normalized probabilists' Hermite
polynomial of degree $j$ is defined by
\begin{equation}
    \mathrm{he}_j(y)
    :=\frac{(-1)^j}{\sqrt{j!}}\,
    e^{y^2/2}\frac{d^j}{dy^j}e^{-y^2/2}.
    \label{eq:appc-rodrigues}
\end{equation}
Equivalently, $\mathrm{he}_j$ is the unique degree-$j$ polynomial
with positive leading coefficient and unit $L^2(\gamma)$ norm
that is orthogonal to every polynomial of degree less than $j$
under $\gamma$
\cite[Definition~11.29 and Proposition~11.30]{OD14}.
\end{definition}

For each integer $j\ge0$, let $\mathrm{he}_j$ denote the normalized
probabilists' Hermite polynomial of degree $j$.
The handbook formulas stated in the physicists' convention have been
converted here to the normalized probabilists' convention using
\cite[Eq.~(18.7.11)]{NISTHandbook2010}, followed by division by $\sqrt{j!}$.
Throughout the remainder of the appendix, we use $\mathrm{he}_j$;
set $\mathrm{he}_{-1}=0$.
In particular, $\mathrm{he}_0=1$ and the leading coefficient of
$\mathrm{he}_j$ is $1/\sqrt{j!}$.
We collect the following formulas, with all variables real.
\begin{enumerate}
    \item \textbf{Orthonormality in Gaussian measure}~\cite[Table~18.3.1]{NISTHandbook2010}:
        \begin{equation}
         \int \mathrm{he}_j(y)\mathrm{he}_k(y)\,d\gamma(y)
         =\mathbf 1_{\{j=k\}}
         \quad(j,k\ge0).
         \label{eq:appc-hermite-orthonormality}
        \end{equation}
        Consequently $\|\mathrm{he}_j\|_{L^2(\gamma)}=1$, and
        $\mathbb E_\gamma\mathrm{he}_j=0$ for $j\ge1$.
    \item \textbf{Magnitude bound}~\cite[Eq.~(18.14.9)]{NISTHandbook2010}:
        \begin{equation}
         |\mathrm{he}_j(y)|\le e^{y^2/4}.
         \label{eq:appc-hermite-magnitude}
        \end{equation}
    \item \textbf{Zero bound}~\cite[Eq.~(18.16.16)]{NISTHandbook2010},
    for $j\ge1$:
    \begin{equation}
     \mathrm{he}_j(r)=0\ \Longrightarrow\ |r|<\sqrt{4j+2}.
     \label{eq:appc-hermite-zeros}
    \end{equation}
\end{enumerate}

\subsection{Ornstein--Uhlenbeck operator}

\begin{definition}[{Ornstein--Uhlenbeck Operator~\cite[Definition~11.12]{OD14}}]
    For a scalar $-1 \leq \rho \leq 1$, the Ornstein--Uhlenbeck operator $U_{\rho}: L^1(\gamma_1) \rightarrow L^1(\gamma_1)$ is defined as
    \[
     (U_\rho f)(z):=\mathbb E_{G\sim\gamma_1}
           [f(\rho z+\sqrt{1-\rho^2}\,G)].
    \]

\paragraph{The OU operator on functions and measures.} For a probability measure $D$ on $\mathbb R$, define its
\emph{OU image} by
\[
 U_\rho^*D
 :=\mathcal L(\rho X+\sqrt{1-\rho^2}\,G),
\]
where $X\sim D$ and $G\sim\gamma_1$ are independent. Equivalently, for every bounded measurable function $f$,
\[
 \int f\,d(U_\rho^*D)=\int U_\rho f\,dD.
\]
Thus $U_\rho^*$ is the dual action on measures associated with
$U_\rho$ on functions.

Let $\rho,s\in[-1,1]$. The following properties hold.
\begin{enumerate}
    \item \textbf{Gaussian invariance.}
    The defining Gaussian representation preserves $\gamma_1$
    \cite[Fact~11.7 and Definition~11.12]{OD14}:
    \begin{align}
        U_\rho^*\gamma_1&=\gamma_1, \notag\\
        \int U_\rho f\,d\gamma_1&=\int f\,d\gamma_1, \label{eq:ou-gaussian-invariance}\\
        U_\rho1&=1. \notag
    \end{align}
    The integral identity holds for every $f\in L^1(\gamma_1)$.

    \item \textbf{Evolution of likelihood ratios.}
    If $D\ll\gamma_1$ and $g_D=dD/d\gamma_1$, then
    \begin{equation}
        \frac{d(U_\rho^*D)}{d\gamma_1}=U_\rho g_D.
        \label{eq:oulikelihoodeval}
    \end{equation}
    This follows from duality and reversibility
    \cite[Definition~11.12 and the discussion following
    Definition~11.18]{OD14}. Indeed, for every bounded
    measurable $\psi$,
    \[
        \int\psi\,d(U_\rho^*D)
        =\int(U_\rho\psi)g_D\,d\gamma_1
        =\int\psi(U_\rho g_D)\,d\gamma_1.
    \]
    Only $g_D\in L^1(\gamma_1)$ is required; no
    $L^2(\gamma_1)$ assumption is needed.

    \item \textbf{Hermite eigenfunction identity.}
    For every integer $j\ge0$, the normalized probabilists'
    Hermite polynomial $\mathrm{he}_j$ satisfies
    \cite[Proposition~11.37]{OD14}
    \begin{equation}
        U_\rho\mathrm{he}_j=\rho^j\mathrm{he}_j.
        \label{eq:appc-hermite-eigenfunction}
    \end{equation}
    Consequently, by duality, for every probability measure $D$
    with finite $j$-th absolute moment,
    \[
        \mathbb E_{U_\rho^*D}\mathrm{he}_j
        =\rho^j\mathbb E_D\mathrm{he}_j.
    \]

    \item \textbf{Mehler kernel identities.}
    For $|\rho|<1$, define
    \cite[Eq.~(18.18.28)]{NISTHandbook2010}
    \begin{equation}
        K_\rho(z,u)
        :=\frac{1}{\sqrt{1-\rho^2}}
          \exp\!\left(
          \frac{2\rho zu-\rho^2(z^2+u^2)}
               {2(1-\rho^2)}
          \right).
        \label{eq:appc-mehler}
    \end{equation}
    Writing the Gaussian transition density in
    \cite[Definition~11.12]{OD14} relative to $\gamma_1$
    gives
    \begin{equation}
        \begin{aligned}
            (U_\rho f)(z)
            &=\int K_\rho(z,u)f(u)\,d\gamma_1(u),\\
            \frac{d(U_\rho^*D)}{d\gamma_1}(z)
            K_\rho(z,u)&=K_\rho(u,z),\\
            \int K_\rho(z,u)\,d\gamma_1(u)&=1.
        \end{aligned}
        \label{eq:appc-kernel-invariance}
    \end{equation}
    The measure identity holds for every probability
    measure $D$, including atomic measures.

\end{enumerate}

For a more detailed exposition on the properties of OU operators and Hermite polynomials, we refer the reader to \textcite{OD14}. For creating hard instances for different tasks, we also use tools from convex ordering, approximation theory, and quadrature theory for which we refer the reader to \textcite{DLS98}, \textcite{Sco11}, and \textcite{Gautschi2004} respectively.

\end{definition}

\section{General testing framework}
\label{sec:general-testing-framework}
Let $\pi$ denote the uniform measure on $\Theta$.  For each iteration $i \in \mathbb{N}$, we define the pair of distributions over vertex states $\mu_i, \nu_i \in \mathcal{P}(\{0, 1\}^{B})$ as 
\begin{align}
\label{eq:mu-nu-def}
\mu_i(v) = \int_{\theta \in \Theta}\; P_\theta(V_{i} = v) \, \pi(\mathrm{d}\theta) \quad \text{ and } \quad \nu_i(v) = P_0(V_i = v), \quad \text{ for all } v \in \{0, 1\}^{B}.
\end{align}
Applying ideas from the branching program framework, we will keep track---throughout the execution of the program---of the probability that a particular parameter $\theta \in \Theta$ is used to generate the data.  In particular, we let $h \geq 0$ define a truncation threshold and using this define the set of admissible densities (with respect to $\pi$) as 
\begin{align} \label{def:diffuse-densities}
    \mathcal{F}_h := \left\{f: \Theta \to \R_{\geq 0} : \int_{\Theta}  f(\theta)\, \pi(\mathrm{d} \theta) = 1,\ f \le e^h\right\}.
\end{align}
We remark that the admissible densities $\mathcal{F}_h$ should be thought of diffuse with respect to the uniform measure $\pi$.  For a given density $f: \Theta \rightarrow \mathbf{R}_{\geq 0}$, we define the mixture distribution $P_f \in \mathcal{P}(\mathcal{X})$ as
\begin{align} \label{def:mixture-notation}
P_f := \int_{\Theta}\; P_{\theta} f(\theta) \pi(\mathrm{d} \theta).
\end{align}
Finally, we use these to define 
\begin{subequations}
\begin{align}
    T_{\mathrm{KL}}(h) &:= \sup_{f \in \cF_h} \mathrm{KL}(P_f, P_0), \quad \text{ and }\label{klbound}\\
    T_q(h) &:= \sup_{f \in \mathcal{F}_h} \mathbb{E}_{X \sim P_0}\biggl[\biggl\{\int_{\Theta} \frac{\mathrm{d} P_{\theta}}{\mathrm{d}P_0}(X) f(\theta) \pi(\mathrm{d}\theta)\biggl\}^{q}\biggr].\label{momentbound}
\end{align}
\end{subequations}
Equipped with these definitions, the following theorem provides a general memory-sample tradeoff controlled by the pair of terms~\Cref{klbound} and~\Cref{momentbound}.
\begin{theorem}
    \label{thm:testingmain-temp}
    Let $q \geq 2$, $h \geq 1$, and suppose that for every $\theta \in \Theta$, $0 \leq \tfrac{\mathrm{d}P_{\theta}}{\mathrm{d}P_0} \leq M$.  For every single-pass streaming algorithm using $B$ bits of memory and $N$ samples as in Definition~\ref{def:single-pass-streaming-main}, let $\mu_N$ and $\nu_N$ be as defined in Equation~\eqref{eq:mu-nu-def}.  The following holds:
    \[
    \mathrm{KL}(\mu_N, \nu_N) \leq N \cdot T_{\mathrm{KL}}(2h) + \log M \Bigl(N e^{-h} + 2N^2\bigl[Me^{-h} + 2^B T_{q}(4h)^N e^{-qh/2}\bigl\{1+N(Me^{-h})^q\bigr\}\bigr]\Bigr).
    \]
\end{theorem}
\subsection{Proof of theorem~\ref{thm:testingmain-temp}}
Suppose that after $i$ samples have been processed, the current vertex state is $v \in \{0,1\}^{B}$.  Under the mixture prior, the conditional probability that the true parameter is $\theta$ is given by $\tfrac{P_{\theta}(V_i = v)}{\mu_i(v)} \cdot \pi(\theta)$.  Writing $\rho_{i, v}(\theta) := \tfrac{P_{\theta}(V_i = v)}{\mu_i(v)}$ and using the mixture notation~\eqref{def:mixture-notation}, the conditional distribution of the next sample given this information is given by 
\begin{align} \label{eq:conditional-mixture}
P_{\rho_{i,v}} = \int_{\Theta} P_{\theta} \cdot \frac{P_{\theta}(V_i = v)}{\mu_i(v)}\cdot \pi(\mathrm{d}\theta) \,.
\end{align}
The following lemma, whose proof we defer to the end, relates the KL divergence between $\mu_N$ and $\nu_N$, which are measures on the state space $\{0, 1\}^{B}$ to the divergence between the conditional distribution defined in the preceding display and the null distribution $P_0$, which are measures on the observation space $\mathcal{X}$.
\begin{lemma} \label{lem:decomposition-lemma}
Under the setting of Theorem~\ref{thm:testingmain-temp}, we have
\begin{align}\label{eq:mainobj-temp}
    \mathrm{KL}(\mu_N, \nu_N) \leq N \cdot \max_{i \in [N]} \; \sum_{v \in \{0,1\}^{B}} \mathrm{KL}\left(P_{\rho_{i,v}}, P_0\right) \cdot \mu_i(v).
\end{align}
\end{lemma}
Equipped with this lemma, the key intuition is to split $\rho_{i,v}$ into an uninformative diffuse portion---whose contribution we control via the quantities~\eqref{klbound} and~\eqref{momentbound}---and a potentially informative portion, whose contribution can be handled via truncation.  We proceed in several steps.  First, we define our truncated likelihoods and describe how they propagate through iterations. Second, we use these truncated likelihoods to decompose $\rho_{i,v}$ into an uniformative and informative portion.  Third, we apply Lemma~\ref{lem:decomposition-lemma} and split the contribution into the terms contributed by the uninformative and informative portions.  Fourth, we use a potential argument in conjunction with our truncation strategy to bound the contribution of the informative portion.  Finally, we put the pieces together to establish the proof.  

\paragraph{Step 1: Likelihood truncation.} 
Let us start by defining the likelihood ratios at any layer $i$ and vertex $v$ to be  $\lambda_{i, v}: \Theta \rightarrow \mathbf{R}_{\geq 0}$ as $\lambda_{i,v}(\theta) := P_{\theta}(V_i = v)/\nu_i(v)$. 
In our proof, we will consider (truncated) variants of these likelihoods, which will be denoted by $\Lambda$, with additional subscripts and superscripts.
Since truncation can happen at any vertex state and any iteration, we define $\Lambda_{i,v}: \Theta \rightarrow \mathbf{R}_{\geq 0}$ to denote the likelihood at vertex state $v$ and iteration $i$ (after potential truncation at previous iterations) and its truncated counterpart as $\Lambda_{i, v}^{(h)}: \Theta \rightarrow \mathbf{R}_{\geq 0}$ defined as
\[
\Lambda^{(h)}_{i,v} = \Lambda_{i,v} \cdot \mathds{1}\{\Lambda_{i,v} \leq e^h \}. 
\]
In order to define how the truncation propagates, we note that the true likelihood $\lambda$ satisfies the following recurrence:
\begin{align} \label{eq:likelihood-propagation}
    \lambda_{i+1, v'}(\theta) = \mathbb{E}_0\Bigl[\lambda_{i, V_i}(\theta) \cdot \frac{\mathrm{d} P_{\theta}}{\mathrm{d} P_0}(X_{i+1}) \; \Big \vert \; V_{i+1} = v'\Bigr].
\end{align}
We defer the proof of this property to the end, instead using it to define how the truncated likelihood propagates as
\begin{align}
\label{eq:truncated-propagation}
\Lambda_{i+1, v'}(\theta) &:= \mathbb{E}_0\biggl[\Lambda^{(h)}_{i, V_i}(\theta) \cdot \frac{\mathrm{d} P_{\theta}}{\mathrm{d}P_0}(X_{i+1}) \; \Big \vert \; V_{i+1} = v'\biggr].
\end{align}
It is worth emphasizing that, since by assumption $0 \leq \mathrm{d}P_{\theta}/\mathrm{d}P_0 \leq M$ and by construction $\Lambda_{i, V_i}^{(h)}(\theta) \leq e^h$ almost surely, it holds that $\Lambda_{i+1,v} \leq M e^{h}$.  Next, under the uniform prior, we let $s_{i, v}$ denote the total surviving likelihood after truncation at vertex state $v$ in iteration $i$.  That is,
\begin{align} \label{eq:surviving-likelihood}
s_{i, v} := \int_{\Theta} \Lambda_{i, v}^{(h)}(\theta)\, \pi(\mathrm{d} \theta)\,.
\end{align}

\paragraph{Step 2: Decomposing the density $\rho_{i,v}$.}
Using the surviving likelihood $s_{i,v}$, we define the informative proportion $\epsilon_{i,v}$ in iteration $i$ at state $v$ as
\[
\epsilon_{i, v} := 1 - s_{i,v} \cdot \frac{\nu_i(v)}{\mu_i(v)}.
\]
In order to motivate the informative proportion terminology, consider replacing $\Lambda_{i,v}$ with $\lambda_{i, v}$ in the definition of $s_{i,v}$.  In this case, we could write 
\begin{align*} 
s_{i, v} := \int_{\Theta} \lambda_{i, v}^{(h)}(\theta)\, \pi(\mathrm{d} \theta) = \frac{1}{\nu_i(v)} \int_{\Theta} P_{\theta}(V_i = v) \cdot \mathds{1}\{\lambda_{i,v}(\theta) \leq e^h\} \, \pi(\mathrm{d}\theta).
\end{align*}
In turn, suppose that $h = 0$ and no truncation occurs.  This corresponds to the setting in which every parameter is equally likely and is maximally uninformative.  Accordingly, $s_{i,v} = \mu_i(v)/\nu_i(v)$, and the informative proportion $\epsilon_{i,v} = 0$.  Using the informative proportion $\epsilon_{i,v}$, we decompose the likelihood ratio $\rho_{i,v}$ as
\[
\rho_{i,v} = \frac{\nu_i(v)}{\mu_i(v)} \cdot \lambda_{i, v} = (1 - \epsilon_{i, v}) \cdot \frac{\Lambda_{i,v}^{(h)}}{s_{i,v}} + \epsilon_{i,v} \cdot \frac{\lambda_{i,v} - \Lambda^{(h)}_{i,v}}{\mu_i(v)/\nu_i(v) - s_{i,v}}.
\]
We emphasize that in the decomposition above, the pair of relations
\[
\int_{\Theta} \frac{\Lambda_{i,v}^{(h)}(\theta)}{s_{i,v}}\, \pi(\mathrm{d}\theta) = 1 \quad \text{ and } \quad \int_{\Theta} \frac{\lambda_{i,v}(\theta) - \Lambda^{(h)}_{i,v}(\theta)}{\mu_i(v)/\nu_i(v) - s_{i,v}}\, \pi(\mathrm{d} \theta) = 1,
\]
so that these quantities admit the interpretation of densities with respect to the uniform distribution on $\Theta$.  We would like $\Lambda_{i,v}^{(h)}/s_{i,v}$ to be bounded and thus take 
\begin{align}
&\quad \epsilon_{i,v}' := \epsilon_{i,v}\mathds{1}\{s_{i,v} \geq e^{-h}\} + \mathds{1}\{s_{i,v} < e^{-h}\}, \\
&\quad \rho_{i,v}^{\mathrm{Diff}} := \frac{\Lambda_{i,v}^{(h)}}{s_{i,v}}\mathds{1}\{s_{i,v} \geq e^{-h}\} + \pi(\theta) \mathds{1}\{s_{i,v} < e^{-h}\}, \nonumber\\
\text{ and } & \quad \rho_{i,v}^{\mathrm{Bad}} := \frac{\lambda_{i,v} - \Lambda^{(h)}_{i,v}}{\mu_i(v)/\nu_i(v) - s_{i,v}}\mathds{1}\{s_{i,v} \geq e^{-h}\} + \rho_{i,v} \mathds{1}\{s_{i,v} < e^{-h}\}, \label{eq:epsiv-def}
\end{align}
and accordingly write
\[
\rho_{i,v} = (1 - \epsilon_{i,v}') \rho_{i,v}^{\mathrm{Diff}} + \epsilon_{i,v}'\rho_{i,v}^{\mathrm{Bad}}.
\]
Crucially, this final step allows us to conclude that $\rho_{i,v}^{\mathrm{Diff}} \in \mathcal{F}_{2h}$, where we remind the reader that $\mathcal{F}_{2h}$ consists of the set of admissible densities defined in Equation~\eqref{def:diffuse-densities}.

\paragraph{Step 3: Tracking the contribution of each portion.}
Applying Lemma~\ref{lem:decomposition-lemma} in conjunction with the decomposition of the previous step yields
\begin{align*}
&\mathrm{KL}(\mu_N, \nu_N) \leq N \cdot \max_{i \in [N]} \sum_{v \in \{0,1\}^{B}} \mathrm{KL}\left(P_{\rho_{i,v}}, P_0\right) \cdot \mu_i(v) \\
&= N \cdot \max_{i \in [N]} \sum_{v \in \{0,1\}^{B}} \mathrm{KL}\left(P_{(1 - \epsilon_{i,v}') \rho_{i,v}^{\mathrm{Diff}} + \epsilon_{i,v}\rho_{i,v}^{\mathrm{Bad}}}, P_0\right) \cdot \mu_i(v)\\
&= N \cdot \max_{i \in [N]} \sum_{v \in \{0,1\}^{B}} \mathrm{KL}\left((1 - \epsilon_{i,v}') \int_{\Theta} P_{\theta} \rho_{i,v}^{\mathrm{Diff}} \, \pi(\mathrm{d}\theta) + \epsilon_{i,v}' \int_{\Theta} P_{\theta} \rho_{i,v}^{\mathrm{Bad}} \, \pi(\mathrm{d}\theta), P_0 \right) \cdot \mu_i(v) \\
&\overset{(a)}{\leq}  N \cdot \max_{i \in [N]} \sum_{v \in \{0,1\}^{B}} (1 - \epsilon_{i,v}')\cdot\mathrm{KL}\left(P_{\rho_{i,v}^{\mathrm{Diff}}}, P_0\right) \cdot \mu_i(v) +   N \cdot \max_{i \in [N]} \sum_{v \in \{0,1\}^{B}} \epsilon_{i,v}'\cdot\mathrm{KL}\left(P_{\rho_{i,v}^{\mathrm{Bad}}}, P_0\right) \cdot \mu_i(v) \\
&\leq N \cdot \max_{i \in [N]} \sum_{v \in \{0,1\}^{B}} \mathrm{KL}\left(P_{\rho_{i,v}^{\mathrm{Diff}}}, P_0\right) \cdot \mu_i(v) +   N \cdot \max_{i \in [N]} \sum_{v \in \{0,1\}^{B}} \epsilon_{i,v}' \cdot \mathrm{KL}\left(P_{\rho_{i,v}^{\mathrm{Bad}}}, P_0\right) \cdot \mu_i(v)\\
&\leq N \cdot T_{\mathrm{KL}}(2h) + N \cdot \underbrace{\max_{i \in [N]} \sum_{v \in \{0,1\}^{B}} \epsilon_{i,v}' \cdot \mathrm{KL}\left(P_{\rho_{i,v}^{\mathrm{Bad}}}, P_0\right) \cdot \mu_i(v)}_{=: T_1}, \numberthis \label{ineq:step3-conclusion}
\end{align*}
where step $\emph{(a)}$ follows from convexity of the KL divergence, the penultimate  inequality follows since $\epsilon_{i,v}' \geq 0$, and the final inequality follows since, by construction, $\rho_{i,v}^{\mathrm{Diff}} \in \mathcal{F}_{2h}$.  In the next step, we control the informative portion $T_1$.  

\paragraph{Step 4: Bounding the contribution of the informative portion $T_1$.} By definition,
\[
\mathrm{KL}\bigl(P_{\rho_{i,v}^{\mathrm{Bad}}, P_0}\bigr) = \int_{\mathcal{X}} \log\frac{\mathrm{d}P_{\rho_{i,v}^{\mathrm{Bad}}}}{\mathrm{d} P_0}(x) \,P_{\rho_{i,v}^{\mathrm{Bad}}}(\mathrm{d}x) \leq \log{M},
\]
where the inequality follows since by assumption $\mathrm{d}P_{\theta}/\mathrm{d}P_0 \leq M$ for all $\theta \in \Theta$.  Consequently, we bound $T_1$ as
\begin{align*}
T_1 &\leq \log{M} \cdot \max_{i \in [N]} \sum_{v \in \{0,1\}^{B}} \epsilon_{i,v}' \mu_i(v) \\
&\overset{(b)}{=} \log{M} \cdot \max_{i \in [N]} \biggl\{ \sum_{v :s_{i,v} \geq e^{-h}} \biggl(1 - s_{i,v} \cdot \frac{\nu_i(v)}{\mu_i(v)}\biggr) \mu_i(v) + \sum_{v :s_{i,v} < e^{-h}} \mu_{i}(v)\biggr\}\\
&= \log{M} \cdot \max_{i \in [N]} \biggl\{ 1 - \sum_{v \in \{0,1\}^{B}}  s_{i,v} \nu_i(v) + \sum_{v :s_{i,v} < e^{-h}} \nu_{i}(v) s_{i,v}\biggr\} \\
&\leq \log{M} \cdot \max_{i \in [N]} \biggl\{ 1 - \sum_{v \in \{0,1\}^{B}}  s_{i,v} \nu_i(v) + e^{-h}\biggr\},\numberthis \label{ineq:step4-step1}
\end{align*}
where step $\emph{(b)}$ follows from the piecewise definition of $\epsilon_{i,v}'$~\eqref{eq:epsiv-def}.  Expanding the definition of $s_{i,v}$, we have
\[
1 - \sum_{v \in \{0,1\}^{B}} s_{i,v} \nu_i(v) = 1 - \sum_{v \in \{0,1\}^{B}} \nu_i(v) \cdot \int_{\Theta} \Lambda_{i,v}^{(h)}(\theta) \, \pi(\mathrm{d}\theta).
\]
Next, invoking the definition of $\Lambda_{j+1, v}$ in conjunction with the tower property of conditional expectation yields the relation
\begin{align*}
    \sum_{v \in \{0,1\}^{B}} \nu_{i+1}(v) \int_{\Theta} \Lambda_{i+1, v}(\theta) \, \pi(\mathrm{d} \theta) &= \mathbb{E}_{0}\biggl[\int_{\Theta} \Lambda_{i, V_i}^{(h)}(\theta) \frac{\mathrm{d}P_{\theta}}{\mathrm{d} P_0}(X_{i+1}) \, \pi(\mathrm{d}\theta)\biggr] \\&= \sum_{v \in \{0,1\}^{B}} \nu_i(v) \cdot \int_{\Theta} \Lambda_{i,v}^{(h)}(\theta) \, \pi(\mathrm{d} \theta), 
\end{align*}
where the final step follows from independence of the observation $X_{i+1}$ and the state $V_i$ under the null.  Applying this relation several times, we deduce that
\begin{align} \label{ineq:step4-conclusion}
1 - \sum_{v \in \{0,1\}^{B}} \nu_i(v) \cdot \int_{\Theta} \Lambda_{i,v}^{(h)}(\theta) \, \pi(\mathrm{d}\theta) = \sum_{\ell=0}^{i} \sum_{v \in \{0,1\}^{B}} \underbrace{\nu_{\ell}(v) \int_{\Theta} \bigl\{\Lambda_{\ell,v}(\theta) - \Lambda_{\ell,v}^{(h)}(\theta) \bigr\} \, \pi(\mathrm{d}\theta)}_{\text{Deleted likelihood } D_{\ell, v}}.
\end{align}
Note that the deleted likelihood $D_{\ell, v}$ defined in the preceding display is zero if $\Lambda_{\ell, v}(\theta) \leq e^{h}$ for all $\theta \in \Theta$, so that no truncation occurs at iteration $\ell$ in state $v$.  In the next step, we argue that this deleted likelihood remains small throughout the progression of the branching program.  

\paragraph{Step 5: Bounding the deleted likelihood $D_{\ell,v}$.}
We bound the deleted likelihood in two ways depending on $\int_{\Theta} \mathds{1}\{\Lambda_{{\ell}, v}(\theta) > e^{h}\} \, \pi(\mathrm{d}\theta)$, which is the probability that any parameter is truncated at iteration $\ell$ and vertex state $v$.  In particular, if this quantity is smaller than $e^{-2h}$, coarse bounds suffice.  On the other hand, if this quantity is larger than $e^{-2h}$, then vertex state $v$ is informative, and its contribution must be carefully handled.

\medskip
\noindent \emph{Case 1: $\int_{\Theta} \mathds{1}\{\Lambda_{{\ell}, v}(\theta) > e^{h}\} \, \pi(\mathrm{d}\theta) \leq e^{-2h}$.}
We first re-arrange, writing
\[
D_{\ell,v} = \nu_{\ell}(v) \int_{\Theta} \bigl\{\Lambda_{\ell,v}(\theta) - \Lambda_{\ell,v}^{(h)}(\theta) \bigr\} \, \pi(\mathrm{d}\theta) = \nu_{\ell}(v) \int_{\Theta} \Lambda_{\ell, v}(\theta) \cdot \mathds{1}\{\Lambda_{\ell, v}(\theta) > e^h\} \, \pi(\mathrm{d}\theta).
\]
Subsequently, applying the bound $\Lambda_{\ell, v} \leq M e^{h}$ in conjunction with the assumption of the case yields the inequality
\begin{align*}
\nu_{\ell}(v) \int_{\Theta} \Lambda_{\ell, v}(\theta) \cdot \mathds{1}\{\Lambda_{\ell, v}(\theta) > e^h\} \, \pi(\mathrm{d}\theta) &\leq \nu_{\ell}(v) Me^{h} \int_{\Theta} \mathds{1}\{\Lambda_{\ell, v}(\theta) > e^h\} \, \pi(\mathrm{d} \theta) \\
&\leq \nu_{\ell}(v) M e^{-h},
\end{align*}
so that in this case 
\begin{align} \label{ineq:D-ub-case1}
    D_{\ell, v} \leq \nu_{\ell}(v) \cdot Me^{-h}.
\end{align}
We turn now to the second case.

\medskip \noindent \emph{Case 2: $\int_{\Theta} \mathds{1}\{\Lambda_{{\ell}, v}(\theta) > e^{h}\} \, \pi(\mathrm{d}\theta) >  e^{-2h}$.}
In this case, the vertex state $v$ is informative, and a somewhat large fraction of likelihoods are truncated.  We define the distribution $\Pi_{\ell,v}$ over parameters as
\[
\Pi_{\ell, v}(\theta) := \frac{\mathds{1}\{\Lambda_{\ell,v}(\theta) > e^h\}}{\int_{\Theta} \mathds{1}\{\Lambda_{\ell,v}(\theta) > e^h\}\, \pi(\mathrm{d} \theta)}, \quad \text{ for all } \quad \theta \in \Theta.
\]
Crucially, $\Pi_{\ell,v}$ is diffuse in the sense that $\Pi_{\ell,v}(\theta) \leq e^{2h}$,
so $\Pi_{\ell,v} \in \mathcal{F}_{2h}$~\eqref{def:diffuse-densities}.  Equipped with this definition, we write
\begin{align*}
    D_{\ell,v} &= \nu_{\ell}(v) \int_{\Theta} \Lambda_{\ell,v} \mathds{1}\{\Lambda_{\ell,v}(\theta) > e^h\} \, \pi(\mathrm{d} \theta)\\
    &= \nu_{\ell}(v) \int_{\Theta} \Lambda_{\ell, v}(\theta) \Pi_{\ell,v}(\theta) \, \pi(\mathrm{d} \theta) \cdot \int_{\Theta} \mathds{1}\{\Lambda_{\ell,v}(\theta) > e^h\} \, \pi(\mathrm{d}\theta)\\
    &\overset{(c)}{\leq} \nu_{\ell}(v) \int_{\Theta} \Lambda_{\ell, v}(\theta) \Pi_{\ell,v}(\theta) \, \pi(\mathrm{d} \theta) \\
    &= \nu_{\ell}(v) \biggl\{\int_{\Theta} \Lambda_{\ell, v}(\theta) \Pi_{\ell,v}(\theta) \, \pi(\mathrm{d} \theta)\biggr\}^{q} \cdot \biggl\{\int_{\Theta} \Lambda_{\ell, v}(\theta) \Pi_{\ell,v}(\theta) \, \pi(\mathrm{d} \theta)\biggr\}^{1 - q}\\
    &\leq \nu_{\ell}(v) \biggl\{\int_{\Theta} \Lambda_{\ell, v}(\theta) \Pi_{\ell,v}(\theta) \, \pi(\mathrm{d} \theta)\biggr\}^{q} \cdot e^{-(q-1)h} \numberthis\label{ineq:D-ub-case2}
\end{align*}
where step \emph{(c)} follows as $\int_{\Theta} \mathds{1}\{\Lambda_{\ell,v}(\theta) > e^h\} \,\pi(\mathrm{d}\theta) \leq 1$, and the final inequality follows since $\int_{\Theta} \Lambda_{\ell, v}(\theta) \Pi_{\ell,v}(\theta) \pi(\mathrm{d}\theta) > e^h$ and $q \geq 2$ by assumption.  We next define a potential function $\Psi_{\ell, v}$ using the first term in the final inequality of the above display, writing
\[
\Psi_{\ell,v} := \sum_{v' \in \{0,1\}^{B}} \nu_{\ell}(v') \biggl\{\int_{\Theta} \Lambda_{\ell, v'}(\theta) \Pi_{\ell,v}(\theta) \, \pi(\mathrm{d} \theta)\biggr\}^{q},
\]
and claim the following bound, deferring its proof to the end
\begin{align}
    \label{ineq:potential-bound}
    \Psi_{\ell,v}  \leq \{T_{q}(4h)\}^{\ell} \cdot \bigl\{1 + \ell \cdot \bigl(Me^{-h}\bigr)^q\bigr\}.
\end{align}
Taking this inequality for granted, we combine Inequalities~\eqref{ineq:D-ub-case2} and~\eqref{ineq:potential-bound} to obtain the bound
\begin{align} \label{ineq:ub-D-case2-2}
D_{\ell,v} \leq \Psi_{\ell,v} \cdot e^{-(q-1)h} \leq \{T_{q}(4h)\}^{\ell} \cdot \bigl\{1 + \ell \cdot \bigl(Me^{-h}\bigr)^q\bigr\} \cdot e^{-(q-1)h}.
\end{align}

\paragraph{Step 6: Putting the pieces together.}
Combining Inequalities~\eqref{ineq:D-ub-case1} and~\eqref{ineq:ub-D-case2-2} and summing over vertex states $v$ yields
\[
\sum_{v \in \{0,1\}^{B}} D_{\ell,v} \leq Me^{-h} + 2^B \cdot \{T_{q}(4h)\}^{\ell} \cdot \bigl\{1 + \ell \cdot \bigl(Me^{-h}\bigr)^q\bigr\} \cdot e^{-(q-1)h}.
\]
Combining Inequalities~\eqref{ineq:step3-conclusion},~\eqref{ineq:step4-step1}, and~\eqref{ineq:step4-conclusion}, and substituting the preceding inequality into Inequality~\eqref{ineq:step4-conclusion} yields the bound
\begin{align*}
N \cdot \max_{i \in [N]} \; &\sum_{v \in \{0,1\}^{B}} \epsilon_{i,v}' \cdot \mathrm{KL}\left(P_{\rho_{i,v}^{\mathrm{Bad}}}, P_0\right) \cdot \mu_i(v) \\
&\leq N \cdot \log{M} \cdot \max_{i \in [N]} \;\biggl\{e^{-h} + \sum_{\ell=0}^{i} Me^{-h} + 2^B \cdot \{T_{q}(4h)\}^{\ell} \cdot \bigl\{1 + \ell \cdot \bigl(Me^{-h}\bigr)^q\bigr\} \cdot e^{-(q-1)h} \biggr\}\\
&\leq \log{M} \cdot N(N+1) \cdot \biggl\{Me^{-h} + 2^B \cdot \{T_{q}(4h)\}^{N} \cdot \bigl\{1 + N \cdot \bigl(Me^{-h}\bigr)^q\bigr\} \cdot e^{-(q-1)h} \biggr\},
\end{align*}
where the final inequality follows since the term inside the maximum is monotonically increasing in $\ell$ and since $1 < MN$.  Applying the numeric inequalities $N(N+1) \leq 2N^2$ and $q-1 \geq q/2$ for $q \geq 2$ and substituting the above display into Inequality~\eqref{ineq:step3-conclusion} yields
\[
\mathrm{KL}(\mu_N, \nu_N) \leq N \cdot T_{\mathrm{KL}}(2h) + 2\log{M} \cdot N^2 \cdot \biggl\{Me^{-h} + 2^B \cdot \{T_{q}(4h)\}^{N} \cdot \bigl\{1 + N \cdot \bigl(Me^{-h}\bigr)^q\bigr\} \cdot e^{-(q-1)h} \biggr\},
\]
as desired.

\subsubsection{Derivation of equation~\texorpdfstring{\eqref{eq:likelihood-propagation}}{(\ref{eq:likelihood-propagation})}}
By definition, for every $\theta \in \Theta$, $P_{\theta}(V_{i} = v) = \nu_i(v) \cdot \lambda_{i,v}(\theta)$.  Hence by the law of total probability, for every vertex state $v' \in \{0,1\}^{B}$ and parameter $\theta \in \Theta$,
\[
P_{\theta}(V_{i+1} = v') = \sum_{v \in \{0,1\}^{B}} \nu_{i}(v) \lambda_{i,v}(\theta) \int_{\mathcal{X}} P_{\theta}(V_{i+1} = v' \mid V_i = v, X_{i+1} = x) \cdot \frac{\mathrm{d}P_{\theta}}{\mathrm{d}P_0}(x)\, P_0(\mathrm{d} x).
\] 
Consequently, 
\begin{align*}
\lambda_{i+1, v'}(\theta) &= \sum_{v \in \{0,1\}^{B}} \int_{\mathcal{X}} \lambda_{i,v}(\theta) \cdot \frac{\mathrm{d} P_{\theta}}{\mathrm{d} P_0}(x) \cdot \frac{\nu_i(v) P_{\theta}(V_{i+1} = v' \mid V_i = v, X_{i+1} = x)  P_0(\mathrm{d} x)}{\nu_{i+1}(v')} \\
&= \mathbb{E}_0\Bigl[\lambda_{i, V_i}(\theta) \cdot \frac{\mathrm{d} P_{\theta}}{\mathrm{d} P_0}(X_{i+1}) \; \Big \vert \; V_{i+1} = v'\Bigr],
\end{align*}
as desired.

\subsubsection{Proof of Lemma~\ref{lem:decomposition-lemma}}
Since the initial vertex state has a fixed distribution, $\mathrm{KL}(\mu_0, \nu_0) = 0$.  Hence, we decompose
\begin{align} \label{eq:KL-decomp}
\mathrm{KL}(\mu_N, \nu_N) &= \mathrm{KL}(\mu_0, \nu_0) + \sum_{i=0}^{N-1} \mathrm{KL}(\mu_{i + 1}, \nu_{i + 1}) - \mathrm{KL}(\mu_{i}, \nu_{i}) \nonumber \\
&= \sum_{i=0}^{N-1} \mathrm{KL}(\mu_{i + 1}, \nu_{i + 1}) - \mathrm{KL}(\mu_{i}, \nu_{i}),
\end{align}
and bound the difference $\mathrm{KL}(\mu_{i + 1}, \nu_{i + 1}) - \mathrm{KL}(\mu_{i}, \nu_{i})$ for all $0 \leq i \leq N-1$.  Since the vertex states at time $i+1$ are (potentially random) functions of the previous vertex state $V_i$ and the new observation $X_{i+1}$, we apply the data processing inequality to obtain the bound
\[
\mathrm{KL}(\mu_{i+1}, \nu_{i+1}) \leq \mathrm{KL}\Bigl(\mathsf{Law}_{P_{\pi}}(V_i, X_{i+1}), \mathsf{Law}_{P_0}(V_i, X_{i+1})\Bigr),
\]
where $\mathsf{Law}_P(V_i, X_{i+1})$ denotes the joint distribution of $V_i, X_{i+1}$ under $P$ and $P_{\pi}$ denotes the mixture distribution $\int_{\Theta} P_{\theta} \, \pi(\mathrm{d} \theta)$.  Next, recall that by definition, the distribution $P_{\rho_{i,v}}$ denotes the conditional distribution, under the mixture, of the next observation $X_{i+1}$ given that the current vertex state is $v$.  Using this, we write
\begin{align*}
    \mathrm{KL}\Bigl(\mathsf{Law}_{P_{\pi}}(V_i, X_{i+1}), &\mathsf{Law}_{P_0}(V_i, X_{i+1})\Bigr) = \sum_{v \in \{0,1\}^{B}} \mu_{i}(v) \int_{\mathcal{X}} \log\biggl(\frac{\mu_i(v) \cdot P_{\rho_{i,v}}(x)}{\nu_i(v) \cdot P_0(x)}\biggr) \, P_{\rho_{i,v}}(\mathrm{d}x) \\
    &= \sum_{v \in \{0,1\}^{B}} \mu_i(v) \log\biggl(\frac{\mu_i(v)}{\nu_i(v)}\biggr) + \sum_{v \in \{0,1\}^{B}} \mu_i(v) \int_{\mathcal{X}} \log\biggl(\frac{P_{\rho_{i,v}}(x)}{P_0(x)}\biggr)\, P_{\rho_{i,v}}(\mathrm{d}x)\\
    &= \mathrm{KL}(\mu_i, \nu_i) + \sum_{v \in \{0,1\}^{B}} \mathrm{KL}\bigl(P_{\rho_{i,v}}, P_0\bigr) \cdot \mu_i(v).
\end{align*}
Substituting this back into the relation~\eqref{eq:KL-decomp} yields
\[
\mathrm{KL}(\mu_N, \nu_N) \leq \sum_{i=0}^{N-1} \sum_{v \in \{0,1\}^{B}} \mathrm{KL}\bigl(P_{\rho_{i,v}}, P_0\bigr) \cdot \mu_i(v) \leq N \cdot \max_{i \in [N]} \sum_{v \in \{0,1\}^{B}} \mathrm{KL}\bigl(P_{\rho_{i,v}}, P_0\bigr) \cdot \mu_i(v), 
\]
as desired. \hfill $\qed$

\subsubsection{Proof of Inequality~\texorpdfstring{\eqref{ineq:potential-bound}}{(\ref{ineq:potential-bound})}}
We slightly expand the definition of the potential function to allow different observation indices, writing
\begin{align*}
\Psi^{\ell'}_{\ell,v} &= \sum_{v' \in \{0,1\}^{B}} \nu_{\ell'}(v') \biggl\{\int_{\Theta} \Lambda_{\ell', v'}(\theta) \Pi_{\ell,v}(\theta) \, \pi(\mathrm{d} \theta)\biggr\}^{q},
\end{align*}
and using the shorthand $\Psi_{\ell, v} = \Psi_{\ell,v}^{\ell}$.

Invoking the definition of $\Lambda_{\ell,v'}$, we expand
\begin{align*}
\Psi_{\ell,v}^{\ell' + 1} &= \sum_{v' \in \{0,1\}^{B}} \nu_{\ell' + 1}(v') \biggl\{\int_{\Theta} \Lambda_{\ell' + 1, v'}(\theta) \Pi_{\ell,v}(\theta) \, \pi(\mathrm{d} \theta)\biggr\}^{q} \\
&= \sum_{v' \in \{0,1\}^{B}} \nu_{\ell'+1}(v') \biggl\{\int_{\Theta} \mathbb{E}_0\biggl[\Lambda^{(h)}_{\ell', V_{\ell'}}(\theta) \cdot \frac{\mathrm{d} P_{\theta}}{\mathrm{d}P_0}(X_{\ell'+1}) \; \Big \vert \; V_{\ell'+1} = v'\biggr] \Pi_{\ell,v}(\theta) \, \pi(\mathrm{d} \theta)\biggr\}^{q}\\
&= \sum_{v' \in \{0,1\}^{B}} \nu_{\ell'+1}(v') \biggl\{\mathbb{E}_0\biggl[\int_{\Theta} \Lambda^{(h)}_{\ell', V_{\ell'}}(\theta) \cdot \frac{\mathrm{d} P_{\theta}}{\mathrm{d}P_0}(X_{\ell'+1})  \Pi_{\ell,v}(\theta) \, \pi(\mathrm{d} \theta) \; \Big \vert \; V_{\ell'+1} = v'\biggr]\biggr\}^{q} \\
&\leq \sum_{v' \in \{0,1\}^{B}} \nu_{\ell'+1}(v') \mathbb{E}_0\biggl[\biggl\{\int_{\Theta} \Lambda^{(h)}_{\ell', V_{\ell'}}(\theta) \cdot \frac{\mathrm{d} P_{\theta}}{\mathrm{d}P_0}(X_{\ell'+1})  \Pi_{\ell,v}(\theta) \, \pi(\mathrm{d} \theta) \biggr\}^{q} \; \Big \vert \; V_{\ell'+1} = v'\biggr] \\
&= \mathbb{E}_0\biggl[\biggl\{\int_{\Theta} \Lambda^{(h)}_{\ell', V_{\ell'}}(\theta) \cdot \frac{\mathrm{d} P_{\theta}}{\mathrm{d}P_0}(X_{\ell'+1})  \Pi_{\ell,v}(\theta) \, \pi(\mathrm{d} \theta) \biggr\}^{q}\biggr]\,,
\end{align*}
where the penultimate inequality follows from Jensen's inequality and the final step follows from the tower property of conditional expectation.  Applying the tower property once more, this time conditioning on $V_{\ell}$, yields
\begin{align*}
    \mathbb{E}_0\biggl[\biggl\{\int_{\Theta} \Lambda^{(h)}_{\ell', V_{\ell'}}(\theta) \cdot \frac{\mathrm{d} P_{\theta}}{\mathrm{d}P_0}(X_{\ell'+1})  &\Pi_{\ell,v}(\theta) \, \pi(\mathrm{d} \theta) \biggr\}^{q}\biggr] \\
    &= \mathbb{E}_{V_{\ell'}}\mathbb{E}_0\biggl[\biggl\{\int_{\Theta} \Lambda^{(h)}_{\ell', V_{\ell'}}(\theta) \cdot \frac{\mathrm{d} P_{\theta}}{\mathrm{d}P_0}(X_{\ell'+1})  \Pi_{\ell,v}(\theta) \, \pi(\mathrm{d} \theta) \biggr\}^{q}\; \Big\vert \; V_{\ell'} = v'\biggr] \\
    &= \sum_{v' \in \{0,1\}^{B}} \nu_{\ell'}(v') \mathbb{E}_0\biggl[\biggl\{\int_{\Theta} \Lambda^{(h)}_{\ell', v'}(\theta) \cdot \frac{\mathrm{d} P_{\theta}}{\mathrm{d}P_0}(X_{\ell'+1})  \Pi_{\ell,v}(\theta) \, \pi(\mathrm{d} \theta) \biggr\}^{q}\biggr].
\end{align*}
Taken together, the preceding two displays imply the bound
\begin{align} \label{ineq:intermediate-bound-Psi}
\Psi_{\ell, v}^{\ell' + 1} \leq \sum_{v' \in \{0,1\}^{B}} \nu_{\ell'}(v') \mathbb{E}_0\biggl[\biggl\{\int_{\Theta} \Lambda^{(h)}_{\ell', v'}(\theta) \cdot \frac{\mathrm{d} P_{\theta}}{\mathrm{d}P_0}(X_{\ell'+1})  \Pi_{\ell,v}(\theta) \, \pi(\mathrm{d} \theta) \biggr\}^{q}\biggr].
\end{align}
We next split into two cases, depending on the size of the integral $\int_{\Theta} \Lambda_{\ell', v'}^{(h)}(\theta) \Pi_{\ell, v}(\theta) \, \pi(\mathrm{d} \theta)$.

\medskip
\noindent \emph{Case 1: $\int_{\Theta} \Lambda_{\ell', v'}^{(h)}(\theta) \Pi_{\ell, v}(\theta) \, \pi(\mathrm{d} \theta) \geq e^{-h}$.}
In this case, we have
\begin{align} \label{ineq:diffuse-case1}
\frac{\Lambda^{(h)}_{\ell', v'}(\theta)   \Pi_{\ell,v}(\theta)}{\int_{\Theta} \Lambda_{\ell', v'}^{(h)} \Pi_{\ell, v} \, \pi(\mathrm{d} \theta)} \leq e^{4h},
\end{align}
so that it is diffuse.  Hence, continuing from the inequality~\eqref{ineq:intermediate-bound-Psi}, we multiply and divide by $\int_{\Theta} \Lambda_{\ell', v'}^{(h)}(\theta) \Pi_{\ell, v}(\theta) \, \pi(\mathrm{d} \theta)$ to obtain the bound
\begin{align} \label{ineq:bound-Psi-case1}
    \Psi_{\ell, v}^{\ell' + 1} &\leq \sum_{v' \in \{0,1\}^{B}} \nu_{\ell'}(v') \mathbb{E}_0\biggl[\biggl\{\int_{\Theta} \frac{\Lambda^{(h)}_{\ell', v'}(\theta)   \Pi_{\ell,v}(\theta)}{\int_{\Theta} \Lambda_{\ell', v'}^{(h)} \Pi_{\ell, v} \, \pi(\mathrm{d} \theta)} \cdot \frac{\mathrm{d} P_{\theta}}{\mathrm{d}P_0}(X_{\ell'+1})\, \pi(\mathrm{d} \theta) \biggr\}^{q}\biggr] \cdot \biggl\{\int_{\Theta} \Lambda_{\ell', v'}^{(h)} \Pi_{\ell, v} \, \pi(\mathrm{d} \theta)\biggr\}^{q}\nonumber\\
    &\leq \sum_{v' \in \{0,1\}^{B}} \nu_{\ell'}(v') \cdot T_q(4h) \cdot \biggl\{\int_{\Theta} \Lambda_{\ell', v'}^{(h)} \Pi_{\ell, v} \, \pi(\mathrm{d} \theta)\biggr\}^{q}\nonumber\\
    &\leq T_q(4h) \cdot \Psi^{\ell'}_{\ell, v},
\end{align}
where the second inequality follows since the reweighted density in inequality~\eqref{ineq:diffuse-case1} is diffuse and a member of $\mathcal{F}_{4h}$.

\medskip
\noindent \emph{Case 2: $\int_{\Theta} \Lambda_{\ell', v'}^{(h)}(\theta) \Pi_{\ell, v}(\theta) \, \pi(\mathrm{d} \theta) < e^{-h}$.}
In this case, we simply use the likelihood ratio bound from Assumption~\ref{assump:bounded-likelihood}.  In particular, continuing from the inequality~\eqref{ineq:intermediate-bound-Psi}, we deduce that
\begin{align} \label{ineq:bound-Psi-case2}
    \Psi_{\ell, v}^{\ell' + 1} &\leq \sum_{v' \in \{0,1\}^{B}} \nu_{\ell'}(v') \mathbb{E}_0\biggl[\biggl\{\int_{\Theta} \Lambda^{(h)}_{\ell', v'}(\theta) \cdot \frac{\mathrm{d} P_{\theta}}{\mathrm{d}P_0}(X_{\ell'+1})  \Pi_{\ell,v}(\theta) \, \pi(\mathrm{d} \theta) \biggr\}^{q}\biggr] \nonumber\\
    &\leq \sum_{v' \in \{0,1\}^{B}} \nu_{\ell'}(v') \mathbb{E}_0\biggl[\biggl\{\int_{\Theta} \Lambda^{(h)}_{\ell', v'}(\theta) \cdot M \cdot \Pi_{\ell,v}(\theta) \, \pi(\mathrm{d} \theta) \biggr\}^{q}\biggr] \nonumber \\
    &\leq \sum_{v' \in \{0,1\}^{B}} \nu_{\ell'}(v') \bigl(Me^{-h}\bigr)^q \leq \bigl(Me^{-h}\bigr)^q.
\end{align}

\medskip
Combining the bounds~\eqref{ineq:bound-Psi-case1} and~\eqref{ineq:bound-Psi-case2}, we obtain the recursion
\[
\Psi_{\ell, v}^{\ell' + 1} \leq T_q(4h) \cdot \Psi^{\ell'}_{\ell, v} + \bigl(Me^{-h}\bigr)^q.
\]
Since $\Psi_{\ell, v}^0 = 1$ and $T_q(4h) \geq 1$, unrolling this recursion yields the desired result.

\subsection{Public randomness in the single-pass streaming model}
\label{app:public-randomness}

In \Cref{def:single-pass-streaming-main}, the algorithm uses fresh private
randomness at each update and at the output. We additionally allow the
algorithm to read a public seed $Z$ at every step, without charging its
length to the memory budget. The updates
and output then take the form
\[
\begin{aligned}
    V_i &=\mathrm{Upd}(V_{i-1},X_i,i,Z),\\
    \widehat T &=\mathrm{Out}(V_N,Z).
\end{aligned}
\]
All our memory lower bounds continue to hold when for this more general model as well, simply because our lower bounds are stated for a fixed prior. 
Indeed, fixing all the randomness $Z$ of a randomized streaming algorithm $\cA$, including its public and private randomness, yields a deterministic streaming algorithm $\cA_Z$ with the same memory budget. Since our lower bounds are proved against a fixed mixture alternative $\mathbb P_\pi$, we have
the following standard calculations:
\[
\begin{aligned}
&\mathbb P_\pi(\mathcal A=1)-\mathbb P_0(\mathcal A=1)\\
&\quad=\mathbb E_Z\!\left[
\mathbb P_\pi(\mathcal A_Z=1)-\mathbb P_0(\mathcal A_Z=1)
\right]\\
&\quad\leq\sup_{A\text{ deterministic},\,B\text{-bit}}
\bigl\{\mathbb P_\pi(\mathcal A=1)-\mathbb P_0(\mathcal A=1)\bigr\}.
\end{aligned}
\]
Thus, it suffices to establish our distinguishing advantage bounds for deterministic streaming algorithms, as we do in this paper.

\section{Memory-Sample Lower Bounds for NGCA Testing}
\label{sec:ngcatesting}

Our memory argument requires high moments of likelihood mixtures, hence products of directional likelihood ratios. We will iteratively control the products of these likelihood ratios, which will naturally lead to the OU operator.

\begin{assumption}
We impose the following assumptions on the distribution $A$, for $m\in\mathbb{N}$, finite $M\ge1$, and $\constOU>0$:
\begin{enumerate}[
    label=(A\arabic*),
    ref=A\arabic*,
    leftmargin=3.4em,
    itemsep=2pt,
    topsep=4pt
]
    \item\label{assump:bounded-likelihood-app}
    $0\le g_A\le M$.
    \item\label{assump:gaussian-smoothing-app}

For every $0<\rho\le1/\sqrt2$: 
      $\|U_\rho g_A\|_{L^\infty(\gamma)}\le1+\constOU^m\rho^{2m}$.

\end{enumerate}    
\end{assumption}
We refer to these as the bounded likelihood and Gaussian smoothing assumptions, respectively. 
In particular, Assumption~\ref{assump:gaussian-smoothing} implies that for $0<\rho\le1/\sqrt2$
and every $z\in\mathbb R$,
\[
 \mathbb E_G[g_A(\rho z+\sqrt{1-\rho^2}\,G)]
  =(U_\rho g_A)(z)\le\|U_\rho g_A\|_{L^\infty(\gamma)}
  \le1+\constOU^m\rho^{2m}.
\]

\paragraph{Relation to SQ Lower Bounds} Our OU assumption is closely related to the moment-matching conditions used in the statistical query (SQ) lower bounds of Diakonikolas, Kane, and Stewart~\cite[Condition~3.2 and Lemmas~3.4--3.5]{DiaKS17}. 
To obtain an SQ lower bound, they need to control the (average) pairwise likelihood ratios of different directions $\theta, \theta'$.
Writing $\theta'$ as an orthogonal mixture of $\theta$ and $\theta_{\perp}$ (as we also do below), it also leads to OU operator $U_\rho$ acting on $g_A$, where $\rho = |\theta^\top \theta'|$.
Eventually, it suffices to control $\|U_\rho g - 1\|_{L^2(\gamma)}$.
Using a decomposition in Hermite basis, they obtain a good bound on this quantity under just the moment matching alone as a function of $\rho$ and $\chi^2$-divergence.
By contrast, we need to control higher moments of the likelihood ratios and need a stronger assumption.

\subsection{Memory-sample tradeoffs for NGCA} With these assumptions in place, we will now give concrete lower bounds for the NGCA problems by proving an upper bound on the higher moments of diffuse likelihood mixtures.  Our main result is the following theorem.
\begin{theorem}
\label{thm:ngca-polynomial-samples}
Let $M\ge1$, $\constOU>0$, and $m\ge2$ be an integer, and suppose
that $A$ satisfies
Assumptions~(\ref{assump:bounded-likelihood})--(\ref{assump:gaussian-smoothing}).
Consider Problem~\ref{prob:NGCA}
with any integer sample budget $N\ge1$ satisfying
$2\le \constOU(8N)^{1/m}\le d/[1024\log(8MN)]$.
Then every single-pass streaming tester with success probability at least $0.9$ requires
\[
 B=\Omega\!\left(\frac{d^2}{\constOU^2N^{2/m}}\right)
\]
bits of memory. 
\end{theorem}
This theorem, whose proof can be found in Section~\ref{proof:thm-ngca-polynomial-samples}, relies on the general theorem~\Cref{thm:testingmain-temp} in combination with the following upper bound on $T_q(h)$~\eqref{momentbound}, which we obtain using the OU upper bound.

\begin{proposition}
\label{thm:ngcastronghighmoment}
Let $A$ satisfy Assumptions~(\ref{assump:bounded-likelihood})--(\ref{assump:gaussian-smoothing}). For an integer $q\ge1$,
$h\ge0$, and $8q/d\le\delta\le1/2$,
\[
 \log T_q(h)\le q\cdot \left\{(\constOU\delta)^m
       +2M\exp\left(h-\frac{\delta d}{16}\right)\right\}.
\]
\end{proposition}

\subsubsection{Proof of \texorpdfstring{\Cref{thm:ngcastronghighmoment}}{Proposition~\ref{thm:ngcastronghighmoment}}}
Fix $r\in\mathcal F_h$. We first expand the mixture moment $\left\{\int_{\mathbf S^{d-1}}g_A(\theta^\top X)r(\theta)\,\pi(\mathrm{d}\theta)\right\}^q$, then
bound the resulting product for fixed directions, and finally control
the probability that those directions have large projections onto
their predecessors.

\paragraph{Step 1: Expanding the mixture moment.}
Let $X\sim\gamma_d$, and independently draw
$\Theta_1,\ldots,\Theta_q$ i.i.d. from $r\,\mathrm{d}\pi$. Conditional on $X$,
the directions are independent, so
\begin{align*}
 \left\{\int_{\mathbf S^{d-1}}g_A(\theta^\top X)r(\theta)\,\pi(\mathrm{d}\theta)\right\}^q
 &=\prod_{i=1}^q\mathbb E_{\Theta_i}[g_A(\Theta_i^\top X)]=\mathbb E_{\Theta_1,\ldots,\Theta_q}
          \left[\prod_{i=1}^q g_A(\Theta_i^\top X)\,\Big \vert\,X\right].
\end{align*}
Taking expectation over $X$ and applying Tonelli's theorem to interchange the order of integration yields
\[
 \mathbb E_X\left[\left(\int_{\mathbf S^{d-1}}
 g_A(\theta^\top X)r(\theta)\,\pi(\mathrm{d}\theta)\right)^q\right]
 =\mathbb E_{\Theta_1,\ldots,\Theta_q}
       \left[\mathbb E_X\prod_{i=1}^q g_A(\Theta_i^\top X)\right].
\]
We can therefore fix the tuple of directions while analyzing the
inner expectation.

\paragraph{Step 2: Conditioning on the preceding projections.}
Fix $\theta_1,\ldots,\theta_q\in\mathbf S^{d-1}$ and for $i \in \{0,\dots,q\}$, write
$Y_i=\theta_i^\top X$ and let $\mathcal F_i=\sigma(Y_1,\ldots,Y_i)$ denote the $\sigma$-algebra generated by $Y_1, \ldots, Y_i$,
with $\mathcal F_0$ trivial. 
We write
\begin{align*}
    \mathbb E_X\prod_{i=1}^q g_A(\theta_i^\top X) = \mathbb E_X\left[ \prod_{i=1}^{q-1}g_A(Y_i) \cdot \E \left[ g_A(Y_q) | \cF_{q-1}\right] \right]\,
\end{align*}
Note that for fixed $\theta_1, \ldots, \theta_q$, the random variables $Y_i$ are correlated through the shared Gaussian random vector $X$.  In order to find the conditional distribution $Y_i \mid \mathcal{F}_{i-1}$, we decompose
\[
Y_i = \theta_i^{\top} X = \bigl\{\mathrm{Proj}_{\theta_1, \ldots, \theta_{i-1}}\theta_i\bigr\}^{\top} X + \bigl\{\mathrm{Proj}_{\theta_1, \ldots, \theta_{i-1}}^{\perp}\theta_i\bigr\}^{\top} X.
\]
By standard Gaussian conditioning, we note that the first term is $\mathcal{F}_{i-1}$-measurable, and the second term is an independent zero-mean Gaussian with variance $\bigl \|\mathrm{Proj}_{\theta_1, \ldots, \theta_{i-1}}^{\perp}\theta_i\bigr \|_2^2$.  Consequently, we have
\[
Y_i \mid \mathcal{F}_{i-1} = \mathcal{N}(a_i, 1 - \delta_i), \quad \text{ where } \quad a_i = \bigl\{\mathrm{Proj}_{\theta_1, \ldots, \theta_{i-1}}\theta_i\bigr\}^{\top} X \text{ and }
 \delta_i = \bigl \|\mathrm{Proj}_{\theta_1, \ldots, \theta_{i-1}}\theta_i\bigr \|_2^2.\]

\paragraph{Step 3: Bounding the conditional likelihood.}
For $\delta_i>0$, set $\rho_i=\sqrt{\delta_i}$ and
$Z_i=a_i/\rho_i$. 
By the definition of the OU operator, the
conditional Gaussian integral just obtained is
\begin{equation}
 \mathbb E[g_A(Y_i)\mid\mathcal F_{i-1}]  =\mathbb E_{G\sim\gamma}\bigl[g_A\bigl(a_i+\sqrt{1-\delta_i}\,G\bigr)\bigr]  
  =(U_{\rho_i}g_A)(Z_i).
 \label{eq:productexpupperbound}
\end{equation}
As mentioned earlier, for $q=2$, this is same as \cite[Section 3]{DiaKS17}.
Using a uniform upper bound on $U_\rho g_A$,
whenever $0<\delta_i\le\delta\le1/2$,
Assumption (\ref{assump:gaussian-smoothing}) yields
\[
 (U_{\rho_i}g_A)(Z_i)
 \le1+\constOU^m\rho_i^{2m}
 =1+(\constOU\delta_i)^m\le1+(\constOU\delta)^m.
\]
If $\delta_i=0$, then $P_{i-1}\theta_i=0$ and $a_i=0$.
In this case $Y_i$ is an independent standard Gaussian, so its
conditional likelihood expectation is $\int g_A\,\mathrm{d}\gamma=1$.
Thus the same upper bound holds for every $\delta_i\le\delta$.

\paragraph{Step 4: Averaging over the directions.}
For $0\le i\le q$, write $K_0=1$ and
\[
 K_i(\theta_1,\ldots,\theta_i):=
 \mathbb E_X\prod_{j=1}^i g_A(\theta_j^\top X).
\]
When $\delta_i>\delta$, Assumption~(\ref{assump:bounded-likelihood})
bounds the conditional likelihood by $M$. Hence, combining the tower property with the nonnegative nature of the preceding likelihood factors, we obtain the inequality
\begin{equation}
 K_i(\theta_1,\ldots,\theta_i)
 \le\bigl\{1+(\constOU\delta)^m+M\mathbf 1_{\{\delta_i>\delta\}}\bigr\}
       \cdot K_{i-1}(\theta_1,\ldots,\theta_{i-1}).
 \label{eq:ngca-cutoff-decomposition}
\end{equation}
For random directions, write
$\delta_i=\|\operatorname{Proj}_{\operatorname{span}(\Theta_1,\ldots,\Theta_{i-1})}
\Theta_i\|_2^2$. We average over the last direction first, using
the following conditional tail bound.
\begin{proposition}
\label{proposition:large-correlations}
Under the assumptions of Proposition~\ref{thm:ngcastronghighmoment}, suppose that $\Theta_1,\ldots,\Theta_q \overset{\mathrm{iid}}{\sim} r\,\mathrm{d}\pi$.  For every
$1\le i\le q$,
\[
 \Prb\bigl(\delta_i>\delta\mid\Theta_1,\ldots,\Theta_{i-1}\bigr)
 \le 2e^{h-d\delta/16}.
\]
\end{proposition}
Since $K_{i-1}$ does not depend on $\Theta_i$, taking the conditional expectation of~\eqref{eq:ngca-cutoff-decomposition} and applying Proposition~\ref{proposition:large-correlations} yields
\[
 \mathbb E_{\Theta_i}[K_i\mid\Theta_1,\ldots,\Theta_{i-1}]
 \le\bigl\{1+(\constOU\delta)^m+2Me^{h-d\delta/16}\bigr\} \cdot K_{i-1}(\Theta_1,\ldots,\Theta_{i-1}).
\]
Unrolling this bound and taking the supremum over $r \in \mathcal{F}_h$, we deduce the inequality
\[
T_q(h) \leq \bigl\{1+(\constOU\delta)^m+2Me^{h-d\delta/16}\bigr\}^{q}.
\]
In turn, applying the numeric inequality $\log(1 + x) \leq x$ yields 
\begin{equation}
 \log T_q(h)\leq q\cdot \bigl\{(\constOU\delta)^m+2Me^{h-d\delta/16}\bigr\},
 \label{eq:ngca-highmoment-final}
\end{equation}
as desired.

It remains to prove Proposition~\ref{proposition:large-correlations}, which we do presently.

\begin{proof}[Proof of \Cref{proposition:large-correlations}]
Let $U_{i-1} = \mathrm{span}(\Theta_1, \ldots, \Theta_{i-1})$.  We expand and invoke the fact that $r \leq e^{h}$ since $r \in \mathcal{F}_h$ to obtain
\begin{align}\label{ineq:prop-large-correlation-firststep}
\Prb\bigl(\delta_i>\delta\mid\Theta_1,\ldots,\Theta_{i-1}\bigr)
 &=\int_{\mathbf{S}^{d-1}}\mathds1\bigl\{\|\operatorname{Proj}_{U_{i-1}}\theta\|_2^2>\delta\bigr\}
                 r(\theta)\,\pi(\mathrm{d}\theta)\nonumber\\
 &\le e^h \cdot \Prb_{\Theta\sim\pi}
                 \bigl(\|\operatorname{Proj}_{U_{i-1}}\Theta\|_2^2>\delta\bigr).
\end{align}
It thus suffices to understand the projection of a random direction onto a fixed subspace.  To this end, let $U\subseteq\mathbb R^d$ denote a subspace of dimension $k\le q$.
If $W\sim\gamma_d$, then $\Theta=W/\|W\|_2$ is uniform on the sphere.  Further, from the containment
\[
 \bigl\{\|\operatorname{Proj}_U\Theta\|_2^2>\delta\bigr\}
 \subseteq \bigl\{\|W\|_2^2<d/2\bigr\}
       \cup \bigl\{\|\operatorname{Proj}_U W\|_2^2>\delta d/2\bigr\},
\]
we deduce
\begin{equation}
 \Prb_{\Theta\sim\pi}(\|\operatorname{Proj}_U\Theta\|_2^2>\delta)
 \le\Prb(\|W\|_2^2<d/2)
       +\Prb(\|\operatorname{Proj}_U W\|_2^2>\delta d/2).
 \label{eq:ngca-projection-decomposition}
\end{equation}
For $Z\sim\chi_n^2$, the Laurent--Massart inequalities
\cite[Section~4.1, (4.3)--(4.4)]{LM00} give, for $t>0$,
\begin{align}
 \Prb(Z\le n-2\sqrt{nt})&\le e^{-t},\notag\\
 \Prb(Z\ge n+2\sqrt{nt}+2t)&\le e^{-t}.
 \label{eq:laurent-massart}
\end{align}
Apply the lower-tail inequality with $n=d$ and $t=d/16$ to get
$\Prb(\|W\|_2^2<d/2)\le e^{-d/16}$.
If $k=0$ the projection event is empty. Otherwise, apply the
upper-tail inequality with $n=k$ and $t=\delta d/16$.
Since $\delta d\ge8q\ge8k$,
\[
 k+2\sqrt{kt}+2t\le2k+3t
 \le\frac{\delta d}{4}+\frac{3\delta d}{16}
 =\frac{7\delta d}{16}<\frac{\delta d}{2}.
\]
Thus $\Prb(\|\operatorname{Proj}_U W\|_2^2>\delta d/2)
\le e^{-\delta d/16}$, and~\eqref{eq:ngca-projection-decomposition}
implies
\begin{equation}
 \Prb_{\Theta\sim\pi}(\|\operatorname{Proj}_U\Theta\|_2^2>\delta)
 \le e^{-d/16}+e^{-\delta d/16}\le2e^{-\delta d/16}.
 \label{eq:ngca-projection-tail}
\end{equation}
Substituting this into the inequality~\eqref{ineq:prop-large-correlation-firststep} yields the desired result.
\end{proof}
\subsubsection{Proof of~\texorpdfstring{\Cref{thm:ngca-polynomial-samples}}{Theorem~\ref{thm:ngca-polynomial-samples}}}\label{proof:thm-ngca-polynomial-samples}
\begin{proof}
We divide our proof into three steps.  First, we bound the quantity $T_{KL}$~\eqref{klbound}.  Then, using this in conjunction with the bound on $T_{q}$~\eqref{momentbound} from Proposition~\ref{thm:ngcastronghighmoment}, we apply Theorem~\ref{thm:testingmain-temp} and choose parameters appropriately.  Finally, we convert the $\mathrm{KL}$ bound from the previous step to obtain a memory-sample tradeoff.

\paragraph{Step 1: Bounding $T_{KL}$.} 
Note that for any distributions $P$ and $Q$, it holds that $\mathrm{KL}(P,Q) \leq \log(\chi^2(P,Q) + 1)$.  Hence, $T_{\mathrm{KL}}(2h) \leq \log T_2(2h)$.  Moreover, taking $\delta = 128h/d$ and $q =2$, we apply Proposition~\ref{thm:ngcastronghighmoment} to deduce that for any $1 \leq h \leq d/256$,
\begin{align} \label{ineq:KL-bound-ngca}
 T_{\mathrm{KL}}(2h) \leq \log T_2(2h)\le 2\constOU^m\left(\frac{128h}{d}\right)^m+4Me^{-6h}.
\end{align}

\paragraph{Step 2: Choosing Parameters.} 
We take
\[
h = \frac{d}{128\constOU(8N)^{1/m}},
\]
noting that the assumption $\constOU(8N)^{1/m} \geq 2$ implies $h \leq d/256$.  Next, substituting the $\mathrm{KL}$ bound~\eqref{ineq:KL-bound-ngca} into Theorem~\ref{thm:testingmain-temp} yields
\begin{align} \label{ineq:step2-kl-bound-initial}
    \mathrm{KL}(\mu_n, \nu_n) &\leq 2\constOU^m 128^m N\biggl(\frac{h}{d}\biggr)^m + 4NMe^{-6h} + \nonumber\\
    &+8M^2N^2
\left[
e^{-h}
+ \exp\!\left\{
B\log2+N\log T_q(4h)-\frac{qh}{2}
\right\} \cdot 
\bigl\{1+N(Me^{-h})^q\bigr\}
\right].
\end{align}
Note that our choice of $h$ implies that
\[
2\constOU^{m} 128^{m} N \biggl(\frac{h}{d}\biggr)^{m} = \frac{1}{4}.
\]
Moreover, from the assumption $\constOU(8N)^{1/m}\le d/[1024\log(8MN)]$, we deduce that $h \geq 8\log(8MN)$, whence $8M^2N^2e^{-h}\le1/8$.  Additionally, since $h \geq \log(MN)$, it holds that $1 + N(Me^{-h})^q \leq 2$ for every integer $q \geq 2$.  Consequently, the inequality~\eqref{ineq:step2-kl-bound-initial} simplifies to
\begin{equation}
\mathrm{KL}(\mu_N, \nu_N)
\le 
\frac{3}{8} 
+ 16 M^2N^2\exp\!\left(
B\log2+N\log T_q(4h)-\frac{qh}{2}
\right).
\label{eq:ngca-poly-final-testing}
\end{equation}
Hence, to rule out $B = O(qh)$, it suffices to keep $N\log T_q(4h)$ a small fraction of $qh$. Towards this, choose
\[
 \delta=\frac{128h}{d} \quad \text{ and } \quad q=\left\lfloor\frac{d\delta}{16}\right\rfloor
 =\lfloor 8h\rfloor.
\]
Since $h\ge2$, we have $2\le q\le d\delta/16=8h$ and
$q\ge d\delta/32=4h$. Also, $\delta\le1/2$ and
$8q/d\le\delta/2\le\delta$, so applying \Cref{thm:ngcastronghighmoment} yields
\begin{align*}
 \log T_q(4h)
 &\le q(\constOU\delta)^m+2Mq\exp\biggl(4h-\frac{d\delta}{16}\biggr) =q(\constOU\delta)^m+2Mq e^{-4h}.
\end{align*}
Our choice of $h$ gives $N(\constOU\delta)^m=1/8$. Consequently,
\begin{align*}
 N\log T_q(4h)
 \le \constOU^mNq\delta^m+2MNq e^{-4h} =\frac q8+2MNq e^{-4h}
 \le\frac{qh}{8},
\end{align*}
where we used $h\ge2$ and $h\ge8\log(8MN)$, bounding the first and second terms by $qh/16$ each.  Substituting this into the inequality~\eqref{eq:ngca-poly-final-testing}, we obtain
\begin{equation}
\mathrm{KL}(\mu_N, \nu_N)
\le 
\frac{3}{8} 
+ 16 M^2N^2\exp\!\left(
B\log2-\frac{3qh}{8}
\right).
\label{eq:ngca-poly-final-testing-2}
\end{equation}

\paragraph{Step 3: Deriving the memory lower bound.} 
We aim to show that $B = \Omega(qh)$ is required.  To this end, suppose that $B \leq \frac{qh}{8\log{2}}$.  Under this assumption, we deduce from inequality~\eqref{eq:ngca-poly-final-testing-2} that
\[
\mathrm{KL}(\mu_N, \nu_N) \leq \frac{3}{8} + 16M^2N^2e^{-qh/4}.
\]
Since our choice of $h$ satisfies $h \geq 8\log(8MN)$ and by assumption $q \geq 2$, 
\[
16M^2N^2e^{-qh/4}
\le16M^2N^2(8MN)^{-4}
\le\frac1{256}.
\]
Consequently, under the assumption $B \leq \frac{qh}{8\log{2}}$, we have $\mathrm{KL}(\mu_N, \nu_N) \leq 1/2$ so that by Pinsker's inequality $\mathrm{TV}(\mu_N, \nu_N) \leq 1/2$, so the success of any tester is at most $3/4$, which contradicts the assumed success probability.  Hence, it holds that $B = \Omega(qh)$, and the parameter choices yield
\begin{align*}
 B&>\frac{qh}{8\log 2}
 \ge\frac{h^2}{2\log 2}
 =\Omega\!\left(\frac{d^2}{\constOU^2N^{2/m}}\right),
\end{align*}
where $8^{2/m}\le8$ because $m\ge2$; thus the implicit constant is universal.
\end{proof}

\subsection{Moment matching from Gaussian smoothing}\label{subapp:restricted-ngca-assumptions-discussion}

We show that Assumption~(\ref{assump:gaussian-smoothing}) forces $A$ to match the first $2m-1$ moments of $\gamma$.

\begin{theorem}
\label{thm:appb-ou-moment-matching}
Let $A\ll\gamma$ be a probability distribution and $m\ge1$ an integer. If $A$ satisfies Assumption~\ref{assump:gaussian-smoothing}, then $A$ has finite moments of every order and for $0\le j\le2m-1$, $\mathbb E_{X\sim A}X^j=\mathbb E_{G\sim\gamma}G^j$.
\end{theorem}
\begin{proof}
Recall that $g_A = \mathrm{d}A/\mathrm{d}\gamma$. Positivity,~\eqref{eq:ou-gaussian-invariance}, and~\eqref{assump:gaussian-smoothing} give $U_\rho g_A\ge0$, and the following:
\begin{align*}
     \int U_\rho g_A\,d\gamma=\int g_A d\gamma = 1, \text{ and } \,\, U_\rho g_A\le1+\constOU^m\rho^{2m}.
\end{align*}
Let $X\sim A$ and $G\sim\gamma$ be independent. By \eqref{eq:oulikelihoodeval}, $Y=X/2+\sqrt3\,G/2$ has likelihood ratio $U_{1/2} g_A$ relative to $\gamma$. Since $U_{1/2} g_A$ is bounded,
\begin{align*}
    \mathbb E|Y|^j\le\|U_{1/2} g_A\|_{L^\infty(\gamma)}\mathbb E_{\gamma}|G|^j<\infty
\end{align*}
for every integer $j\ge1$. The inequality $|X|\le2|Y|+\sqrt3\,|G|$ therefore proves finiteness of all absolute moments of $A$. Since $\int(U_\rho g_A-1)\,d\gamma=0$,
\begin{equation}
 \|U_\rho g_A-1\|_{L^{1}(\gamma)}
 =2\int(U_\rho g_A-1)_+\,d\gamma
 \le2\constOU^m\rho^{2m}.
 \label{eq:appb-density-l1}
\end{equation}
For sufficiently small $\rho$, we also have
$\constOU^m\rho^{2m}\le1$, and hence $\|U_\rho g_A-1\|_{L^\infty(\gamma)}\le1$.

Fix $1\le j\le2m-1$. Equations~\eqref{eq:oulikelihoodeval} and~\eqref{eq:appc-hermite-eigenfunction} give
\begin{equation}
 \int(U_\rho g_A-1)\mathrm{he}_j\,d\gamma
 =\mathbb E_{X\sim A}[(U_\rho\mathrm{he}_j)(X)]
 =\rho^j\mathbb E_{X\sim A}\mathrm{he}_j(X).
 \label{eq:appb-hermite-pairing}
\end{equation}
The finite moments established above justify these expectations.
H\"older's inequality with conjugate exponents $4m$ and $4m/(4m-1)$,
followed by \eqref{eq:appb-density-l1}, now gives
\begin{align*}
 \rho^j|\mathbb E_A\mathrm{he}_j|
 &\le\|\mathrm{he}_j\|_{L^{4m}(\gamma)}\,
            \|U_\rho g_A-1\|_{L^{4m/(4m-1)}(\gamma)}\\
 &\le\|\mathrm{he}_j\|_{L^{4m}(\gamma)}\,
            \|U_\rho g_A-1\|_{L^{1}(\gamma)}^{\,1-1/(4m)}\\
 &\le\|\mathrm{he}_j\|_{L^{4m}(\gamma)}
       (2\constOU^m)^{1-1/(4m)}\rho^{\,2m-1/2}.
\end{align*}
The second inequality uses $\|U_\rho g_A-1\|_{L^\infty(\gamma)}\le1$. Dividing by $\rho^j$ and letting $\rho\downarrow0$ gives $\mathbb E_A\mathrm{he}_j=0$, since $2m-1/2-j\ge1/2$. Finally, $\mathrm{he}_0,\ldots,\mathrm{he}_{2m-1}$ span the polynomials of degree at most $2m-1$. Their expectations therefore agree under
$A$ and $\gamma$, proving the claim.
\end{proof}

\subsection{Upper bounds for NGCA}\label{app:upperbounds_ngca}
We describe two simple testers and discuss the tightness of our results. For pedagogical clarity in the discussion of the following upper bounds, we keep $\mathrm{TV}(A, \gamma)$ a constant independent of $d$.

\paragraph{Low-samples tester.} This naive algorithm stores all $N$ samples in memory. Since the samples are real valued, we need to store each coordinate upto $\log d$ bits to avoid significant error due to floating point precision. This requires $O(Nd \log d)$ bits of memory. The goal is to exhaustively search through all the possible hidden directions $\theta \in \Theta = \mathbf{S}^{d-1}$ and return $H_0$ only if for no direction $\theta$, the samples appear to be distributed according to $A$ along $\theta$. To that end, for each $\theta$ (by considering a net of directions over $\mathbf{S}^{d-1}$ appropriately), the algorithm computes $\theta^\top X_i$ for all $1 \leq i \leq N$. Let $S=\{y\in\R:g_A(y)>1\}$. Then among the computed projections $\theta^\top X_i$, it computes the fraction that lie in $S$. In expectation, under $H_0$, this fraction is $\gamma(S)$ whereas under $H_1$ it is $A(S) = \gamma(S)+\mathrm{TV}(A, \gamma)$ for the true $\theta$. Therefore if for some $\theta$ this fraction exceeds $\gamma(S)+\mathrm{TV}(A,\gamma)/2$, it rejects the null and outputs $H_1$. Otherwise it outputs $H_0$. This is the Scheff\'e test (see, for example, \cite{DevLug01}) applied along every direction, and it succeeds with $N = \widetilde{O}(d)$ samples under mild regularity properties of the set $S$, which is satisfied by all of the examples considered here. Hence, this tester requires $O(d^2\log d)$ bits of memory. At this sample size our lower bound gives $B=\Omega(d^{2-2/m})$, so storing the samples is optimal up to a factor of $d^{2/m}\log d$, and this gap vanishes as $m$ grows.

\paragraph{Low-memory tester.} At the other extreme, this tester draws a random unit direction $u$ and considers only the projections $u^\top X_i$ of the samples. Under $H_0$, $u^\top X_i$ follows $\gamma$, while under $H_1$ it is distributed as $(u^\top\theta)\cdot A+\sqrt{1-(u^\top\theta)^2}\cdot \gamma$. The tester keeps a running average of $\mathrm{he}_{2m}(u^\top X_i)$, where $\mathrm{he}_{2m}$ is the normalized Hermite polynomial of degree $2m$, which has mean zero and variance one under $\gamma$. Since $A$ matches the first $2m-1$ moments of $\gamma$ but not the $2m$-th, this average has mean zero under $H_0$ and mean $(u^\top\theta)^{2m}\cdot \mathbb E_{Y\sim A}\mathrm{he}_{2m}(Y) \ne 0$ under $H_1$. A random direction has $(u^\top\theta)^2\ge1/(2d)$ with constant probability using the Paley--Zygmund inequality, in which case the mean is at least $ \mathbb E_{Y\sim A}\mathrm{he}_{2m}(Y)\cdot(2d)^{-m}$ in absolute value. The tester outputs $H_1$ if the absolute value of the average is more than $\mathbb E_{Y\sim A}\mathrm{he}_{2m}(Y) \cdot(2d)^{-m}/2$, and $H_0$ otherwise, and repeating this with a constant number of independent directions boosts the success probability. The fluctuations are of order $1/\sqrt N$, so this tester succeeds with $N=O(d^{2m})$ samples. As in the low-samples tester, the running average must be stored so that floating point errors are below $O(d^{-m})$, so it uses $O(m\log d)$ bits of working memory. Note that a direct implementation of the algorithm requires $O(d)$ memory to store the random direction $u$. However, since the algorithm only needs a guarantee on $(u^\top\theta)^2$ from the random direction $u$ which can be obtained using a second moment bound on  $(u^\top\theta)^2$, instead of using a fully random $u$ it suffices to use a pseudorandom $u$ with $4$-wise independent co-ordinates. Such a $u$ can be generated on demand from a random seed of length $O(\log d)$ \cite{Vadhan12}.  Therefore the low-memory algorithm runs with total memory $O(m\log d)$.  Our lower bound shows that with polylogarithmic memory, any tester needs $N\ge d^{\Omega(m)}$ samples, so this bound is tight up to constants in the exponent.

Testers for the intermediate memory-samples regime are not known and we leave the design of the upper bounds in this regime to future work.

\section{Memory-sample lower bounds for batched streaming}
\label{app:batched-streaming}

In this section, we consider a single-pass tester that receives $N=bn$ samples in $n$ batches
of size $b$. We first give the batched version of Theorem~\ref{thm:testingmain-temp}.
We then bound the likelihood moments of one batch for NGCA and derive the
corresponding memory-sample tradeoff.

\subsection{The general testing framework}
\label{sec:batched-general}

Write $\mathbf X_i=(X_{(i-1)b+1},\ldots,X_{ib})$ for the $i$th batch.
As in Definition~\ref{def:single-pass-streaming-main}, the tester starts in
a fixed state $V_0\in\{0,1\}^B$, uses fresh randomness $U_i$ to update
$V_i=\mathrm{Upd}(V_{i-1},\mathbf X_i,i,U_i)$, and outputs
$\widehat T=\mathrm{Out}(V_n,U_{\mathrm{out}})$.
The update may use all $b$ samples jointly and perform arbitrary computation.
Only the $B$ bits in $V_i$ are available to the next update.
We write $\mu_i,\nu_i$ for the laws in~\eqref{eq:mu-nu-def} after $i$ batches.

Under the null, the batches are independent with law $P_0^{\otimes b}$.
Under the mixture alternative we draw $\theta\sim\pi$ once. Conditional
on $\theta$, the batches are independent with law $P_\theta^{\otimes b}$.
Write $L_\theta=\mathrm{d}P_\theta/\mathrm{d}P_0$. For a density $f$ with
respect to $\pi$, the batch mixture corresponding to~\eqref{def:mixture-notation}
and its likelihood ratio are
\begin{equation}
    \begin{aligned}
         P_f^{[b]} &:= \int_\Theta P_\theta^{\otimes b}\,f(\theta)\,\pi(\mathrm{d}\theta),\\
         L_f^{[b]}(x_{1:b}) &:=
         \frac{\mathrm{d}P_f^{[b]}}{\mathrm{d}P_0^{\otimes b}}(x_{1:b})
         =\int_\Theta \prod_{t=1}^b L_\theta(x_t)\,f(\theta)\,\pi(\mathrm{d}\theta).
    \end{aligned}
    \label{eq:batched-mixture}
\end{equation}
The integral is outside the product because every sample in the batch
uses the same $\theta$. With $\mathcal F_h$ as in~\eqref{def:diffuse-densities},
the quantities corresponding to~\eqref{klbound} and~\eqref{momentbound} are
\begin{equation}
    \begin{aligned}
         T_{\mathrm{KL}}^{[b]}(h)
         &:=\sup_{f\in\mathcal F_h}\mathrm{KL}(P_f^{[b]},P_0^{\otimes b}),
         \\
         T_q^{[b]}(h)
         &:=\sup_{f\in\mathcal F_h}\mathbb E_{X_{1:b}\sim P_0^{\otimes b}}
                     \bigl[L_f^{[b]}(X_{1:b})^q\bigr].
    \end{aligned}
    \label{eq:batched-bounds}
\end{equation}

\begin{proposition}
\label{prop:batched-testing}
Let $q\ge2$, $h\ge1$, and suppose that $0\le L_\theta\le M$ for every
$\theta\in\Theta$. Every single-pass tester with $B$ bits
of memory between batches satisfies
\begin{align}
 \mathrm{KL}(\mu_n,\nu_n)
 &\le n\,T_{\mathrm{KL}}^{[b]}(2h)
      +\log M^b\,\Bigl(ne^{-h}+2n^2\Bigl[M^b e^{-h} \nonumber\\
 &\hspace{35mm}
      +2^B\bigl(T_q^{[b]}(4h)\bigr)^n e^{-qh/2}
         \bigl\{1+n(M^b e^{-h})^q\bigr\}\Bigr]\Bigr).
 \label{eq:batched-testing}
\end{align}
\end{proposition}

\begin{proof}
Apply Theorem~\ref{thm:testingmain-temp} to the observation space
$\mathcal X^b$, the null $P_0^{\otimes b}$, and the alternatives
$\{P_\theta^{\otimes b}:\theta\in\Theta\}$. This branching program has
$n$ layers of updates and $2^B$ possible states per layer. Its
one-observation likelihood ratio is
$L_\theta^{[b]}(x_{1:b}):=\prod_{t=1}^b L_\theta(x_t)\le M^b$.
The two quantities in the theorem are therefore exactly~\eqref{eq:batched-bounds},
which gives~\eqref{eq:batched-testing}.
\end{proof}

To see where batching enters the truncation argument, fix a state $v$
with $\mu_i(v)>0$ and write
$\rho_{i,v}(\theta)=P_\theta(V_i=v)/\mu_i(v)$ as in the single-sample proof.
The conditional law of $\mathbf X_{i+1}$ at $v$ under the mixture is
$P_{\rho_{i,v}}^{[b]}$. In the likelihood update~\eqref{eq:likelihood-propagation},
the corresponding truncated recursion at a state $v'$ with $\nu_{i+1}(v')>0$ is
\[
 \Lambda_{i+1,v'}(\theta)
 =\mathbb E_0\!\left[
   \Lambda_{i,V_i}^{(h)}(\theta)L_\theta^{[b]}(\mathbf X_{i+1})
    \,\middle|\, V_{i+1}=v'\right],
 \qquad
 \Lambda_{i,v}^{(h)}=\Lambda_{i,v}\,\mathbf 1\{\Lambda_{i,v}\le e^h\}.
\]
Thus one truncation is made at each batch boundary, and
$\Lambda_{i+1,v'}(\theta)\le M^b e^h$. If the surviving mass
$s_{i,v}=\int_\Theta\Lambda_{i,v}^{(h)}\,\mathrm{d}\pi$ is at least $e^{-h}$,
the normalized density $\Lambda_{i,v}^{(h)}/s_{i,v}$ is bounded by $e^{2h}$
on $\Theta$. This accounts for the argument $2h$ in the KL term of~\eqref{eq:batched-testing}.

\subsection{Memory-sample tradeoffs for NGCA under batched streaming}
\label{sec:batched-ngca}

Feldman and Ghazi~\cite[Section~4.1]{FeldmanGhazi2017} show that, for
families with uniformly bounded likelihood ratios, a lower bound on the unary randomized SQ dimension gives a lower bound on the $b$-wise
dimension with a loss depending on the batch size, the likelihood bound, and the query tolerance. For NGCA, the analogous question is how the higher-moment bound of Proposition~\ref{thm:ngcastronghighmoment} changes when a tester sees
$b$ samples at once. We answer the question in this section.

Take $P_0=\gamma_d$, $P_\theta=P_{A,\theta}$, and
$\pi=\mathrm{Unif}(\mathbf S^{d-1})$ as in Problem~\ref{prob:NGCA}.
Writing $\gamma=\mathcal N(0,1)$ and $g_A=\mathrm{d}A/\mathrm{d}\gamma$,
we have $L_\theta(x)=g_A(\theta^\top x)$.

\begin{theorem}
\label{thm:batched-ngca}
Let $M\ge1$, $\constOU>0$, and $m\ge2$ be an integer. Suppose that $A$ satisfies
Assumptions~(\ref{assump:bounded-likelihood})--(\ref{assump:gaussian-smoothing}).
Let $n,b\ge1$ be integers, write $N=bn$, and suppose that
\begin{equation}
  2\le \constOU(8N)^{1/m}\le\frac{d}{1024\log(8nM^b)}.
 \label{eq:batched-range}
\end{equation}
Every single-pass tester for Problem~\ref{prob:NGCA} that receives batches
of size $b$ and succeeds with probability at least $0.9$ under the null
and under each alternative requires
\[
 B=\Omega\!\left(\frac{d^2}{\constOU^2N^{2/m}}\right)
\]
bits of memory between batches.
\end{theorem}

For $b=1$ this is Theorem~\ref{thm:ngca-polynomial-samples}. For general $b$,
the main change in the proof is the following analogue of
Proposition~\ref{thm:ngcastronghighmoment}.

\begin{proposition}
\label{prop:batched-ngca-moment}
Under Assumptions~(\ref{assump:bounded-likelihood})--(\ref{assump:gaussian-smoothing}),
for every integer $q\ge1$, $H\ge0$, and $8q/d\le\delta\le1/2$,
\begin{equation}
 \log T_q^{[b]}(H)\le
 q\left\{b(\constOU\delta)^m+2M^b\exp\!\left(H-\frac{d\delta}{16}\right)\right\}.
 \label{eq:batched-ngca-moment}
\end{equation}
\end{proposition}

\begin{proof}
Fix $r\in\mathcal F_H$. Draw $\Theta_1,\ldots,\Theta_q$ independently from
$r\,\mathrm{d}\pi$, independently of the batch $X_{1:b}\sim\gamma_d^{\otimes b}$.

\paragraph{Step 1. Expanding the mixture moment.}
For fixed directions $\theta_1,\ldots,\theta_i$, put $K_0=1$ and
$K_i(\theta_1,\ldots,\theta_i)
=\mathbb E_{X\sim\gamma_d}\prod_{j=1}^i g_A(\theta_j^\top X)$.
Expanding the $q$th power in~\eqref{eq:batched-mixture} and applying Tonelli's
theorem gives
\begin{align}
 \mathbb E_{X_{1:b}}\bigl[L_r^{[b]}(X_{1:b})^q\bigr]
 &=\mathbb E_{\Theta_{1:q}}\!
    \left[\prod_{t=1}^b\mathbb E_{X_t\sim\gamma_d}
      \prod_{j=1}^q g_A(\Theta_j^\top X_t)\right]
 =\mathbb E_{\Theta_{1:q}}\bigl[K_q(\Theta_1,\ldots,\Theta_q)^b\bigr].
 \label{eq:batched-replicas}
\end{align}
Here all $b$ samples use the same tuple $\Theta_1,\ldots,\Theta_q$.
Their Gaussian integrals factor after conditioning on this tuple.

\paragraph{Step 2. Conditioning on the preceding projections.}
For fixed directions and $X\sim\gamma_d$, let
$S_{i-1}=\mathrm{span}(\theta_1,\ldots,\theta_{i-1})$, with $S_0=\{0\}$,
and let $P_{i-1}$ denote orthogonal projection onto $S_{i-1}$. Put
\[
 Y_i=\theta_i^\top X,\qquad
 \mathcal F_{i-1}=\sigma(Y_1,\ldots,Y_{i-1}),\qquad
 a_i=(P_{i-1}\theta_i)^\top X,\qquad
 \delta_i=\|P_{i-1}\theta_i\|_2^2 .
\]
The component of $\theta_i$ perpendicular to $S_{i-1}$ contributes an
independent Gaussian of variance $1-\delta_i$. Thus, conditional on
$\mathcal F_{i-1}$, $Y_i$ has law $\mathcal N(a_i,1-\delta_i)$.
For $0<\delta_i\le\delta$, we have $a_i/\sqrt{\delta_i}\sim\gamma$.
Applying the OU bound in Assumption~\ref{assump:gaussian-smoothing} gives
\[
 \mathbb E[g_A(Y_i)\mid\mathcal F_{i-1}]
 =(U_{\sqrt{\delta_i}}g_A)(a_i/\sqrt{\delta_i})
 \le 1+(\constOU\delta_i)^m\le 1+(\constOU\delta)^m .
\]
When $\delta_i=0$, the conditional expectation is $\int g_A\,\mathrm{d}\gamma=1$.
When $\delta_i>\delta$, it is at most $M$ by Assumption~\ref{assump:bounded-likelihood}.
Since the preceding likelihood factors are nonnegative and
$\mathcal F_{i-1}$-measurable, the tower property gives, for fixed directions,
\begin{equation}
 K_i^b\le K_{i-1}^b
 \begin{cases}
   [1+(\constOU\delta)^m]^b, & \delta_i\le\delta,\\
   M^b, & \delta_i>\delta .
 \end{cases}
 \label{eq:batched-direction-cases}
\end{equation}

\paragraph{Step 3. Averaging over the directions.}
For the random directions, Proposition~\ref{proposition:large-correlations}
gives $\mathbb P(\delta_i>\delta\mid\Theta_1,\ldots,\Theta_{i-1})
\le 2\exp(H-d\delta/16)$. The event depends only on the directions,
so a single application of this bound in~\eqref{eq:batched-direction-cases} gives
\[
 \mathbb E[K_i^b\mid\Theta_1,\ldots,\Theta_{i-1}]
 \le K_{i-1}^b\bigl([1+(\constOU\delta)^m]^b+2M^b e^{H-d\delta/16}\bigr).
\]
Iterating from $K_0=1$, using~\eqref{eq:batched-replicas}, and taking the
supremum over $r$ yields
$T_q^{[b]}(H)\le([1+(\constOU\delta)^m]^b+2M^b e^{H-d\delta/16})^q$.
The claimed bound follows from $\log((1+x)^b+y)\le bx+y$ for $x,y\ge0$.
\end{proof}

\begin{proof}[Proof of Theorem~\ref{thm:batched-ngca}]
In~\eqref{eq:batched-ngca-moment}, the smoothing term for a batch is
$b(\constOU\delta)^m=(C_b\delta)^m$, where $C_b=b^{1/m}\constOU$.
Over $n$ batches, $nC_b^m=N\constOU^m$. This gives the same choice of $h$ as
in the proof of Theorem~\ref{thm:ngca-polynomial-samples}.

\paragraph{Step 1. Bounding the KL and moment terms.}
Write $S=nM^b$ and take
\[
 h=\frac{d}{128\constOU(8N)^{1/m}},\ \delta=\frac{128h}{d},
 \ q=\lfloor 8h\rfloor .
\]
By~\eqref{eq:batched-range}, $8\log(8S)\le h\le d/256$.
In particular, $4h\le q\le8h$ and $16/d\le8q/d\le\delta\le1/2$,
so Proposition~\ref{prop:batched-ngca-moment} applies both at order $2$
and at order $q$. Also $nb(\constOU\delta)^m=1/8$ and $d\delta/16=8h$.
The inequality $\mathrm{KL}(P,Q)\le\log(1+\chi^2(P\|Q))$ gives
$T_{\mathrm{KL}}^{[b]}(2h)\le\log T_2^{[b]}(2h)$.
Using~\eqref{eq:batched-ngca-moment} at $H=2h$ and at $H=4h$, respectively,
we obtain
\begin{align}
 n T_{\mathrm{KL}}^{[b]}(2h)&\le \tfrac14+4S e^{-6h},\\
 n\log T_q^{[b]}(4h)&\le q\bigl(\tfrac18+2S e^{-4h}\bigr)\le \tfrac{qh}{8}.
 \label{eq:batched-budgets}
\end{align}
The last inequality uses $h\ge8\log(8S)$ and $S\ge1$.

\paragraph{Step 2. Deriving the memory lower bound.}
Suppose $B\log 2\le qh/8$. Then~\eqref{eq:batched-budgets} gives
$2^B(T_q^{[b]}(4h))^n e^{-qh/2}\le e^{-qh/4}$.
Also $h\ge\log S$ gives $n(M^be^{-h})^q\le1$. Substituting in
Proposition~\ref{prop:batched-testing} and using $\log M^b\le M^b$ gives
\begin{align*}
 \mathrm{KL}(\mu_n,\nu_n)
 &\le \tfrac14+4S e^{-6h}+3S^2 e^{-h}+4S^2 e^{-qh/4}\\
 &\le \tfrac14+11S^2 e^{-h}<\tfrac12,
\end{align*}
where $q\ge4$ and $h\ge8\log(8S)$. By Pinsker's inequality,
$\mathrm{TV}(\mu_n,\nu_n)\le1/2$. On the other hand, a tester succeeding
with probability at least $0.9$ under the null and every alternative outputs $1$
with probability at least $0.9$ under the mixture and at most $0.1$ under
the null. Data processing for its output map gives
$\mathrm{TV}(\mu_n,\nu_n)\ge0.8$, a contradiction. Thus
\[
 B>\frac{qh}{8\log 2}\ge\frac{h^2}{2\log 2}
  =\Omega\!\left(\frac{d^2}{\constOU^2N^{2/m}}\right),
\]
where $8^{2/m}\le8$ for $m\ge2$.
\end{proof}

\section{Memory-sample lower bounds for sparse NGCA testing}
\label{sec:sparse-ngcatesting}
We consider the NGCA testing problem of Appendix~\ref{sec:ngcatesting}
with a $k$-sparse hidden direction. We retain its notation and
Assumptions~(\ref{assump:bounded-likelihood})--(\ref{assump:gaussian-smoothing}),
with the same parameters $M,\constOU,m$.
Fix an integer $1\le k\le d$ and write
\begin{align*}
 \mathbf S^{d-1}_k
 &=\{\theta\in\mathbf S^{d-1}:\|\theta\|_0\le k\},\\
 \mathcal V_{d,k}
 &=\{\theta\in\mathbf S^{d-1}:\theta_j\in\{0,\pm k^{-1/2}\}
                         \text{ for every }j\}.
\end{align*}
Here $\|\theta\|_0$ counts the nonzero coordinates; every direction in
$\mathcal V_{d,k}$ has exactly $k$ nonzero coordinates.

\begin{problem}[Sparse NGCA testing]
\label{pb:sparse-ngcatesting}
Fix a known distribution $A$ on $\mathbb R$ and an integer $1\le k\le d$, and let $\gamma_d=\mathcal N(0,I_d)$.
In sparse NGCA testing~\cite[Section 6.2]{DiaKS17}, we observe $N$ samples and seek to distinguish the null hypothesis $H_0:\gamma_d^{\otimes N}$ from the alternative $H_1:P_{A,\theta}^{\otimes N}$ for an unknown unit vector $\theta$ satisfying $\|\theta\|_0\le k$.
Here $P_{A,\theta}$ is defined in~\Cref{def:high-dim-distribution}, and the hidden direction is fixed across all samples.
\end{problem}

For our lower-bound analysis, the prior $\pi$ is a uniform distribution over $V_{d,k}$. 
Since $\mathcal V_{d,k}\subseteq\mathbf S^{d-1}_k$, a lower bound under
the given prior applies to testers required to succeed for every $k$-sparse
direction. Define $\mathcal F_H$, $T_{\mathrm{KL}}(H)$, and $T_q(H)$ as in
Appendix~\ref{sec:ngcatesting}, with respect to this sparse prior.
The parameter $m$ retains its meaning as the exponent in
Assumption~(\ref{assump:gaussian-smoothing}).

\begin{theorem}
\label{thm:sparse-ngca-polynomial-samples}
Let $M\ge1$, $\constOU>0$, and $m\ge2$ be an integer, and suppose
that $A$ satisfies
Assumptions~(\ref{assump:bounded-likelihood})--(\ref{assump:gaussian-smoothing}).
Write $\overline C=\max\{1,\constOU\}$.
There exist universal constants $c,c_0>0$ such that the following holds.
For integers $1\le k\le d$ and $N\ge1$, if $k\ge c_0\overline C N^{1/m}\log(8MN)$, then every single-pass streaming tester for Problem~\ref{pb:sparse-ngcatesting} with success probability at least $0.9$ requires
\[
 B\ge c\,\frac{dk}{\overline C^{\,2}N^{2/m}}
\]
bits of memory.
\end{theorem}
We proceed in exactly the same manner as~\Cref{thm:ngca-polynomial-samples}.

\begin{theorem}
\label{thm:sparse-ngcastronghighmoment}
Let $A$ satisfy
Assumptions~(\ref{assump:bounded-likelihood})--(\ref{assump:gaussian-smoothing}).
For an integer $q\ge2$, $H\ge0$, and $8q/d\le\delta\le1/2$,
\begin{equation}
 \log T_q(H)
 \le q\left((\constOU\delta)^m+M\exp\left(H-\frac{k\delta}{8}\right)\right).
 \label{eq:sparse-ngca-highmoment-final}
\end{equation}
\end{theorem}

\begin{proof}
The proof proceeds as in~\Cref{thm:ngcastronghighmoment} up to the per-step inequality~\eqref{eq:ngca-cutoff-decomposition}. Fix $r\in\mathcal F_H$, draw $\Theta_1,\ldots,\Theta_q$ independently from $r\,d\pi$, and retain the notation $K_i$ and $\delta_i$ from that proof. We bound the projection probability for a fresh direction under the sparse Rademacher prior.

\emph{Bounding the projection probability.}
As in the dense case, first fix a subspace $U\subseteq\mathbb R^d$ of dimension $s\le d\delta/8$ and bound $\Prb_{\Theta\sim\pi}(\|\operatorname{Proj}_U\Theta\|_2^2>\delta)$.
Let $P$ be the matrix of $\operatorname{Proj}_U$, so that $\operatorname{Proj}_U\Theta=P\Theta$. Under the sparse prior $\pi$, conditional on the support $S$, write $\Theta_S=\zeta/\sqrt{k}$, where $\zeta$ has independent uniform signs and put $Q=P_{SS}$. Then $0\preceq Q\preceq I_k$ and
$k\|P\Theta\|_2^2=\zeta^\top Q\zeta$.
The Gaussian comparison for subgaussian quadratic forms
\cite[proof of Theorem~2.1]{HsuKZ12} gives
\[
 \mathbb E_\zeta e^{\zeta^\top Q\zeta/4}
 \le\mathbb E_{G\sim\gamma_k}e^{G^\top QG/4}
 =\det(I_k-Q/2)^{-1/2}
 \le e^{\operatorname{tr}(Q)/2}.
\]
For completeness, the first inequality follows by introducing an
independent $G\sim\gamma_k$ and applying
$\mathbb E_\zeta e^{v^\top\zeta}\le e^{\|v\|_2^2/2}$ to
$v=Q^{1/2}G/\sqrt2$. The last inequality uses
$-\frac12\log(1-t/2)\le t/2$ for $0\le t\le1$.

Put $a_i=P_{ii}\in[0,1]$, so $\sum_i a_i=s$ and
$\operatorname{tr}(Q)=\sum_{i\in S}a_i$.
The support indicators are negatively associated
\cite[Theorem~2.11]{JDP83}. Hence
\begin{align*}
 \mathbb E_S\exp\left(\frac12\sum_{i\in S}a_i\right)
 &\le\prod_{i=1}^d\left[1+\frac{k}{d}(e^{a_i/2}-1)\right] \le\exp\left(\frac{k}{d}\sum_i(e^{a_i/2}-1)\right) \le\exp\left((e^{1/2}-1)\frac{ks}{d}\right).
\end{align*}
The last step uses $e^{a/2}-1\le a(e^{1/2}-1)$ on $[0,1]$.
Markov's inequality now gives
\begin{equation}
 \Prb_{\Theta\sim\pi}(\|P\Theta\|_2^2>\delta)
 \le\exp\left(-\frac{k\delta}{4}+(e^{1/2}-1)\frac{ks}{d}\right)
 \le e^{-k\delta/8}.
 \label{eq:sparse-ngca-projection-tail}
\end{equation}
Condition on $\Theta_1,\ldots,\Theta_{i-1}$ and set
$U=\operatorname{span}(\Theta_1,\ldots,\Theta_{i-1})$.
Since $\dim U\le i-1\le q\le d\delta/8$ and the conditional law of
$\Theta_i$ remains $r\,d\pi$, the bound $r\le e^H$ and
\eqref{eq:sparse-ngca-projection-tail} give
\[
 \Prb(\delta_i>\delta\mid\Theta_1,\ldots,\Theta_{i-1})
 \le e^H\Prb_{\Theta\sim\pi}(\|\operatorname{Proj}_U\Theta\|_2^2>\delta)
 \le e^{H-k\delta/8}.
\]
Averaging~\eqref{eq:ngca-cutoff-decomposition} over the fresh direction,
with the preceding directions fixed, therefore yields
\[
 \mathbb E_{\Theta_i}[K_i\mid\Theta_1,\ldots,\Theta_{i-1}]
 \le\left[1+(\constOU\delta)^m+Me^{H-k\delta/8}\right]K_{i-1}.
\]
As in the dense proof, iterate from $i=q$ down to $1$ and take the
supremum over $r\in\mathcal F_H$ to obtain
$T_q(H)\le[1+(\constOU\delta)^m+Me^{H-k\delta/8}]^q$.
Using $\log(1+x)\le x$ proves the claim.
\end{proof}

\begin{proof}[Proof of \Cref{thm:sparse-ngca-polynomial-samples}]
It suffices to take $c_0=4096$.
Put $R=N^{1/m}$ and choose
\begin{align*}
 h &= \frac{k}{512\overline C R},\ \delta=\frac{1}{8\overline C R},\ q=\left\lfloor\frac{d\delta}{16}\right\rfloor.
\end{align*}
The assumed lower bound on $k$ gives
$h\ge8\log(8MN)\ge2$.
Since $\overline C,R\ge1$, we have $\delta\le1/8$.
Also, $k\delta=64h$ and $d\ge k$, so $d\delta\ge64h$. Consequently, $q\ge d\delta/32\ge2$ and $8q/d\le\delta$.

For the KL budget, use $T_{\mathrm{KL}}(2h)\le\log T_2(2h)$ as in
the dense proof. Since $d\delta\ge64h\ge16$, the high-moment estimate
applies with $q=2$, $H=2h$, and the same $\delta$. As $k\delta=64h$,
\begin{align*}
 NT_{\mathrm{KL}}(2h)
 &\le N\log T_2(2h)
 \le2N(\constOU\delta)^m+2MN e^{2h-k\delta/8}\\
 &\le\frac{2}{8^m}+2MN e^{-6h}
 \le\frac1{32}+\frac1{32}=\frac1{16},
\end{align*}
where the last inequality uses $m\ge2$ and $h\ge8\log(8MN)$.

For the high-moment budget, our choices give
$N(\constOU\delta)^m\le1/8^m\le h/64$.
Moreover, $k\delta=64h$ implies $4h-k\delta/8=-4h$.
Since $h\ge8\log(8MN)$, we have
$NM e^{-4h}\le(1/8)e^{-31h/8}\le h/64$.
Applying the high-moment estimate with $H=4h$ now yields
\[
 N\log T_q(4h)
 \le q\left[
       N(\constOU\delta)^m+NM e^{4h-k\delta/8}
       \right]
 \le\frac{qh}{32}
 \le\frac{qh}{16}.
\]

Thus, the KL and moment budgets required by
the generic testing theorem hold, together with the logarithmic lower bound on $h$. The same terminal-state argument in~\Cref{thm:ngca-polynomial-samples} gives $B=\Omega(qh)$ with a universal implicit constant. Finally,
\[
 qh
 \ge\frac{d\delta h}{32}
 =\frac{dk}{2^{17}\overline C^{\,2}N^{2/m}},
\]
which proves the theorem.
\end{proof}

\section{A common lower bound framework via convex orders}
\label{sec:applicationsbase}
We now derive sufficient conditions that lead to 
Gaussian-smoothing assumptions in~\Cref{sec:ngcatesting}.
The main condition is a one-sided comparison with the Gaussian.
This comparison gives
both moment matching and the sign needed to bound the smoothed
likelihood uniformly. We obtain it first by Gaussian quadrature and
then by a duality argument that perturbs a given distribution.

\begin{definition}[$s$-convex order \cite{DLS98}]
\label{def:appc-order}
For probability laws $P,Q$ with finite absolute moments through degree
$2m-1$, write $P\preceq_{2m}Q$ if
$\mathbb E_P f\le\mathbb E_Q f$ for every $f\in C^{2m}(\mathbb R)$
with $f^{(2m)}\ge0$ for which both expectations are finite.
\end{definition}
\begin{fact}[Closure under mixtures]
If $P_i\preceq_{2m}Q_i$ for $i\in[n]$ and $w_i\ge0$ with
$\sum_iw_i=1$, then
$\sum_iw_iP_i\preceq_{2m}\sum_iw_iQ_i$.
\end{fact}

\begin{definition}[The convex-order test functions]
\label{def:appc-test-class}
Define the convex cone
\[
 \cF_m=\{f\in C^{2m}(\mathbb R)\cap L^1(\gamma_1):f^{(2m)}\ge0\}.
\]
If $A$ has a bounded likelihood ratio, then
$A\preceq_{2m}\gamma_1$ is equivalent to
$\mathbb E_Af\le\mathbb E_\gamma f$ for every $f\in\cF_m$.
\end{definition}

For a more detailed exposition to convex orderings, we refer the reader to \textcite{DLS98}. 
Our proofs in this section also use some tools from approximation theory for which we refer to \textcite{Sco11}.

\subsection{A sufficient condition for Assumption~\ref{assump:gaussian-smoothing}}
\label{sec:appc-sign}
We now derive a sufficient condition for 
Assumption~(\ref{assump:gaussian-smoothing}) to hold.
As we show below,
it will suffice that the distribution approaches $\cN(0,1)$ from below in a precise sense.

\begin{proposition}
    \label{prop:assump2sufficient}
    If $A \preceq_{2m} \gamma_1$, then $A$ satisfies Assumption~\ref{assump:gaussian-smoothing} with $\constOU = 40$.
\end{proposition}
\begin{proof}
    Let $\ell_\rho(z) := \frac{\mathbf{d}(U_\rho^*A)}{\mathbf{d}\gamma_1}$. By~\eqref{eq:oulikelihoodeval}, $U_\rho g_A = \ell_\rho(z)$, hence it would suffice to bound $\lVert\ell_\rho\rVert_{L^\infty(\gamma_1)}$. Let $K_\rho$ be the Mehler kernel. By \eqref{eq:appc-kernel-invariance},
    \begin{align*}
     \ell_\rho(z)-1
       &= \int K_\rho(z,u)A(du) - \int K_\rho(z,u)\gamma_1(du) \\
       &= \mathbb{E}_{X \sim A}[K_\rho(z,X)] - \mathbb{E}_{G \sim \gamma_1}[K_\rho(z,G)].
    \end{align*}
     Since $A \preceq_{2m} \gamma_1$, the characterizations from Theorem~3.5 and Theorem~3.2 from \textcite{DLS98} imply that  $A$ matches $2m-1$ moments with $\gamma$ and for $t \in \mathbf{R}$,
    \begin{equation}
         \mathcal R_A(t):=
         \frac{\mathbb E_{G\sim\gamma_1}(G-t)_+^{2m-1}
               -\mathbb E_{X\sim A}(X-t)_+^{2m-1}}{(2m-1)!}\ge0.
         \label{eq:appc-error-kernel}
    \end{equation}
    Fix $z$, $\rho$ and let $F_{\rho,z}(u)=K_\rho(z,u)$. We can view $\ell_\rho(z) - 1$ as a linear functional $\mathcal L_A(f) :=\mathbb E_{G\sim\gamma_1}[f(G)] -\mathbb E_{X\sim A}[f(X)]$ acting on $F_{\rho,z}$.
    Since $A$ matches $2m-1$ moments with $\gamma$, $\mathcal R_A(t)$ exactly corresponds to the Peano kernel of $\mathcal{L}$ \cite[Section~13.2]{Sco11} and admits an alternate representation for $\ell_\rho(z) - 1$ through the kernel on measures with bounded support \cite[Theorem~13.5]{Sco11}. However, since $\gamma_1 - A$ may have unbounded support, we require a more general version which represents $\ell_\rho(z) - 1$ via $\mathcal R_A(t)$. We state the generalization below.
    \begin{lemma}[Generalized Peano representation~{\cite[Lemma~1.2(b),(c)]{Mattner2024}}]
    \label{lem:appc-peano}
        Let $n\ge2$ and let $\mu$ be a finite signed Borel measure on
        $\mathbb R$ with $\int |x|^n\,d|\mu|(x)<\infty$ and
        $\int x^j\,d\mu(x)=0$ for $0\le j<n$.
        Set $K_\mu(t):=\frac{1}{(n-1)!}\int (x-t)_+^{n-1}\,d\mu(x)$.
        Then, for every $g\in C^n(\mathbb R)$ with
        $\|g^{(n)}\|_\infty<\infty$,
        \begin{equation}
            \int_{\mathbb R}g\,d\mu
            =\int_{\mathbb R}K_\mu(t)g^{(n)}(t)\,dt.
        \end{equation}
    \end{lemma}
    Set $y_{\rho,z}(u)=(\rho u-z)/\sqrt{1-\rho^2}$. Completing the square in~\eqref{eq:appc-mehler} gives 
    \begin{align*}
        F_{\rho, z}(u)&=\frac{e^{z^2/2}}{\sqrt{1-\rho^2}}e^{-y_{\rho,z}(u)^2/2}.
    \end{align*}
    
    Since $A \preceq_{2m} \gamma_1$, the moment conditions of~\Cref{lem:appc-peano} follow by~\Cref{def:appc-order} and the finiteness of moments of $\gamma_1$. Since $F_z(u)$ is a positive multiple of a
    shifted Gaussian for a fixed $z$, $\lVert F^{(i)}_{\rho,z}(u)\rVert_\infty < \infty$ for each $1 \leq i \leq 2m$. Hence, by \Cref{lem:appc-peano} and \eqref{eq:appc-kernel-invariance},
    \begin{equation}
     \ell_\rho(z)-1
       =-\int\mathcal R_A(u)F^{(2m)}_{\rho, z}(u)\,du.
     \label{eq:appc-main-error}
    \end{equation}
     Using \eqref{eq:appc-rodrigues} and chain rule gives
    \begin{align*}
     F_z^{(2m)}(\rho, u)&=\left(\frac{\rho^2}{1-\rho^2}\right)^m\sqrt{(2m)!}\,
                       \mathrm{he}_{2m}(y_{\rho,z}(u))F_{\rho, z}(u).
    \end{align*}
    Hence,~\Cref{eq:appc-main-error} becomes
    \begin{align*}
        \ell_\rho(z)-1 &=-\int\mathcal R_A(u)F^{(2m)}_{\rho, z}(u)\,du \\
        &= -\left(\frac{\rho^2}{1-\rho^2}\right)^m\sqrt{(2m)!}\int\mathcal R_A(u) \mathrm{he}_{2m}(y_{\rho,z}(u))F_{\rho, z}(u)du
    \end{align*}
    The polynomial $\mathrm{he}_{2m}$ has even degree and positive leading coefficient, so it is nonnegative outside its extreme zeros. By~\eqref{eq:appc-hermite-zeros}, its negative part is supported in $|y|<\sqrt{8m+2}$, where \eqref{eq:appc-hermite-magnitude} gives $|\mathrm{he}_{2m}(y)|\le e^{2m+1/2}$. This along with positivity of $\mathcal R_A(u)$ and $F^{(2m)}_{\rho, z}$ implies,
    \begin{equation}
        \ell_\rho(z)-1 \le \left(\frac{\rho^2}{1-\rho^2}\right)^m e^{2m + 1/2}\sqrt{(2m)!}\int\mathcal R_A(u) F_{\rho, z}(u)du
        \label{eq:intermediate-upp-bound}
    \end{equation}
    
    \begin{proposition}
        \label{lem:appc-gauss-envelope} For $t \in \mathbf{R}$, 
        \begin{equation}
             0\le\mathcal R_A(t)\le \frac{2^m m!}{(2m)!}\varphi(t).
        \end{equation}
    \end{proposition}
    
    Using \eqref{eq:intermediate-upp-bound} and~\Cref{lem:appc-gauss-envelope} yields
    \begin{equation}
        \begin{aligned}
            \ell_\rho(z)-1
         &\le \left(\frac{\rho^2}{1-\rho^2}\right)^m \frac{2^m m!}{\sqrt{(2m)!}}e^{2m + 1/2}
                  \int\varphi(u)K_\rho(z,u)\,du\\
         &\stackrel{\eqref{eq:appc-kernel-invariance}}{=}\left(\frac{\rho^2}{1-\rho^2}\right)^m \frac{2^m m!}{\sqrt{(2m)!}}e^{2m + 1/2}.
        \end{aligned}
     \label{eq:appc-uniform-step}
    \end{equation}
    Finally, $(2m)!\ge2^m(m!)^2$ implies
    \[
     \frac{2^m m!}{\sqrt{(2m)!}}e^{2m + 1/2}      
     \le 2^{m/2}e^{2m+1/2}
     \le(\sqrt2\,e^{5/2})^m\le20^m.
    \]
    Since, this holds for arbitrary $z$ and $\rho$. Then, $0 \leq \rho \leq {1}/{\sqrt{2}}$ proves the claim.
    
    \end{proof}
    
\begin{proof}[Proof of~\Cref{lem:appc-gauss-envelope}]
    Write
    $n=2m-1$. For $t\ge0$, discard the nonnegative $A$-term in~\eqref{eq:appc-error-kernel} to obtain
    \begin{align*}
         \mathcal R_A(t)
         &\le \frac{1}{n!}\int_t^\infty (u-t)^n\varphi(u)\,du\\
         &\stackrel{u=t+v}{=}\frac{\varphi(t)}{n!}\int_0^\infty v^n e^{-tv-v^2/2}\,dv\\
        &\stackrel{t \geq 0}{=}\frac{\varphi(t)}{n!}\int_0^\infty v^n e^{-v^2/2}\,dv\\
         &\le\frac{2^{m-1}(m-1)!}{(2m-1)!}\varphi(t).
    \end{align*}
    For $t<0$, write $n=2m-1$ and let $X\sim A$ and $G\sim\gamma$. Since $n$ is odd, for every $u,t\in\mathbb R$, $(u-t)^n=(u-t)_+^n-(t-u)_+^n$. By moment matching, $\mathbb E(G-t)^n-\mathbb E(X-t)^n=0$. Consequently,
    \[
        \begin{aligned}
            \mathbb E(G-t)_+^n-\mathbb E(X-t)_+^n
            &=\underbrace{\mathbb E(G-t)^n-\mathbb E(X-t)^n}_{=0} + \mathbb E(t-G)_+^n-\mathbb E(t-X)_+^n,
        \end{aligned}
    \]
    which implies
    \[
        \mathcal R_A(t)
        =\frac{\mathbb E(t-G)_+^n-\mathbb E(t-X)_+^n}{n!}.
    \]
    Discarding the nonnegative $A$-term, substituting
    $v=t-u$, and using the fact that $e^{tv} \leq 1$ for $t < 0, v\geq 0$ in the exact same manner as above yields the same result for $t<0$. This proves the proposition.
\end{proof}

\subsection{Gaussian quadrature}
\label{appc:}
The Gaussian quadrature is defined as follows.

\begin{definition}[Gaussian quadrature]
    For a finite positive measure $R$ with all moments finite, a measure of form $Q_m[R]=\sum_{i=1}^m a_i\delta_{z_i}$ is called a \emph{Gaussian quadrature} if
    \[
        \int p\,dQ=\int p\,dR
        \ \text{for every polynomial }p\text{ with }\deg p\le 2m-1.
    \]
\end{definition}

\begin{fact}
\label{fact:appc-quadrature}
For a  $R$ be a finite positive measure with all moments finite and with at least $m$ points in its support. Then $Q_m[R]$ satisfies:
\begin{enumerate}
    \item \textbf{Uniqueness} \cite[Theorems~1.6,1.7,1.45,1.46]{Gautschi2004}. There exists a unique \(m\)-node Gaussian quadrature \(Q_m[R]\), and all its weights are positive.
    \item \textbf{$s$-convex order} \cite[Corollary of Theorem~1.48, Eq.~(1.4.14)]{Gautschi2004}.  \label{eq:appc-quad-sign}
    After normalization, $\frac{Q_m[R]}{a} \preceq _{2m} \frac{R}{a}$, where $a = \int dR$.
\end{enumerate}
\end{fact}
For measures supported on at most $m$ points, set $Q_m[R]=R$. Note that the normalized quadrature $A=Q_m[\gamma_1]$ satisfies $A\preceq_{2m}\gamma_1$ which, by~\Cref{sec:appc-sign}, makes it a natural candidate for a distribution satisfying Assumption~(A2). Its atoms, however, violate the bounded likelihood-ratio requirement of assumption~(A1). Adding Gaussian noise to the random variable sampled from $Q_m[\gamma_1]$ produces a smooth density~\cite{DiaKS17}, but can violate the order relative to $\gamma_1$. Below, we give a general class of constructions using OU smoothing to preserve the order and obtain a bounded likelihood ratio.

\begin{theorem}[OU smoothing of quadrature replacements]
\label{thm:appc-construction}
Let $m\ge1$, let $0\le R\le\gamma_1$ be a positive measure, and
let $0\le\rho<1$. Set $Q_m[0]=0$ and define
\[
    D=\gamma_1-R+Q_m[R],\qquad\ A=U_\rho^*D.
\]
Then $A$ is a probability law with a smooth density and
$A\preceq_{2m}\gamma_1$. Moreover, $A$ satisfies assumption~(A1)
with $M=(1-\rho^2)^{-1/2}$ and assumption~(A2) with $\constOU=40$.
In particular, $\rho=1/\sqrt2$ gives $M=\sqrt2$.
\end{theorem}

\begin{proof}
For Assumption~\ref{assump:gaussian-smoothing}, the case $R=0$ is immediate, so assume $R\ne0$.
Since $R\le\gamma_1$, it has all moments finite and infinite support.
By~\Cref{fact:appc-quadrature}, $Q_m[R]$ is positive and has the
same mass as $R$. Thus $D$ is a probability law. Moreover, the $s$-convex order $\frac{Q_m[R]}{a} \preceq _{2m} \frac{R}{a}$ and $a > 0$ implies that for every admissible
$f\in C^{2m}(\mathbb R)$ with $f^{(2m)}\ge0$,
\[
    \mathbb E_D f
    =\mathbb E_{\gamma_1}f-\int f\,dR+\int f\,dQ_m[R]
    \le\mathbb E_{\gamma_1}f.
\]
Hence $D\preceq_{2m}\gamma_1$.

Write $\sigma=\sqrt{1-\rho^2}$, and let $X\sim D$ and
$G,Z\sim\gamma_1$ be independent. Then $A$ is the law of
$\rho X+\sigma Z$, and Gaussian convolution gives it a smooth
density. For each fixed $z$, the function
$f_z(x)=f(\rho x+\sigma z)$ satisfies
$f_z^{(2m)}(x)=\rho^{2m}f^{(2m)}(\rho x+\sigma z)\ge0$.
Applying $D\preceq_{2m}\gamma_1$ conditionally on $Z$ and therefore gives
\begin{align*}
    \mathbb E_A f
    &=\mathbb E_{Z \sim \gamma_1}\left[E_{X \sim D}\left[f(\rho X+\sigma Z)\mid Z\right]\right]\\
    &\le\mathbb E_{Z \sim \gamma_1}\left[E_{G \sim \gamma_1}\left[f(\rho G+\sigma Z)\mid Z\right]\right]\\
    &=\mathbb E_{\gamma_1}f.
\end{align*}
Thus $A\preceq_{2m}\gamma_1$. By~\Cref{prop:assump2sufficient}, this implies $A$ satisfies Assumption~\ref{assump:gaussian-smoothing}.

For Assumption~\ref{assump:bounded-likelihood}, since $D\le\gamma_1+Q_m[R]$, $D$ has exponential
moments since $\gamma_1$ has exponential moments and $Q_m[R]$ has finite support. Applying
$D\preceq_{2m}\gamma_1$ to $x\mapsto e^{tx}$, whose
$2m$-th derivative is nonnegative, gives
\[
    \mathbb E_{X \sim D} e^{tX}\le e^{t^2/2},
    \ t\in\mathbb R.
\]
The Gaussian convolution formula and completion of the square yield,
for every $y\in\mathbb R$,
\begin{align*}
    g_A(y)
    &=\frac1{\sigma}\,
      \mathbb E_{X \sim D}\exp\!\left(
        \frac{y^2}{2}-\frac{(y-\rho X)^2}{2\sigma^2}
      \right)\\
    &=\frac{e^{-\rho^2y^2/2}}{\sigma}\,
      \mathbb E_{X \sim D}\!\left[
        e^{\rho yX}
        \exp\!\left(-\frac{\rho^2(X-\rho y)^2}{2\sigma^2}\right)
      \right]\\
    &\le\frac{e^{-\rho^2y^2/2}}{\sigma}\,
          \mathbb E_{X \sim D} e^{\rho yX}
     \le\frac1{\sigma}.
\end{align*}
The last inequality uses the exponential-moment bound with
$t=\rho y$. Since $g_A\ge0$, this proves Assumption~\ref{assump:bounded-likelihood} with $M=(1-\rho^2)^{-1/2}$.
\end{proof}

\subsection{A characterization based on duality}

Suppose we have a starting distribution $Q$, and our goal is to perturb it slightly so that it looks like $\gamma$.
While this is well understood for the case of moment matching (see, for example, \cite[Lemma 8.18]{DiaKan22-book}), 
we need the stronger conclusion that $A \preceq_{2m} \gamma$, which we explore in this section.

Let $Q\ll\gamma$ be a probability distribution with bounded density ratio,
and let $b$ be a measurable function with $0\le b\le1$, controlling
the amount of perturbation pointwise. We write $r$ for $dQ/d\gamma$
and want an $A$ that satisfies $dA/dQ=1+u$, or equivalently
$dA/d\gamma=r(1+u)$, for some function $u$ with $|u|\le b$ $Q$-almost everywhere.
Let $\mathcal U(b)$ be the following set:
\[
 \mathcal U(b):=\{u\in L^\infty(Q):|u|\le b\}.
\]
In particular, taking $b\le\eta$ ensures that
$\|dA/dQ-1\|_{L^\infty(Q)}\le\eta$.

For $A\preceq_{2m}\gamma$, it must be the case that for every
$f\in\cF_m$, it holds that $\E_Af\le\E_\gamma f$.
Thus each $f \in \cF_m$ acts like a test. 
Defining $\Delta(f):=\E_Qf-\E_\gamma f$, this is equivalent to
$u\in\mathcal U_m(b)$, where
\[
 \mathcal U_m(b):=\{u\in\mathcal U(b):
   \forall f\in\cF_m, \text{ it holds that }  \Delta(f)+\E_Q[uf]\le0\}.
\]
In particular, taking $f=\pm1$ implies that $\E_Qu=0$.
Additionally since $1+u\ge0$, this implies that $dA=(1+u)\,dQ$ is a probability
measure.
In some applications, we also need to control the TV distance from $Q$,
which is exactly $\frac12\E_Q|u|$. We therefore consider the primal problem
\begin{equation}\label{eq:primal}
 \mathsf P(b):=\inf_{u\in\mathcal U_m(b)}\frac12\E_Q|u|,
\end{equation}
where $\inf\varnothing=+\infty$.
We next show that the primal value equals the following dual value:
\begin{equation}\label{eq:dualproblem}
 \mathsf D(b):=\sup_{f\in\cF_m}
 \left\{\Delta(f)-\E_Q\!\left[b(|f|-1/2)_+\right]\right\}.
\end{equation}

\begin{proposition}[Duality for relative corrections]\label{prop:duality}
Let $m\ge2$ be an integer, let $Q\ll\gamma$ be a probability distribution
with bounded density ratio, and let $0\le b\le1$ be measurable.
Then 
\begin{enumerate}
    \item The strong duality holds:
    \begin{equation}\label{eq:duality}
 \mathsf P(b)=\mathsf D(b).
\end{equation}
Whenever this common value is finite, the primal infimum is attained.
\item In particular, a distribution  $A\ll Q$ with
$A\preceq_{2m}\gamma$ and $|dA/dQ-1|\le b$ exists if and only if
\begin{equation}\label{eq:relative-feasibility}
 \Delta(f)\le\E_Q[b|f|]\ \text{for every }f\in\cF_m.
\end{equation}
When these equivalent conditions hold, one may choose $A$ such that
$\mathrm{TV}(A,Q)=\mathsf D(b)$.
\end{enumerate}
\end{proposition}
\begin{proof}
To prove the identity, consider the Lagrangian $L$ below for $ (u,f)\in\mathcal U(b)\times\cF_m$:
\begin{equation}\label{eq:correction-payoff}
 \mathcal L(u,f):=\frac12\E_Q|u|+\Delta(f)+\E_Q[uf],
 \end{equation}
For $u\in\mathcal U_m(b)$, its supremum over $f$ is
$\frac12\E_Q|u|$; the equality is achieved since $0\in\cF_m$, and the inequality follows from the definition of $U_m(b)$. Otherwise, a violated test can
be multiplied by an arbitrarily large positive constant, making the
supremum infinite.

We verify the compactness and continuity needed to interchange the two
optimizations. Equip $L^\infty(Q)$ with the weak-* topology, in which
convergence is tested by $\E_Q[uv]$ for every integrable $v$.
The restriction $|u|\le b$ is equivalent to
$\E_Q[(b\mp u)v]\ge0$ for every nonnegative $v\in L^1(Q)$.
Thus $\mathcal U(b)$ is convex and weak-* closed in the unit ball,
and is compact by the Banach--Alaoglu theorem.
For fixed $f$, $\mathcal L$ is convex and lower semicontinuous in $u$:
indeed, $\frac12\E_Q|u|=\sup_{|v|\le1}\frac12\E_Q[uv]$,
and $f\in L^1(Q)$.
For fixed $u$, it is affine and continuous in $f$ under the norm
$\E_\gamma|f|$, because $r$ and $u$ are bounded.
The set $\cF_m$ is convex. Hence Sion's minimax
theorem~\cite[Corollary~3.5]{Sion58} gives
\[
 \mathsf P(b)
 =\inf_{u\in\mathcal U(b)}\sup_{f\in\cF_m}\mathcal L(u,f)
 =\sup_{f\in\cF_m}\inf_{u\in\mathcal U(b)}\mathcal L(u,f).
\]
We now simplify the term on the right hand side.
For a fixed $f$, the pointwise minimum is attained by
$u=-b\operatorname{sign}(f)$ where $|f|>1/2$ and $u=0$ elsewhere.
Thus
\begin{equation}\label{eq:one-test-cost}
 \inf_{u\in\mathcal U(b)}\mathcal L(u,f)
 =\Delta(f)-\E_Q\!\left[b(|f|-1/2)_+\right],
\end{equation}
which proves $\mathsf P(b)=\mathsf D(b)$.
The objective $\sup_f\mathcal L(u,f)$ is lower semicontinuous on the
compact set $\mathcal U(b)$, so its minimum is attained. If the value
is finite, its minimizer belongs to $\mathcal U_m(b)$.

For the feasibility criterion, necessity follows from
$\Delta(f)\le-\E_Q[uf]\le\E_Q[b|f|]$.
Conversely,~\eqref{eq:relative-feasibility} and
$|f|-(|f|-1/2)_+\le1/2$ imply
\[
 \mathsf D(b)\le\frac12\E_Q b<\infty.
\]
The attained primal minimum supplies the desired law.
For a primal minimizer, $\mathrm{TV}(A,Q)=\frac12\E_Q|u|=\mathsf P(b)=\mathsf D(b)$,
which proves the asserted TV equality.
\end{proof}

The following properties of $\cF_m$
might be useful:

\begin{fact}[Properties of the test functions]
\label{fact:appc-test-properties}
We record the basic properties of these test functions below:
\begin{enumerate}
 \item Every polynomial of degree at most $2m-1$
 belong to $\cF_m$.
 \item (\cite[Chap.~I, \S~11, p.~29, Eq.~(10)]{Popoviciu44})\label{item:interior-estimate} There is a universal constant $c_0\ge1$ such that, for
 every $L>0$ and every $F\in C^{2m}([-L,L])$ with
 $F^{(2m)}\ge0$,
 \begin{equation}
  |F'(0)|\le\frac{c_0m}{L}\max_{|s|\le L}|F(s)|.
  \label{eq:appc-interior-derivative}
 \end{equation}
 \item Every $f\in\cF_m$ lies above its Taylor polynomial of
 degree $2m-1$ at every point: for $a,x\in\mathbb R$,
 \[
  f(x)\ge\sum_{j=0}^{2m-1}\frac{f^{(j)}(a)}{j!}(x-a)^j.
 \]
\end{enumerate}
\end{fact}
At a high level, $\cF_m$ contains functions who are bounded below by low-degree polynomials (with degree $O(m)$), but can grow very fast from above (for example, $e^x$).

\subsubsection{Additive perturbations and TV distance}
We first use Proposition~\ref{prop:duality} to obtain an additive
perturbation in terms of the Kolmogorov and Wasserstein distances.

\begin{theorem}[Total variation distance control]\label{thm:quantitative}
There is a universal constant $C\ge1$ for which the following holds.
Let $m\ge2$ be an integer, $0<\eta<1$, and $0<\ell\le1\le U<\infty$.
Let $Q$ be a distribution whose density ratio satisfies, for a bounded
closed interval $I$,
\[
 \begin{cases}
 \dfrac{dQ}{d\gamma}(x)=1,&x\notin I,\\[2pt]
 \ell\le\dfrac{dQ}{d\gamma}(x)\le U,&x\in I.
 \end{cases}
\]
Choose $L>0$ and let $J=I+[-L,L]$, the interval obtained by enlarging
$I$ by $L$ on each side. Suppose
\[
 \frac{Cm}{L}\mathrm{Kol}(Q,\gamma)
 \le\eta\ell\min_{x\in J}\varphi(x).
\]
Then there is a probability distribution $A$ such that
(i) $A\preceq_{2m}\gamma$, 
 (ii) $\TV(A,Q)\le\dfrac{Cm}{L}W_1(Q,\gamma)$, and (iii)
  $dA/d\gamma\in[(1-\eta)\ell,(1+\eta)U]$ on $J$, and $dA/d\gamma=1$
 outside $J$.
Moreover, $|dA/dQ-1|\le\eta\ind_J$, and hence
$|dA/d\gamma-dQ/d\gamma|\le U\eta\ind_J$.
\end{theorem}

\begin{proof}[Proof of Theorem~\ref{thm:quantitative}]
We do it in three steps:

\emph{Step 1: Duality} We write $r$ for $dQ/d\gamma$ and use Proposition~\ref{prop:duality}
with the given $\eta$ and $J$. For $u\in\mathcal U_m$, we have
\[
 \left|\frac{dA}{dQ}-1\right|=|u|\le\eta\ind_J,\ 
 \left|\frac{dA}{d\gamma}-r\right|=r|u|\le U\eta\ind_J.
\]
Since $\ell\le r\le U$ on $J$, we also have
$(1-\eta)\ell\le r(1+u)\le(1+\eta)U$ there.
Thus $A$ has the required density bounds, and the dual value is
\[
 \mathsf D=\sup_{f\in\cF_m}
 \left\{\Delta(f)-\eta\E_Q[\ind_J(|f|-1/2)_+]\right\}.
\]
Given Proposition~\ref{prop:duality}, it suffices to control the dual
objective for every $f\in\cF_m$.
Both terms depend only on the values of $f$ on $J$, since
$r-1=0$ outside $I\subseteq J$.
Thus, our goal becomes to show that for all $f\in\cF_m$,
\begin{equation}\label{eq:feasibility-criterion}
 \Delta(f)-\eta\E_Q[\ind_J(|f|-1/2)_+]
 \le\frac{Cm}{L}W_1(Q,\gamma).
\end{equation}

\emph{Step 2: Intuition from the simple case.}
Let us first consider the simple case $|f|\le1/2$ on $J$, when the penalty
vanishes. If $f$ is $B$-Lipschitz on $I$, then
\[
 |\Delta(f)|\le BW_1(Q,\gamma).
\]
The bound follows
by applying $|f(X)-f(G)|\le B|X-G|$ to a coupling and minimizing
over couplings.
This simple example shows that $W_1$ is a natural quantity to appear here.
We now use the fact that $f\in\cF_m$ to obtain an upper bound on its Lipschitz constant.
Using \Cref{item:interior-estimate}, 
for every $G\in C^{2m}([-L,L])$ with
$G^{(2m)}\ge0$, we have
\begin{equation}\label{eq:bernstein}
 |G'(0)|\lesssim \frac{m}{L}\max_{|s|\le L}|G(s)|.
\end{equation}
Applying~\eqref{eq:bernstein} to $s\mapsto f(x+s)$ for each
$x\in I$, and using $x+[-L,L]\subseteq J$, yields
\[
 \max_{x\in I}|f'(x)|\lesssim\frac{m}{2L} \text{ and }
 |\Delta(f)|\lesssim\frac{m}{2L}W_1(Q,\gamma).
\]
This proves the desired estimate in the bounded case of $|f| \leq 1/2$. However, for a general $f$, the same reasoning gives only
\[
 \Delta(f)-\eta\E_Q[\ind_J(|f|-1/2)_+]
 \le\frac{cm}{L}\|f\|_{\infty,J}W_1(Q,\gamma)
       -\eta\E_Q[\ind_J(|f|-1/2)_+],
\]
where $\|f\|_{\infty,J}=\max_{x\in J}|f(x)|$.
Since the first term depends on the largest value of $|f|$, whereas
the penalty depends on the integral of $(|f|-1/2)_+$, this
bound is too weak for our purpose.

\emph{Step 3: Changing the choice of function}
We therefore want to apply the derivative estimate to a function $H$
with $H^{(2m)}\ge0$, whose values are already weighted integrals of
$f$, while still recovering $\Delta(f)$ as its derivative.
Towards that goal, observe that
if we define  $k=F_\gamma-F_Q$ to be the difference in the CDFs, then integration by parts gives us
\[
 \Delta(f)=\int_I f(x)(r(x)-1)\varphi(x)\,dx
          =-\int_I f(x)k'(x)\,dx
          =\int_I k(x)f'(x)\,dx,
\]
where integration by parts is valid since $k$ is absolutely continuous
and vanishes at the endpoints of $I$.
This expresses $\Delta(f)$ as a derivative, suggesting the following
choice of $H$:
\begin{equation}\label{eq:averaged-test}
 H(s):=\int_I |k(x)|f(x+\sigma(x)s)\,dx,
 \qquad |s|\le L,
\end{equation}
for $\sigma(x):=\operatorname{sign}k(x)$.
Then observe that
\[
 H'(s)=\int_I k(x)f'(x+\sigma(x)s)\,dx,
 \qquad H'(0)=\Delta(f).
\]
Furthermore,
\[
 H^{(2m)}(s)=\int_I |k(x)|f^{(2m)}(x+\sigma(x)s)\,dx\ge0.
\]
The derivatives of $f$ are bounded on $J$, so differentiation under
the integral is justified and $H\in C^{2m}([-L,L])$.
Applying~\eqref{eq:bernstein} to $H$ now, we obtain
\[
 |\Delta(f)|=|H'(0)|\le\frac{cm}{L}\max_{|s|\le L}|H(s)|.
\]
\emph{Step 4: Completing the proof}
Using the trivial estimate $|f|\le1/2+(|f|-1/2)_+$, we obtain the following upper bound
for every $|s|\le L$:
\[
 \begin{aligned}
 |H(s)|
 &\le\frac12\int_I|k(x)|\,dx
   +\int_I|k(x)|\bigl(|f(x+\sigma(x)s)|-1/2\bigr)_+\,dx\\
 &\le\frac12W_1(Q,\gamma)
   +2\mathrm{Kol}(Q,\gamma)\int_J(|f(y)|-1/2)_+\,dy.
 \end{aligned}
\]
Here we used $\int_I|k|=W_1(Q,\gamma)$ and $|k|\le \mathrm{Kol}(Q,\gamma)$ by~\Cref{lem:vallender-formula} and~\Cref{def:kolmogorov-distance} respectively.
For the second term, we split into $k>0$ and $k<0$, and change
variables by $y=x+s$ and $y=x-s$, respectively; Both domains lie in
$J$ and may overlap, giving the factor $2$.
Since $r\varphi\ge\ell\min_J\varphi$ on $J$, this implies that
\[
 \Delta(f)\le\frac{Cm}{2L}W_1(Q,\gamma)
 +\frac{2cm\,\mathrm{Kol}(Q,\gamma)}{L\ell\min_J\varphi}
       \E_Q\!\left[\ind_J(|f|-1/2)_+\right].
\]
Together with~\eqref{eq:dualproblem}, this implies that
\begin{equation}\label{eq:dual-goal}
 \mathsf P=\mathsf D
 =\sup_{f\in\cF_m}
   \{\Delta(f)-\eta\E_Q[\ind_J(|f|-1/2)_+]\}
 \le\frac{Cm}{2L}W_1(Q,\gamma),
\end{equation}
provided that $C\ge\max\{1,2c\}$ and
$(Cm/L)\mathrm{Kol}(Q,\gamma)\le\eta\ell\min_J\varphi$, as assumed.
The primal minimum is attained by Proposition~\ref{prop:duality},
completing the proof.

\end{proof}

\subsubsection{Multiplicative perturbations}
We next use Proposition~\ref{prop:duality} to correct a density ratio $r$
whose error is bounded by a nonnegative polynomial $w(x)$ and is dominated by $1$ in the tails.
The bound on $|r-1|$ is imposed on all of $\R$, while the correction
is supported on a bounded interval. The interval must be large
enough to control polynomials of degree $\deg(w)+2m-1$.
The difference from the previous construction is that we will not be providing any (non-trivial) bound on the total variation distance.

\begin{theorem}[A polynomial density bound]\label{thm:mult-density}
Let $m\ge2$ and $k\ge0$ be integers, and let $w$ be a
nonnegative real polynomial on $\R$ of degree at most $2k$. For any $R\ge\sqrt{32(m+k)}$, write $I=[-R,R]$ and $M=\max_{x\in I}w(x)$. Suppose a probability distribution $Q\ll\gamma$ has density ratio
$r=dQ/d\gamma$ satisfying
\[
 r\le1\ \text{outside }I,\ 
 |r(x)-1|\le w(x)\quad(x\in\R).
\]
If $M\le1/6$, then there is a probability distribution $A\ll Q$ such that
\[
 A\preceq_{2m}\gamma \text{ and }
 \left|\frac{dA}{dQ}-1\right|\le6M\ind_I
 \ Q\text{-almost everywhere}.
\]
\end{theorem}

\begin{proof}
Assume $0<M\le1/6$ without loss of generality.
We have $r\ge1-M$ on $I$ and
$r\le1+M$ everywhere.
Given Proposition~\ref{prop:duality}, with $b=6M\ind_I$, it suffices to show that
\begin{equation}\label{eq:mult-criterion}
 \Delta(f)=\E_\gamma[(r-1)f]
 \le6M\E_\gamma[r\ind_I|f|]
 \qquad\text{for every }f\in\cF_m.
\end{equation}

\emph{Step 1: Reduce to a bound on the negative tail.}
Fix $f\in\cF_m$ and write $f_-:=\max\{-f,0\}$.
Since $r\le1$ outside $I$, only the negative part of $f$ in the tails
can increase $\Delta(f)$. We thus obtain
\begin{align}
 \Delta(f)\notag
 &= \E[(r-1)f1_I] + \E[(r-1)f1_{I^\complement}] \\
 &\leq \E[(r-1)f1_I] + \E[(r-1)(-f_-1_{I^\complement})] \notag\\
 &\leq \E[|r-1|f1_I] + \E[|r-1|f_-1_{I^\complement}] \notag
\\ &\leq  \E_\gamma[w\ind_I|f|]
       +\E_\gamma[w\ind_{I^c}f_-]\notag\\
 &\le M\E_\gamma[\ind_I|f|]
       +\E_\gamma[w\ind_{I^c}f_-].
 \label{eq:mult-split}
\end{align}
The first term already has the required form. It remains to bound
the weighted negative tail by $5M\E_\gamma[\ind_I|f|]$.

\emph{Step 2: Intuition from polynomial functions.}
If $f$ were a polynomial of degree at most $2m-1$, then
$wf$ would have degree at most $2(m+k)-1$.
Our starting point is the following observation about \emph{polynomials}.

\begin{fact}[Gaussian polynomial concentration~{\cite[Section~6.3.1, Eq.~(69)]{DGKPX26}}]
\label{fact:gaussian-polynomial-concentration}
Let $\ell\ge1$ be an integer, let $p$ be a real polynomial of degree at
most $2\ell$, and let $R\ge\sqrt{32\ell}$. Then
$ \E_\gamma[|p|]
 \le2\E_\gamma[|p|\ind_{[-R,R]}]$.
\end{fact}

Since $w\ge0$, we have $|wf|=w|f|$.
Applying the fact to $p=wf$ with $\ell=m+k$ would give
\[
 \E_\gamma[w\ind_{I^c}f_-]
 \le\E_\gamma[w|f|]
 \le2\E_\gamma[w\ind_I|f|]
 \le2M\E_\gamma[\ind_I|f|].
\]
Thus the desired tail estimate holds for polynomial $f$.

\emph{Step 3: Compare a general function $f$ with a polynomial.}
For a general $f\in\cF_m$, we cannot apply polynomial concentration
directly. We instead find a polynomial $P$ whose absolute value
dominates $f_-$ outside $I$, while its $L^1$ norm inside $I$ is
controlled by that of $f$. The following consequence of
\cite[Theorem~1, pp.~5--6]{Micchelli77} gives this comparison on any bounded interval.
A direct proof is included after the proof of the theorem.

\begin{proposition}[$L^1$ interpolation for higher convex functions]
\label{fact:l1-tail-interpolation}
Let $m\ge1$ be an integer, let $I=[a,b]$ with $a<b$, and let $v$ be a positive
continuous weight on $I$. For every $f\in C^{2m}(\R)$ with
$f^{(2m)}\ge0$, there is a polynomial $P$ of degree at most $2m-1$
such that
(i)
$ \int_I |P(x)|v(x)\,dx\le2\int_I |f(x)|v(x)\,dx$ and (ii) for $x \not \in I$,  $ P(x)\le f(x)$.
\end{proposition}

Apply~\Cref{fact:l1-tail-interpolation} with $v=\phi$.
It gives $P\le f$ outside $I$, so $f_-\le|P|$ there, and
$\E_\gamma[\ind_I|P|]\le2\E_\gamma[\ind_I|f|]$.
We can now repeat the polynomial argument, this time for
$wP$, whose degree is at most $2(m+k)-1$:
\begin{align}
 \E_\gamma[w\ind_{I^c}f_-]
 &\le\E_\gamma[w|P|]\notag\\
 &\le2\E_\gamma[w\ind_I|P|]\notag\\
 &\le2M\E_\gamma[\ind_I|P|]
 \le4M\E_\gamma[\ind_I|f|].
 \label{eq:negative-tail}
\end{align}

\emph{Step 4: Complete the dual criterion.}
Substituting~\eqref{eq:negative-tail} into~\eqref{eq:mult-split} gives
\[
 \Delta(f)
 \le5M\E_\gamma[\ind_I|f|]
 \le\frac{5M}{1-M}\E_\gamma[r\ind_I|f|]
 \le6M\E_\gamma[r\ind_I|f|].
\]
Here the second inequality uses $r\ge1-M$ on $I$, and the last
uses $5/(1-M)\le6$.
This proves~\eqref{eq:mult-criterion}.
Moreover, $|f|-(|f|-1/2)_+\le1/2$ gives
\begin{equation}\label{eq:mult-duality}
 \mathsf P(6M\ind_I)=\mathsf D(6M\ind_I)\le3M Q(I)<\infty,
\end{equation}
so Proposition~\ref{prop:duality} ensures that the primal minimum
is attained.
\end{proof}

\begin{proof}[Proof of~\Cref{fact:l1-tail-interpolation}]
Put $n=2m$ and write
$\|g\|_{1,v}:=\int_I |g(x)|v(x)\,dx$.
The weighted polynomial specialization of
\cite[Theorem~1, pp.~5--6]{Micchelli77} gives distinct nodes
$a<t_1<\cdots<t_n<b$ such that the polynomial $P$ of degree
at most $n-1$ interpolating $f$ at these nodes is a best
approximation to $f$ in $L^1(I,v(x)\,dx)$.
Indeed, apply the theorem to $vf$ and the space
$v\Pi_{n-1}$: positivity of $v$ preserves the relevant
evaluation-determinant signs, while $f^{(n)}\ge0$ ensures
nonnegative order-$n$ divided differences.

Comparing with the zero polynomial gives
$\|f-P\|_{1,v}\le\|f\|_{1,v}$, and hence
\[
    \|P\|_{1,v}
    \le \|f\|_{1,v}+\|f-P\|_{1,v}
    \le 2\|f\|_{1,v}.
\]
For $x\notin I$, the interpolation remainder gives
\[
    f(x)-P(x)
    =\frac{f^{(n)}(\xi_x)}{n!}
      \prod_{j=1}^{n}(x-t_j),
\]
where $\xi_x$ lies in the convex hull of
$\{x,t_1,\ldots,t_n\}$.
Both factors on the right are nonnegative: the derivative
by assumption, and the product because $n$ is even and all
nodes lie in $I$. Thus $P(x)\le f(x)$ outside $I$.
\end{proof}

\section{Applications to high-dimensional statistics}
\label{sec:high-dim-stats-construction}
In this section, we apply our general lower bound to several problems in high-dimensional statistics.
\subsection{General Gaussian mixtures}\label{app:gmm-testing}

We apply the NGCA testing theorem of~\Cref{sec:ngcatesting} to Gaussian mixture models (GMMs). As discussed in~\Cref{sec:applicationsbase}, we replace the entire one-dimensional Gaussian by
its Gaussian quadrature and then smooth the atoms into Gaussian components.
Our construction exactly follows the quadrature-and-smoothing construction of~\textcite{DiaKS17}.

Let $\gamma_d=\mathcal N(0,I_d)$, and let $\mathcal G_{d,m}$ denote the following class
of mixtures of at most $m$ Gaussians on $\mathbb R^d$
with a common well-conditioned covariance matrix:
\begin{equation*}
\mathcal G_{d,m}:=
\left\{
  \sum_{i=1}^{r}w_i\mathcal N(\mu_i,\Sigma):
  1\le r\le m,\ w_i>0,\ \sum_{i=1}^{r}w_i=1,\ I_d/(400m^2)\preceq\Sigma\preceq I_d
\right\}.
\end{equation*}
Here $\mu_i\in\mathbb R^d$ and $\Sigma_i\in\mathbb R^{d\times d}$.

\begin{problem}[Gaussian mixture testing]
\label{prob:gmm-testing}
Given a stream of $N$ independent samples from an unknown distribution
$P$ on $\mathbb R^d$, distinguish the hypotheses
\begin{align*}
H_0 &: P=\gamma_d,\\
H_1 &: P\in\mathcal G_{d,m}
       \text{ and }
       \operatorname{TV}(P,\gamma_d)\ge\varepsilon.
\end{align*}
\end{problem}
\begin{theorem}
\label{thm:gmm-testing-separated}
Fix an integer $m\ge2$ and $0<\varepsilon\le4/5$.
For any integer $N\ge1$ satisfying $d\ge C_0 N^{1/m}\log(2mN)$, every single-pass tester for Problem~\ref{prob:gmm-testing} requires
\begin{equation}
B=\Omega\!\left(\frac{d^2}{N^{2/m}}\right)
\label{eq:gmm-separated-memory}
\end{equation}
bits of memory. 
This holds even when each pairwise TV distance at
least $1-2e^{-c_1m}$. Here $C_0,c_1>0$ and the implicit constant are
universal.
\end{theorem}

\begin{proof}
It suffices to come up with an $A$
that has the form
$\sum_i w_i \cN(\mu_i, \sigma^2)$ for $\frac{1}{400m^2}\leq \sigma^2 \leq 1$
and $\dtv(A,\gamma) \gtrsim 1$ and $1 - \dtv(\cN(\mu_i,\sigma^2),\cN(\mu_j,\sigma^2)) = e^{-\Omega(m)}$.

Let $Q_m[\gamma_1]=\sum_{i=1}^{m}w_i\delta_{z_i}$
be the $m$-node Gaussian quadrature of $\gamma_1$. For $0<\sigma<1$, set
\begin{equation}
A_{m,\sigma}
:=U_{\sqrt{1-\sigma^2}}^*Q_m[\gamma_1]
=\sum_{i=1}^{m}w_i
  \mathcal N\!\left(\sqrt{1-\sigma^2}\,z_i,\sigma^2\right).
\label{eq:gmm-univariate}
\end{equation}
\Cref{thm:appc-construction} gives that for 
$g_{m,\sigma}={\mathbf{d}A_{m,\sigma}}/{\mathbf{d}\gamma_1}$,
\begin{align}
0\le g_{m,\sigma}&\le\sigma^{-1},
\notag\\
\|U_\rho g_{m,\sigma}\|_{L^\infty(\gamma_1)}
&\le 1+(40\rho^2)^m,
\label{eq:gmm-ou}
\end{align}
for $0\le\rho\le1/\sqrt2$. Thus (\ref{assump:bounded-likelihood})--(\ref{assump:gaussian-smoothing}) hold with $M=\sigma^{-1}$ and $\constOU=40$. In~\eqref{eq:gmm-univariate}, take $\sigma=1/(20m)$.

We now compute a lower bound on $\dtv(A,\gamma)$.
For each component $i$, write $b_i=\sqrt{1-\sigma^2}\,z_i$.
A simple calculation using Gaussian tail probability, looking at the event $\cup_{i=1}^m [b_i-4\sigma, b_i + 4 \sigma]$ shows that $\dtv(A,\cN(0,1)) \gtrsim 1$.

For pairwise component separation, use the standard Hermite-root spacing
estimate in~\textcite[full version, Lemma~4.7]{DiaKS17} gives $|z_i-z_j|\ge c/\sqrt m$ for $i\ne j$ for an absolute
$c>0$.
Since $\dtv(\cN(a,\sigma^2), (b,\sigma^2)) \geq 1 - O(e^{-\Omega(|b-a|^2/\sigma^2)})$, the pairwise separation guarantee follows.

The final guarantee follows from applying \Cref{thm:ngca-polynomial-samples} with $M=20m$ and $\constOU=40$. 
\end{proof}

\subsection{Sharper bounds for two-component Gaussian mixtures}
\label{subsec:two-gmm-retuning}

In this section, we give an instance for the special case of 2-GMMs which
{requires $\Omega(d^{1+\eta})$ bits of memory, for some $\eta>0$, for testing with $\Theta(d)$ samples}.
For $\theta\in\mathbf S^{d-1}$, consider
\begin{align}
 P_\theta
 &=\frac12\mathcal N\!\left(\frac{\theta}{\sqrt2},I_d-\frac12\theta\theta^\top\right)
  +\frac12\mathcal N\!\left(-\frac{\theta}{\sqrt2},I_d-\frac12\theta\theta^\top\right).
 \label{eq:two-gmm-instance}
\end{align}
The components have equal weights, mean separation $\sqrt2$, and a common
covariance satisfying $\frac12 I_d\preceq\Sigma_\theta\preceq I_d$.
The mixture itself has mean zero and covariance $I_d$.

\begin{theorem}[Two-component Gaussian mixtures]
\label{thm:two-gmm-retuning}
There are absolute constants $c,c'>0$ such that, for all sufficiently large
$d$ and every integer $d\le N\le cd^2/(\log d)^2$, any single-pass tester
distinguishing $\gamma_d$ from the family in \eqref{eq:two-gmm-instance}, with
null error and worst-case alternative error each at most $0.1$, requires
\[
 B\ge c'\frac{d^{5/2}}{N^{5/4}}
\]
bits of memory.
\end{theorem}
In particular, using $N=\Theta(d)$ samples requires $B=\Omega(d^{5/4})$
bits of memory.

\begin{proof}
Observe that $P_\theta=P_{A,\theta}$ for
\[
 A=\frac12\mathcal N\!\left(\frac1{\sqrt2},\frac12\right)
   +\frac12\mathcal N\!\left(-\frac1{\sqrt2},\frac12\right).
\]
The two-node Gaussian quadrature of $\gamma_1$, $Q_2[\gamma_1]$, is
$\frac12\delta_{-1}+\frac12\delta_1$, and observe that
$A=U_{\sqrt{1/2}}^*Q_2[\gamma_1]$.
\Cref{thm:appc-construction} is thus applicable with $R=\gamma_1$, and
Assumptions \textup{(\ref{assump:bounded-likelihood})--(\ref{assump:gaussian-smoothing})}
hold with
\[
 (m,M,\constOU)=\left(2,\sqrt2,40\right).
\]
Throughout this proof, $M=\sqrt2$ and $\constOU=40/3$ are fixed numerical constants.
It can also be verified that $\dtv(\gamma_1,A)\gtrsim1$.

We will now refine the proof of \Cref{thm:ngca-polynomial-samples} with a
different choice of parameters. The testing framework only requires the
accumulated moment growth to be a small fraction of $qh$, which allows $q$
to be larger than $h$. Set
\begin{align}
 h&=a\frac d{\sqrt N},\ 
 q=\left\lfloor b\frac{d^{3/2}}{N^{3/4}}\right\rfloor,
 \label{eq:two-gmm-q}
\end{align}
where $a,b>0$ are absolute constants chosen below.
Write $K_1=2(128\constOU)^2$ and $K_2=(64\constOU)^2$. First choose $a$ so that
$K_1a^2\le1/16$, and then choose $b$ so that $K_2b^2/a\le1/16$.
Choose the constant $c$ in the theorem sufficiently small. Uniformly over
the stated range of $N$, for all sufficiently large $d$ these choices ensure
\begin{gather}
 1\le h\le d/256,\notag\\
 4h\le q\le d/128,\label{eq:two-gmm-q-range}\\
 h\ge8\log(8MN).\label{eq:two-gmm-log-range}
\end{gather}
Indeed, $h\ge(a/\sqrt c)\log d$, while $N\ge d$ gives
$h\le a\sqrt d$ and $q\le bd^{3/4}$. Also
$q/h\ge(b/(2ac^{1/4}))\sqrt{\log d}$ for sufficiently large $d$.

The KL estimate {\eqref{ineq:KL-bound-ngca}}, obtained with
$\delta_{\mathrm{KL}}=128h/d$, now gives
\begin{equation}
 NT_{\mathrm{KL}}(2h)
 \le K_1N\frac{h^2}{d^2}+4{M}Ne^{-6h}
 =K_1a^2+4{M}Ne^{-6h}
 \le\frac18.
 \label{eq:two-gmm-kl}
\end{equation}
For the high-moment term, use $\delta_q=64q/d$.
By \eqref{eq:two-gmm-q-range}, this satisfies
$8q/d\le\delta_q\le1/2$.
\Cref{thm:ngcastronghighmoment}, applied with density bound $e^{4h}$ and
$m=2$, therefore yields
{
\begin{align*}
 \log T_q(4h)
 &\le \constOU^2q\delta_q^2
       +2Mq\exp\!\left(4h-\frac{\delta_qd}{16}\right)\\
 &\le K_2\frac{q^3}{d^2}+2Mq e^{-3q},
\end{align*}
where the last step uses $4h\le q$. It follows directly that}
\begin{align}
 \frac{N\log T_q(4h)}{qh}
 &\le K_2\frac{Nq^2}{d^2h}
       +{\frac{2MN}{h}e^{-3q}}\notag\\
 &\le K_2\frac{b^2}{a}
       +{\frac{2MN}{h}e^{-3q}}
 \le\frac18
 \label{eq:two-gmm-moment-growth}
\end{align}
for sufficiently large $d$.

Suppose $B\log2\le qh/8$. Combining this inequality with
\eqref{eq:two-gmm-moment-growth} gives
\begin{equation}
 B\log2+N\log T_q(4h)-\frac{qh}{2}
 \le-\frac{qh}{4}.
 \label{eq:two-gmm-potential-exponent}
\end{equation}
\Cref{thm:testingmain-temp}, together with
\eqref{eq:two-gmm-kl} and \eqref{eq:two-gmm-potential-exponent}, implies
{that the final-state laws satisfy}
{
\[
 \mathrm{KL}(\mu_N,\nu_N)
 \le K_1a^2+8M^2N^2e^{-h}+16M^2N^2e^{-qh/4}<\frac12
\]
}
for sufficiently large $d$.
\eqref{eq:two-gmm-log-range} also ensures $1+N(Me^{-h})^q\le2$. Henceforth, following the same concluding argument as~\Cref{thm:ngca-polynomial-samples}, we get
\[
 B>\frac{qh}{8\log2}
 \ge\frac{ab}{16\log2}\frac{d^{5/2}}{N^{5/4}},
\]
which proves the theorem.
\end{proof}

\subsection{Memory--sample lower bounds for robust mean testing}
\label{sec:robust-mean-testing}

We consider Gaussian mean testing under total-variation contamination.
Diakonikolas, Kane, and Stewart~\cite[full version, Section~5.1 and
Proposition~5.2]{DiaKS17} established statistical query lower bounds for
robust Gaussian mean estimation using NGCA instances. Motivated by these computational lower bounds, we establish a memory--sample tradeoff for single-pass testing algorithms, even when the clean covariance is
known and equal to the identity. The common construction in Appendix~\ref{sec:applicationsbase} supplies the uniform likelihood and OU bounds needed for our lower bound.
The additional requirement is to ensure that the constructed law remains within the prescribed total-variation distance of a Gaussian with a nonzero mean.

In the TV contamination model,
the observed law $P$ satisfies
$\operatorname{TV}(P,\mathcal N(\nu,I_d))\le\varepsilon$ for an unknown
\emph{clean mean} $\nu$. This model permits both removal and addition of
probability mass. The target $\nu$ need not be the mean of $P$; our
alternatives will have mean zero.

\begin{problem}[Robust Gaussian mean testing]
\label{prob:robust-mean-testing}
Fix $0<\varepsilon\le10^{-2}$ and $4\varepsilon\le\Delta\le1$.
Given $N$ independent samples from a fixed law $P$ in one pass, distinguish
\[
\begin{aligned}
H_0 &: P=\gamma_d,\\
H_1 &: \text{there exists }\nu\in\mathbb R^d\text{ with }
       \|\nu\|_2\ge\Delta
       \text{ and }\operatorname{TV}(P,\mathcal N(\nu,I_d))\le\varepsilon.
\end{aligned}
\]
\end{problem}

The null is known and uncorrupted, and the clean covariance is exactly $I_d$.

\begin{theorem}
\label{thm:robust-mean-testing}
Let $C_0, C_1$ be a universal constants. Fix $0<\varepsilon\le10^{-2}$, $t\ge1$, and an integer $m\ge2$, such that $C_1m^2t\le\log(1/\varepsilon)$ and set $\Delta=4\varepsilon\sqrt t$.
For every integer $N\ge1$ satisfying $d\ge C_0N^{1/m}\log(2N)$, for a large enough $C_0$, every single-pass tester for Problem~\ref{prob:robust-mean-testing} requires
\[
B=\Omega\!\left(\frac{d^2}{N^{2/m}}\right)
\]
bits of memory.
\end{theorem}
We first construct a one-dimensional distribution that is close to a
shifted Gaussian and lies below $\gamma$ in convex order.

\begin{proposition}\label{prop:rmt-witness}
There is a universal constant $C_1>0$ such that, for every integer $m\ge2$, $t\ge1$, and $0<\varepsilon\le10^{-2}$ satisfying $C_1m^2t\le\log(1/\varepsilon)$, there is a probability distribution $A$ with 
\[A\preceq_{2m}\gamma,\ \  \frac12\le\frac{dA}{d\gamma}\le\frac32,\ \ \TV(A,\mathcal N(h,1))<\frac\varepsilon4,\ \ h=4\varepsilon\sqrt t.\]
\end{proposition}
\begin{proof}
Theorem~\ref{thm:quantitative} requires the input density to equal
$\varphi$ outside a bounded interval. The shifted Gaussian does not
satisfy this requirement, so we first truncate its density difference
from $\varphi$; this changes only the tails.
Let $C$ be the constant in Theorem~\ref{thm:quantitative}.
Choose a sufficiently large universal constant $K$, and set
$L=Km\sqrt t$ and $C_1=4K^2$.

\paragraph{Step 1: Truncation.}
Choose $I=[h-L,L]$, centered at $h/2$ and contained in $[-L,L]$.
Define $Q$ to have Lebesgue density
\[
 q(x)=\varphi(x)+\bigl(\varphi(x-h)-\varphi(x)\bigr)\ind_I(x).
\]
It equals $\varphi(x-h)$ on $I$ and $\varphi(x)$ outside $I$, so
$q\ge0$. Moreover, since $\varphi(-x)=\varphi(x)$,
\[
 \int_I\bigl(\varphi(x-h)-\varphi(x)\bigr)\,dx
 =\int_{-L}^{h-L}\varphi(x)\,dx-\int_{L-h}^{L}\varphi(x)\,dx=0.
\]
Thus $\int q=1$.

The density ratio $r=q/\varphi$ equals $e^{h(x-h/2)}$ on $I$ and $1$
outside $I$. Since $h\le L/2$ and $4L^2\le\log(1/\varepsilon)$, on $I$,
\[
 |\log r(x)|\le hL
 \le\frac{\varepsilon\log(1/\varepsilon)}{Km}<\frac18.
\]
Here we used $\varepsilon\log(1/\varepsilon)\le1/e$ and took $K$
large enough. In particular, $3/4\le r\le5/4$ everywhere.

\paragraph{Step 2: Additive perturbation.}
The Gaussian densities $\varphi(x)$ and $\varphi(x-h)$ cross only at
$h/2$, and $q$ lies pointwise between them. Since all three densities
have total mass one, their cumulative distribution functions satisfy
\[
 F_\gamma(x-h)\le F_Q(x)\le F_\gamma(x)
 \qquad(x\in\mathbb R).
\]
Taking a supremum and an integral, respectively, gives
\begin{align*}
 \mathrm{Kol}(Q,\gamma)
 &\le \mathrm{Kol}(\mathcal N(h,1),\gamma)\le h\varphi(0),\\
 W_1(Q,\gamma)&\le W_1(\mathcal N(h,1),\gamma)=h.
\end{align*}
For $J=I+[-L,L]=[h-2L,2L]$, we have
$\min_J\varphi=\varphi(0)e^{-2L^2}$ and
$\varepsilon e^{2L^2}\le\sqrt\varepsilon\le1$. Consequently,
\[
 \frac{Cm}{L}\mathrm{Kol}(Q,\gamma)
 \le\frac{4C}{K}\varepsilon\varphi(0)
 \le\frac3{20}\min_J\varphi.
\]
Theorem~\ref{thm:quantitative}, with
$\ell=3/4$, $U=5/4$, and $\eta=1/5$, gives a probability distribution $A$
satisfying
\[
 A\preceq_{2m}\gamma,\qquad
 \frac35\le\frac{dA}{d\gamma}\le\frac32,\qquad
 \TV(A,Q)\le\frac{Cmh}{L}
 =\frac{4C}{K}\varepsilon\le\frac\varepsilon8.
\]

\paragraph{Step 3: Truncation bias.}
Finally, we need to show that $\mathrm{TV}(Q,\cN(h,1))$ is not too large.
Since $Q$ and $\mathcal N(h,1)$ differ only on the two tails with opposite signs,
we have 
\[
 \TV(Q,\mathcal N(h,1))=\int_{L-h}^{L}\varphi(x)\,dx\le h\varphi(L-h)
 <\frac{2h}{L}=\frac{8\varepsilon}{Km}\le\frac\varepsilon8.
\]
The triangle inequality completes the proof.
\end{proof}

\begin{proof}[Proof of Theorem~\ref{thm:robust-mean-testing}]
The theorem follows from Proposition~\ref{prop:rmt-witness} and
Theorem~\ref{thm:ngca-polynomial-samples}, using
Proposition~\ref{prop:assump2sufficient} to verify
Assumption~\ref{assump:gaussian-smoothing}.
\end{proof}

\subsection{Realizable mean testing}
\label{app:realizable-mean-testing}

We consider Gaussian mean testing under pointwise multiplicative
contamination, closely related 
to the bounded-deletion models
of~\textcite{DKP26,VPHK26}. For a clean distribution $F$ on $\mathbb R^d$,
write
\[
 \mathcal R_\epsilon(F)
 :=\left\{P\ll F:\left|\frac{dP}{dF}-1\right|\le\epsilon
       \quad F\text{-almost everywhere}\right\}.
\]
The target is the mean of $F$, which need not equal the mean of the
observed distribution $P$.

\begin{problem}[Gaussian mean testing under realizable contamination]
\label{prob:rmc-testing}
Fix $0<\epsilon\le1/2$ and $\Delta>0$. Given $N$ independent samples
from a fixed law $P$ in one pass, distinguish
\[
\begin{aligned}
 H_0 &: P\in\mathcal R_\epsilon(\gamma_d),\\
 H_1 &: P\in\mathcal R_\epsilon\bigl(\mathcal N(\mu,\Sigma)\bigr),
 \quad \|\mu\|_2\ge\Delta,
 \quad \tfrac{15}{16}I_d\preceq\Sigma\preceq I_d.
\end{aligned}
\]
The clean mean and covariance under the alternative are unknown.
\end{problem}

\begin{theorem}\label{thm:rmc-streaming}
There are universal constants $c,C_0>0$ for which the following holds.
Let $0<\epsilon\le1/2$, let $m\ge2$ be an integer, and suppose
\[
 0<\Delta\le\frac{c\epsilon}{\sqrt m}.
\]
For every integer $N\ge1$ satisfying $d\ge C_0N^{1/m}\log(2N)$, every
single-pass tester that solves Problem~\ref{prob:rmc-testing} requires
\begin{equation}
 B=\Omega\!\left(\frac{d^2}{N^{2/m}}\right)
 \label{eq:rmc-memory-bound}
\end{equation}
bits of memory.
\end{theorem}

We use the multiplicative perturbation result,
Theorem~\ref{thm:mult-density}, to correct a shifted Gaussian.
A slight variance reduction makes its density smaller than $\varphi$
in the tails, as required by that theorem.

\begin{proposition}\label{prop:rmc-witness}
For a sufficiently small universal constant $c>0$, the following holds.
Let $m\ge2$ be an integer, $0<\epsilon\le1/2$, and
$0<\delta\le c\epsilon/\sqrt m$.
Set $s=\delta/\sqrt m$ and $Q=\mathcal N(\delta,1-s)$.
There is a probability distribution $A$ such that
\[
 A\preceq_{2m}\gamma,\ \ 
 \frac{dA}{d\gamma}\le2,\ \ 
 A\in\mathcal R_\epsilon(Q).
\]
\end{proposition}
\begin{proof}
We have $sm=\delta\sqrt m\le c\epsilon$ and, for $c$ small enough,
$s\le1/16$. Thus the variance of $Q$ lies in the required range.

\paragraph{Step 1: Polynomial growth for likelihood ratio.}
Completing the square gives
\[
 r(x):=\frac{dQ}{d\gamma}(x)
 =a\exp\!\left(-\frac{s(x-\sqrt m)^2}{2(1-s)}\right),
 \ \ a=(1-s)^{-1/2}e^{sm/2}.
\]
Since $m\ge2$ and $s\le1/2$,
\[
 0\le\log a=-\frac12\log(1-s)+\frac{sm}{2}
 \le s+\frac{sm}{2}\le sm.
\]

\paragraph{Step 2: Bound the density error by a quadratic polynomial.}
Using $1-e^{-u}\le u$ for $u\ge0$ and $a\ge1$, we obtain
\begin{align*}
 (r(x)-1)_+&\le a-1\le2sm,\\
 (1-r(x))_+&\le\frac{s(x-\sqrt m)^2}{2(1-s)}
              \le2s(m+x^2).
\end{align*}
Hence $|r(x)-1|\le w(x):=2s(m+x^2)$ on all of $\mathbb R$.
Also, $r(x)>1$ implies
$(x-\sqrt m)^2<2(1-s)\log(a)/s\le2m$, so $r\le1$ outside
$[-3\sqrt m,3\sqrt m]$.

\paragraph{Step 3: Multiplicative perturbation.}
Take $R=\sqrt{32(m+1)}$ and $I=[-R,R]$. Then $r\le1$ outside $I$, and
\[
 M:=\max_{x\in I}w(x)=2s(33m+32)\le100sm.
\]
Choosing $c$ sufficiently small ensures $6M\le\epsilon$ and $M\le1/6$.
Theorem~\ref{thm:mult-density}, with $k=1$, therefore gives
\[
 A\preceq_{2m}\gamma,\
 \left|\frac{dA}{dQ}-1\right|\le6M\ind_I\le\epsilon.
\]
This proves $A\in\mathcal R_\epsilon(Q)$. Finally,
\[
 \frac{dA}{d\gamma}=\frac{dA}{dQ}\,r
 \le(1+\epsilon)e^{sm}\le2,
\]
as claimed.
\end{proof}

\begin{proof}[Proof of Theorem~\ref{thm:rmc-streaming}]
The theorem follows from Proposition~\ref{prop:rmc-witness} with
$\delta=\Delta$ and Theorem~\ref{thm:ngca-polynomial-samples}, using
Proposition~\ref{prop:assump2sufficient} to verify
Assumption~\ref{assump:gaussian-smoothing}.
\end{proof}

\subsection{Sliced Wasserstein estimation}
\label{app:wasserstein-estimation}

\textcite{NilesweedRigollet22} introduced the spiked transport model for pairs of high-dimensional distributions that differ only on a low-dimensional subspace. In their paper, they show SQ lower bounds for this problem via an NGCA instance. We show that NGCA also admits memory sample lower bounds through the same schema of reduction via the construction scheme proposed in~\Cref{thm:appc-construction}. 

\paragraph{The testing problem.}
A pair satisfies the rank-one spiked transport model if, for some unknown $\theta\in\mathbb S^{d-1}$, $P=\mathsf{Law}(U\theta+Z)$ and $Q=\mathsf{Law}(V\theta+Z)$ where $U,V$ are real random variables and $Z$, independent of $(U,V)$, is supported on $\theta^\perp$. Following~\textcite{NilesweedRigollet22}, a law $\mu$ satisfies $T_p(K)$ if $W_p(\nu,\mu)^2\le2K\,\operatorname{KL}(\nu, \mu)$ for every law $\nu$ with finite $p^{th}$ moment.
Their max-sliced Wasserstein distance is
\[
  W_p^{\max}(P,Q):=
    \sup_{u\in\mathbb S^{d-1}}W_p(u_\#P,u_\#Q),
\]
where $u_\#P$ denotes the law of $u^\top X$ for $X\sim P$.

\begin{problem}[Sliced Wasserstein testing]
\label{prob:wasserstein-testing}
Fix $1\le p\le2$, $K>0$, $\eta>0$. Given $N$ independent samples $X_i\sim P$ in a single pass, where $(P,\gamma_d)$ satisfies the rank-one spiked transport model and $P$ satisfies $T_p(K)$, distinguish
\[
  \begin{aligned}
    H_0&:\ P=\gamma_d,\\
    H_1&:\ W_p^{\max}(P,\gamma_d)\ge\eta.
  \end{aligned}
\]
\end{problem}

We now discuss memory--sample lower bounds for this testing problem. For fixed accuracy and transportation constant, the rank-one spiked transport model admits estimation using $\widetilde O(d)$ samples \cite{NilesweedRigollet22}. We show that achieving comparable sample complexity in a single pass can require nearly quadratic memory.

\begin{theorem}
\label{thm:wasserstein-memory}
Fix an integer $m\ge2$ and $1\le p\le2$, and set
$K_m:=1+20 m$. For $0<\eta\le c'/\sqrt m$, for some absolute constant $c'$, and any
integer $N\ge1$ satisfying
\begin{equation}
  d\ge C_0N^{1/m}\log(2mN),
  \label{eq:wasserstein-budget}
\end{equation}
every single-pass tester for~\Cref{prob:wasserstein-testing}
with $K=K_m$ requires
\[
  B=\Omega\!\left(\frac{d^2}{N^{2/m}}\right)
\]
bits of memory.
\end{theorem}

Before going to the proof of the theorem, we will prove a transportation inequality for all distributions which are enveloped by a Gaussian.

\begin{fact}
\label{lem:gaussian-transport-perturbation}
Let $\mu$ be a probability measure on $\mathbb R^d$ whose
likelihood ratio $r=\mathrm d\mu/\mathrm d\gamma_d$ satisfies $a\le r(x)\le b$ for $\gamma_d$-almost every $x$, where $0<a\le b<\infty$.
Then $\mu$ satisfies $T_2(b/a)$ for every probability measure $\nu$ with finite second moment.
\end{fact}

\begin{proof}[Proof Sketch]
Write $\mathrm d\mu(x)=e^{-\Psi(x)-V(x)}\mathrm dx$ where $\Psi(x) =\frac{\|x\|_2^2}{2}+\frac d2\log(2\pi)$ and $V(x) =-\log r(x)$.
Using $\nabla^2\Psi=I_d$ after modifying $V$ on a null set, if necessary, $\sup V-\inf V \le\log(b/a)$. Moreover, $r\le b$ ensures that $\mu$ has finite second moment.
The bounded-perturbation criterion of Otto and Villani \cite[Corollary~2.2, p.~368]{OV00} therefore proves the claim.
\end{proof}

We now prove~\Cref{thm:wasserstein-memory}.

\begin{proof}[Proof of~\Cref{thm:wasserstein-memory}]
We start constructing the hard instance according to~\Cref{sec:applicationsbase}.

\emph{The hard instance.}
Let $Q_m[\gamma_1]=\sum_{i=1}^m w_i\delta_{z_i}$ be the quadrature rule
from~\Cref{fact:appc-quadrature}, with $z_1<\cdots<z_m$. Set
\[
  \sigma_m:=\frac{1}{20 m},
  \ a_m:=\sqrt{1-\sigma_m^2},
  \ b_i:=a_m z_i,
\]
and define
\begin{equation}
  \begin{aligned}
    A_m&:=U_{a_m}^{*}Q_m[\gamma_1]
       =\sum_{i=1}^m w_i\mathcal N(b_i,\sigma_m^2),\\
    \overline A_m&:=\tfrac12\gamma_1+\tfrac12 A_m
       =U_{a_m}^{*}
          \bigl(\tfrac12\gamma_1+\tfrac12 Q_m[\gamma_1]\bigr).
  \end{aligned}
  \label{eq:wasserstein-instance}
\end{equation}
We will see later that the additional Gaussian component
keeps the likelihood ratio bounded below and supplies a direct $T_2$
certificate.

\emph{Verifying assumptions for memory lower bound.} 
For $\overline g_m=\mathrm{d}\overline A_m/\mathrm{d}\gamma_1$, applying~\Cref{thm:appc-construction} with replacement $R = \frac{1}{2}\gamma_1$ gives
\begin{equation}
  \begin{aligned}
    \tfrac12\le\overline g_m
       &\le\frac{1+\sigma_m^{-1}}2\le20m,\\
    \|U_\rho\overline g_m\|_{L^\infty(\gamma_1)}
       &\le1+(40\rho^2)^m.
  \end{aligned}
  \label{eq:wasserstein-ou}
\end{equation}
for $0\le\rho\le1/\sqrt2$. Indeed, $20a_m^2\rho^2/(1-a_m^2\rho^2)\le40\rho^2$ in this range.
Thus the restricted NGCA assumptions hold with $M=20 m$ and
$\constOU=40$.

\emph{Total variation separation and center spacing.}
Take $\sigma_m=1/(20m)$ and let
$E=\bigcup_{i=1}^m[b_i-4\sigma_m,b_i+4\sigma_m]$.
Conditioning on the component and applying the Gaussian tail bound
gives $A_m(E)\ge1-2e^{-8}$. Since $E$ has total length at most
$8m\sigma_m$, $\gamma_1(E)\le\frac{8m\sigma_m}{\sqrt{2\pi}}<0.16$. Consequently,
$\operatorname{TV}(A_m,\gamma_1)>1-2e^{-8}-0.16>4/5$.
Mixing with $\gamma_1$ halves this distance, and the common independent
Gaussian factor on $\theta^\perp$ preserves it. Thus
\[
  \operatorname{TV}(P_\theta,\gamma_d)
  =\operatorname{TV}(\overline A_m,\gamma_1)
  =\frac12\operatorname{TV}(A_m,\gamma_1)
  >\frac25.
\]

\emph{Wasserstein Separation.} For the Wasserstein separation, use the standard Hermite-root
spacing estimate, as in Diakonikolas, Kane, and
Stewart~\cite[full version, proof of Lemma~4.7]{DiaKS17}, which gives
$b_{i+1}-b_i\ge c/\sqrt m$ for an absolute constant $0<c\le1$.
Let $S_m=\{b_1,\ldots,b_m\}$,
$f(x)=\operatorname{dist}(x,S_m)$, and $r=c/(8\sqrt m)$.
At most $4\sqrt m/c$ intervals $[b_i-r,b_i+r]$ intersect $[-1,1]$,
so their union covers length at most one in this interval.
Since the standard Gaussian density exceeds $1/5$ on $[-1,1]$,
\[
  \mathbb E_{\gamma_1}f\ge\frac r5=\frac{c}{40\sqrt m}.
\]
Under each mixture component,
$f(b_i+\sigma_mG)\le\sigma_m|G|$ for $G\sim\gamma_1$. Hence,
with $\sigma_m=1/(20m)$,
\[
  \mathbb E_{A_m}f
  \le\sigma_m\sqrt{\frac2\pi}
  =\frac{\sqrt{2/\pi}}{20m}.
\]
The function $f$ is $1$-Lipschitz, and mixing with $\gamma_1$
halves its expectation difference. Kantorovich--Rubinstein
duality therefore gives
\[
  W_1(\overline A_m,\gamma_1)
  \ge\frac12\left(\mathbb E_{\gamma_1}f-\mathbb E_{A_m}f\right)
  \ge\frac{c}{80\sqrt m}-\frac{\sqrt{2/\pi}}{40m}
  \ge\frac{c_1}{\sqrt m}
\]
for an absolute constant $c_1>0$ and all sufficiently large $m$.
Decreasing $c_1$ includes the finitely many remaining values
$m\ge2$, since the preceding TV separation ensures that each
of these Wasserstein distances is positive.
Finally, 
set $\Delta_m:=c_1/\sqrt m$. Thus, for every $1\le p\le2$,
\begin{equation}
  W_p^{\max}(P_\theta,\gamma_d)
  =W_p(\overline A_m,\gamma_1)
  \ge W_1(\overline A_m,\gamma_1)
  \ge\frac{c_1}{\sqrt m} = \Delta_m.
  \label{eq:wasserstein-embedded-gap}
\end{equation}

\emph{Transportation regularity.}
We now verify that the constructed instances satisfy the transportation assumptions of the estimation problem. Write
$r_\theta=\mathrm dP_\theta/\mathrm d\gamma_d$.
The product structure of the instance gives
$r_\theta(x)=\overline g_m(\langle\theta,x\rangle)$, so
\Cref{eq:wasserstein-ou} implies
\[
  \frac12\le r_\theta(x)
    \le\frac{1+\sigma_m^{-1}}2
    =\frac{K_m}{2}.
\]
Applying~\Cref{lem:gaussian-transport-perturbation} with
$a=1/2$ and $b=K_m/2$ shows that $P_\theta$ satisfies
$T_2(K_m)$ for every probability measure $\nu$ with finite second moment.
The same lemma with $r\equiv1$ shows that $\gamma_d$ satisfies
$T_2(1)$. Since $K_m\ge1$ and $W_p\le W_2$ for $1\le p\le2$,
both laws satisfy $T_p(K_m)$ throughout this range.

\emph{Reduction to NGCA testing.} Following the embedding of \textcite[Proposition~3
and Appendix~A.4, Lemma~3]{NilesweedRigollet22}, we reduce NGCA testing to this problem by fixing $Q=\gamma_d$ and taking $P=\gamma_d$ under the null and $P=P_{A,\theta}$ under the alternative. This transfers the NGCA testing lower bound whenever $W_p(A,\gamma_1)\ge\eta$, with the independent $Q$-samples generated as the stream arrives. Use~\Cref{thm:ngca-polynomial-samples} with $M=20 m$ and $\constOU=40$, using~\Cref{eq:wasserstein-ou}. Its sample condition is
\[
  2\le40(8N)^{1/m}
      \le\frac{d}{1024\log(160 m\,N)},
\]
which follows from~\Cref{eq:wasserstein-budget} for a sufficiently large universal $C_0$ which gives the claimed memory lower bound.

\end{proof}

\printbibliography

\end{document}